\documentclass[pre,twocolumn, superscriptaddress]{revtex4-1}

\usepackage{amsmath, amssymb,amsthm}%
\usepackage{bm}%
\usepackage{stmaryrd}%
\usepackage{graphicx}%
\usepackage{hyperref}%

\usepackage{newtxmath}

\usepackage{tcolorbox}
\newcommand{\R}{\mathbb{R}}%

\newcommand{\bbE}{\mathbb{E}}%

\DeclareMathOperator*{\argmin}{argmin}

\theoremstyle{plain}%
\newtheorem{theorem}{Theorem}%
\theoremstyle{definition}%
\newtheorem{algorithm}[theorem]{Algorithm}%
\theoremstyle{remark}%

\numberwithin{equation}{section}%
\numberwithin{theorem}{section}%

\begin{document}

\title[Kovacs]%
{Step-strain relaxation by thermal avalanches in a mesoscale model of an amorphous solid and the Kovacs effect}

\date{\today}

\author{Muhittin Mungan}
\email{muhittin.mungan@hhu.de}
\affiliation{Institute for Theoretical Physics II, Heinrich-Heine Universit{\" a}t,  D{\" u}sseldorf, Germany}

\author{Damien Vandembroucq}%
\email{damien.vandembroucq@espci.fr}
\affiliation{PMMH, CNRS, ESPCI Paris, Universit\'e PSL, Sorbonne Universit\'e, Universit\'e Paris Cit\'e, France}%

\begin{abstract}
We study stress relaxation in an elastoplastic model of an amorphous solid under mechanical deformations by shear strain. We find that under a change of the strain loading, the stress response can exhibit non-monotonic behavior, familiar from the Kovacs effect for the volume relaxation of polymer melts under variation of temperature. We formulate a mean-field version of our elastoplastic plastic model that reproduces key features of the stress relaxation and carry out a detailed theoretical analysis. The change of the control variable of the Kovacs protocol from temperature to mechanical deformation introduces a subtle dynamics between the triggering of plastic events by thermal avalanches and the alteration of local loading conditions that accompany them. These findings implicate the tensorial aspect of the  loading as a key ingredient of the relaxation process. Our analysis of the mean-field model demonstrates how the stress relaxation and alteration of loading conditions change the microstructure of the material, thereby encoding a memory of the deformation history. We show how the microstructure in turn shapes the stress response, thereby making it possible to infer some structural properties from the bulk response. The co-evolution of local loading conditions and  plastic activity bears features that are characteristic of the notion of directed aging, introduced recently.         
\end{abstract}

%

\maketitle

\section{Introduction}

Users of fountain pens know well that it is not a good idea to lend these to others. Likewise, when you let a friend with your shoe size borrow your shoes and you start wearing them afterwards, at first they will not feel right. The nib of the pen and the shape of your shoes have deformed in order to accommodate your individual pattern of use. This pattern gets altered when someone else starts to use them and you have to again break these items in. The fountain pen and shoe are everyday examples of a system (pen or shoe) adapting to a changing environment (their user), thereby leading to memory formation. In the case of the pen and shoe,  the memory corresponds to the encoding of usage habits into their mechanical properties.

Mechanical memory effects of the type described above have been observed in a variety of disordered materials and across broad length scales in different kinds of environments~\cite{keim2019memory}. Depending on their preparation,  complex fluids, pastes or cement materials may flow homogeneously or shear-band, jam and even break.
The lack of control of mechanical memory or the inability to erase it may be detrimental to the practical use of such materials~\cite{Raphael-NatMat05,DelGado-PNAS-Nexus24, Cloitre-PRX25}.
Glasses and polymers can record the sense and direction of a past mechanical driving~\cite{Boyce-IJP93,karmakar2010plasticity,Robbins-JPolymSciB10,Sato-PRB15,Greer-ActaMater16}.
Crumpled paper can also record a memory of the largest compression event in the past~\cite{shohat2022}. Granular soils contract/dilate, rearrange and adapt following daily or seasonal fluctuations in temperature and humidity~\cite{Jagla-Ferrero-Soil25}. 
At a smaller scale, the structure of the extracellular matrix (ECM) is modified by migrating cells which place and remove collagen fibres. At the same time, the cells tend to orientate along the collagen fibres of the ECM, thereby encoding and retrieving memory that is stored in the ECM~\cite{Adar-Joanny-PRL24}. 

The general principles underlying the process of self-organization of mechanical properties, how such processes may lead to memory formation and its loss in disordered materials, are largely unknown.
Most of the research demonstrating memory formation in disordered materials so far has focused on the encoding and subsequent recovery of some features of the driving, such as the amplitude or sense of direction of some previously applied cyclic deformations \cite{keim2019memory, paulsen2024mechanical}. However, 
such features of memory formation appear to be  mostly the by-product of an underlying process of self-organization of structural properties of the material under mechanical deformations \cite{arcmp2025review}. It is therefore of interest to understand how history dependence is encoded into the material structure of disordered systems, how it can be retrieved or erased. 

A classic setting where history dependence is encoded in the structural properties is the Kovacs effect \cite{kovacs1963glass, bertin2003kovacs}. In its original formulation the interest is in volume relaxation of polymer melts under isobaric conditions. Kovacs original protocol consists of a fast quench from high temperature $T_0$ to some low temperature $T$. After the quench, the volume of the melt relaxes in time to an equilibrium volume $V_T^{\rm eq}$. Next, the sample is quenched again from $T_0$ to some temperature $T_1$ such that $T_1 < T$. After some waiting time $t_W$ during the quench, the temperature is rapidly changed back to $T$. The time $t_W$ is chosen such that at $t_W$ the sample has the volume $V_T^{\rm eq}$, which is  its equilibrium value at $T$. If the volume had sufficed to characterize the subsequent relaxation, it should not change for $t > t_W$, as its equilibrium volume has been already attained. Instead, what is found is that the volume at first increases, reaching a local maximum at some time $t_P$ before relaxing to $V_T^{\rm eq}$. The Kovacs effect demonstrates unambiguously that external parameters such as volume, temperature and pressure may not suffice to characterise  completely the out of equilibrium state of the sample. Additional internal variables are at play, their values are history dependent, and they encode a memory of structural changes.    

The Kovacs effect of non-monotonic relaxation has been experimentally observed for a broad range of materials and under conditions where instead of a temperature protocol a mechanical loading protocol is applied. Under compression or tensile stresses, the  volume relaxation of vulcanized rubber \cite{sekimoto2002memory}, thin mylar sheets \cite{lahini2017kovacs}, the compaction of granular systems \cite{murphy2020kovacs-granular} or the stress relaxations of structural glasses \cite{pineda2023strain}, and more recently,  polymer sheets and knitted fabrics \cite{faulconnier2026polymerknits}, all show non-monotonic relaxations whose properties are history-dependent. Such effects have also been observed in the stress-relaxation of colloidal glasses \cite{mandal2025kovacs,mandal2026kovacs} and biopolymer networks \cite{ghadai2026kovacs} under the application of shear strain. 

The Kovacs effect has been reproduced in numerical simulations of athermal jammed solids under compression \cite{mandal2021stress-relax}. On the theoretical side, the Kovacs effect has been studied by using linear response theory \cite{sekimoto2002memory, sekimoto2009internal}, within the contexts of trap models \cite{bertin2003kovacs, heuer2023protocol} or using shear transformation zones \cite{bouchbinder2011linear, bouchbinder2011stz}. In addition, the phenomenological AOR model of an ensemble of independent modes with logarithmic relaxations \cite{amir2012relaxation} has been used as a starting point to model the experimentally observed non-monotonic relaxations in thin mylar sheets \cite{lahini2017kovacs} and compactified granular solids \cite{murphy2020kovacs-granular}. 

A primary goal of the modeling has been to be able to relate macroscopic features of the Kovacs relaxation, such as the height or time of the peak, to structural properties of the material at the microscale. It was hoped that the former can be used as a probe to infer properties of the latter. These hopes have been met with mixed success. On the one hand, it is possible that the measured macroscopic features are too generic and hence insufficient to distinguish different stress relaxation mechanisms in different materials \cite{bertin2003kovacs}. On the other hand, many of the experimental works mentioned above have tried to compare their results with the predictions of the AOR model. But in order to obtain satisfactory and meaningful fits, the AOR predictions had to be generalized in rather ad hoc ways \cite{lahini2017kovacs,murphy2020kovacs-granular}.

With the exception of the shear-transformation model of Bouchbinder and Lerner \cite{bouchbinder2011linear, bouchbinder2011stz},  the theoretical models mentioned above are fundamentally scalar in nature. For example, both the AOR model \cite{amir2012relaxation} as well as the trap model of  Bertin et al. \cite{bertin2003kovacs} focus on ensembles of energy wells with broadly distributed depths. The relaxation process is then driven by the transitions out of these wells and with transition rates that depend on their depths. 

Being scalar models, such descriptions do not take into account a common feature of some of the experiments described above, namely that the stress relaxation happen under an externally applied mechanical deformation. The materials investigated  are amorphous solids in which the observed relaxations are due to the triggering of plastic events, which are often localized in space. In the case of deformations by shear strain, these are called soft-spots or shear transformations   \cite{argon1979plastic,falk1998dynamics,manning2011softspot}. Plastic events alter the distribution of local loads in other parts of the sample and thereby may suppress plastic activity in some regions while at the same time facilitating such activity in others. In its essence, this is a consequence of the fact that quantities describing the loading, such as stress or strain, are tensorial and hence include a notion of direction. Thus besides the thermal activation, whether a certain region undergoes plastic activity or not, will also depend on the direction of the fluctuating local stress.   

Elastoplastic models that operate on a mesoscopic scale have proven to be powerful coarse-grained description of amorphous solids \cite{nicolas2018deformation}. Relying on the coupling of local threshold dynamics and a long-range elastic interaction induced by the local plastic rearrangements of the amorphous structure, these models  reproduce most of the complexity of amorphous plasticity, despite the drastic reduction of degrees of freedom. Elastoplastic models have also successfully captured  aging and yielding in sheared amorphous solids under shear strain \cite{BVR-PRL02,bocquet2009kinetic,VR-PRB11,Wyart-PNAS14,Budrikis-NatComm17,Jagla-PRE17,Liu-Martens-PRL21,Patinet-CRP21,Tyukodi-CRP23}, as well as  memory formation \cite{Maloney2021,kumar2022,chenliu2022,Patinet-ActaMat22,kumar2024self, mungan2024self,mungan2024self,khandare2026elastoplastic}. Such models also reproduce rather well relaxation by creep under an applied stress \cite{BV-AIP13,Merabia:2016um,Ferrero-SM18,Castellanos:2019ur,Popovic:2022wt,korchinski2025thermal}
In the spirit of the approach pioneered by J. Dyre, of modeling glass as a flowing solid~\cite{Dyre-RMP06,Dyre-JPCL24}, we develop a directional plastic event-based model to study stress relaxation in disordered materials.
Recently, we have shown that the response of an elastoplastic model to a step strain exhibits the Kovacs effect whose quantitative features match rather well the results of stress-relaxation experiments performed on two rather different systems: stretched polymers and knitted fabrics \cite{faulconnier2026polymerknits}.    

Since they are fundamentally discrete, elastoplastic models are a suitable starting point for any theoretical analysis of stress relaxation. This is the aim of the present article. In particular, we wish to understand (i) how the evolving loading conditions via stress relaxation effect the triggering of plastic events, (ii) how in turn the latter effect the former and (iii) how the stress relaxation itself plays out when loading conditions are altered via Kovacs-like protocols. 

The bulk of this paper focuses on the analysis of the following deceptively simple algorithm, which emerges from the mechanism of non-monotonic stress relaxation of the elastoplastic model that we introduced in \cite{faulconnier2026polymerknits}. We consider a set of sites 
$\alpha = 1, 2, \ldots, \vert \Lambda \vert$, and associate with each site $\alpha$ a pair of positive thresholds $(y^-_\alpha, y^+_\alpha)$. Here, the superscripts $\pm$ indicate a sense of loading, which we refer to as forward and reverse. Initially, the pairs of thresholds are drawn independently from some distribution $f$. Sites can ``yield'', and whenever a site $\alpha$ yields, its pair of thresholds is resampled from a fixed renewal distribution $r$. A loading parameter $\Sigma$ drives the evolution of the thresholds associated with the sites by iterating the following procedure: At the start of each iteration, we determine the reverse and forward ``gaps'', $\tilde{x}^- = \min y^-_\alpha + \Sigma$ and $\tilde{x}^+ = \min y^+_\alpha - \Sigma$, and record the sites $\gamma^\pm$ where these minima are attained. If $\tilde{x}^- <  \tilde{x}^+$, we let the site $\gamma^-$ yield and {\em increase} $\Sigma$ by a fixed amount $\Delta \Sigma$. Conversely, if $\tilde{x}^+ <  \tilde{x}^-$, the site $\gamma^+$ yields and the stress $\Sigma$ is {\em reduced} by $\Delta \Sigma$. 

This algorithm incorporates two features which distinguish it from similar discrete models with a stochastic evolution algorithm, such as the trap models \cite{bertin2003kovacs,heuer2023protocol} or models based on shear-transformation zones \cite{bouchbinder2011linear,bouchbinder2011stz}. These distinguishing features are:  (i) incorporating the tensorial nature of mechanical deformations at the most elementary level by keeping track of the direction of loading through a pair of thresholds (instead of a single one), and (ii) focusing on the sequence of individual plastic events (rather than their duration) and their dynamics as a result of the changes of loading conditions. Thus the evolution is described in terms of a material time instead of a wall time, though the latter can of course be recovered from the former. As we will show, these two ingredients suffice to capture qualitatively the main features of stress relaxation in an amorphous solid subject to mechanical loading at low temperatures. Moreover, they give rise to a Kovacs effect, where under load reduction the stress can increase at first before decaying to zero \footnote{We invite the curious reader to pause here and to implement this algorithm. A suitable set of parameter values are:  $\vert \Lambda \vert = 1024$, $\Delta \Sigma = 0.35/\vert \Lambda \vert$, choosing $\Sigma_0 = 0.4$ and drawing both the initial and renewed plastic strengths from an exponential distribution with unit mean.}.

While this algorithm is rather simple, its theoretical analysis turns out to be quite involved yet highly insightful. It illustrates the give-and-take between the evolution of macroscopic loading conditions, and the changes in microstructure that give rise to it. We believe that the algorithm's interplay between the lowest thresholds $\min y^\pm_\alpha$ and the gaps $\tilde{x}^\pm$, as mitigated by the fluctuating stress, highlights in a parsimonious manner the notion of {\em directed aging} introduced recently by Pashine et al. \cite{pashine2019directed}. 

The plan of the paper is as follows. In Section \ref{sec:model} we present our 2d elastoplastic model (EPM) of an amorphous solid. We show that its stress relaxation under thermal avalanches at low temperatures leads to the above algorithm when redistributions of local elastic stresses under yield events are democratic so that only the coupling of local thresholds to the evolving external stress is retained. We refer to the latter as the mean-field EPM. In Section \ref{sec:numerical-results} we compare the numerical results obtained from simulations of the elastoplastic model and its mean-field version. We highlight key-features of the stress relaxation process and show that these are common to both models. Moreover, independently of the quadrupolar or mean field nature of the stress redistribution, the models exhibit a qualitatively similar strain-driven Kovacs effect. We then turn in the following three sections to a theoretical analysis of the mean-field EPM. In Section \ref{sec:analysis} we introduce a hydrodynamic limit of large systems sizes and derive a set of differential equations, the gap equations, that describe the evolution of gaps  under stress relaxation in this limit. The evolution of gaps is steered by the distribution of thresholds, whose evolution in turn is governed by the gap equations. In Section \ref{subsec:aging-dists} we describe how the threshold distributions co-evolve with the gaps. It is the the interplay of these distributions and the evolution of the gap which produces flows on the gap plane. In Section \ref{sec:flows} we turn to a detailed description of this dynamics and provide analytical solutions to the gap equation for a certain set of flows. Along the way, we also show how the co-evolution of the threshold distributions and gaps causes the encoding and retrieval of memories. We apply the insights gained in these three sections to the analysis of the strain-driven Kovacs effect in Section \ref{sec:Kovacs}.  In particular, we show how the properties of macroscopic stress evolution are linked to the relaxation events on smaller scales, and how the former can be used as a proxy for probing properties of the microstructure. We believe that these results will be of relevance in designing experimental protocols for probing microstructure. We conclude with a discussion of our results in Section \ref{sec:discussion}. Due to the many results and the detailed analysis it contains, the paper is rather long, but we have tried keep the presentation at a leisurely pace, supported by many illustrative figures.  

\section{Model and Definitions}
\label{sec:model}

In the following, we establish the notation and terminology necessary to define our elastoplastic model (EPM). For a general review of EPMs see \cite{nicolas2018deformation}. In particular, we are interested in the {\em scalar} 2d elastoplastic models introduced in \cite{kumar2022}.

\begin{figure}[h]
\includegraphics[width=\columnwidth]{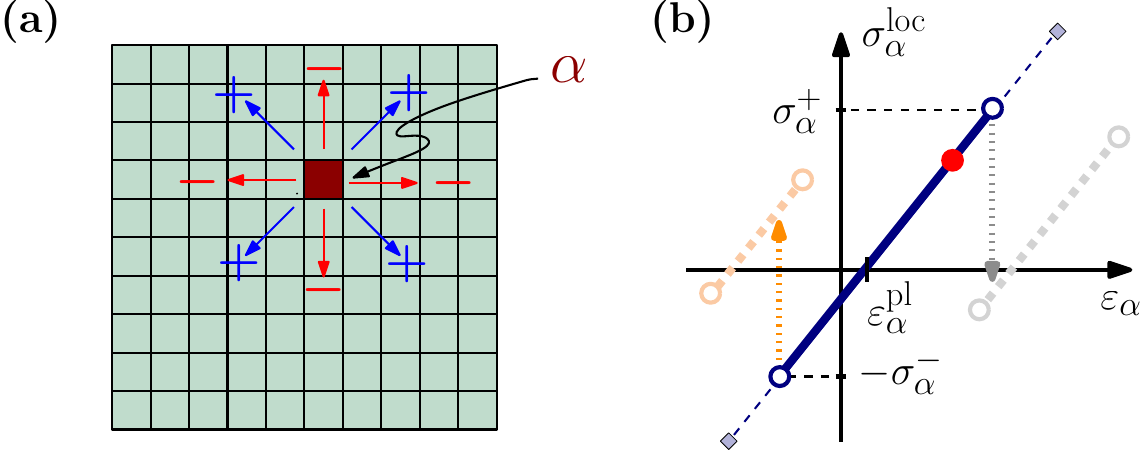}
\caption{{\bf Elastoplastic model of an amorphous solid.} {\bf (a)} A 2d amorphous solid is coarse-grained into a lattice $\Lambda$ of mesoscale blocks. We label each block by a single Greek letter. When a block yields, it redistributes elastic stresses onto the other blocks in a distance and direction dependent manner, as indicated by the arrows. {\bf (b)} The stress-strain response of a block $\alpha$ is defined in terms of its local elastic branch, a triple $(\varepsilon^{\rm pl}_\alpha, \sigma^\pm_\alpha)$. In the model this response is linear given by the strain modulus $2\mu$ and bounded by the local stress thresholds $\sigma^\pm_\alpha$. The red dot indicates the value of the local stress $\sigma^{\rm loc}_\alpha$ on block $\alpha$. The block is mechanically stable, since $-\sigma^-_\alpha < \sigma^{\rm loc}_\alpha < \sigma^+_\alpha$. The values of local stress indicated by the blue rhombi are outside the local elastic branch. The block would be mechanically unstable, causing local yield events which lead to transitions to other local branches, as indicated in gray and orange.} 
\label{fig:epm-lattice}
\end{figure}

We coarse-grain the amorphous solid into a lattice of mesoscale blocks, as shown in the left panel of Fig.~\ref{fig:epm-lattice}(a). We denote the set of lattice of sites by $\Lambda$ and the number of sites as $\vert \Lambda \vert$. We will consider $N \times N$ square lattices $\Lambda$ with periodic boundary conditions. It will be convenient to refer to site $(i,j) \in \Lambda$ by a single index $\alpha$. In the following we will therefore label sites of the lattice by single Greek letters $\alpha, \beta$ or $\gamma$.

\subsection{Elastic Branches and Mechanical Stability}

We start out by defining the quantities characterizing the response of an EPM to athermal quasistatic mechanical deformations. Following \cite{kumar2022, kumar2024self}, we associate with each site $\alpha$ a local elastic branch, which is defined by a triple $(\varepsilon^{\rm pl}_\alpha, \sigma^\pm_\alpha)$. This is illustrated in Fig.~\ref{fig:epm-lattice}(b). Here $\varepsilon^{\rm pl}_\alpha$ is the local plastic strain, while $-\sigma^-_\alpha$ and $\sigma^+_\alpha$ are the local stress thresholds in the reverse and forward direction of shear. Denoting by $\sigma^{\rm loc}_\alpha$ and $\varepsilon^{\rm loc}_\alpha$, the local stress and strain on cell $\alpha$, and by $2\mu$ the shear modulus, the cell responds elastically to local deformations over a range
\begin{equation}
  - \sigma^-_\alpha < \sigma^{\rm loc}_\alpha < \sigma^+_\alpha.
\end{equation}

The local stress $\sigma^{\rm loc}_\alpha$ can be decomposed into a spatial average, $\Sigma$ associated to the external loading $\Sigma$ and a fluctuation $\sigma_\alpha$. The latter is the internal stress field, whose heterogenity stems form the contributions of stress redistributions after plastic events,
\begin{equation}
 \sigma^{\rm loc}_\alpha = \sigma_\alpha + \Sigma.
\end{equation}
We will refer to the configuration 
\begin{equation}
 A = \left ( \varepsilon^{\rm pl}_\alpha, \sigma^\pm_\alpha \right )_{\alpha \in \Lambda}. 
\end{equation}
as a {\em branch configuration} of the EPM. The global plastic strain of a branch configuration $A$ is defined as 
\begin{equation}
 \varepsilon^{\rm pl}[A] = \frac{1}{\vert \Lambda \vert} \, \sum_{\alpha \in \Lambda} \, \varepsilon^{\rm pl}_\alpha. 
 \label{eqn:plastic-strain}
\end{equation}

We denote by 
\begin{equation}
 \sigma = \left ( \sigma_\alpha \right )_{\alpha \in \Lambda}
\end{equation}
the configuration of internal stresses and define the {\em state} of the EPM as the pair $(A,\sigma)$. 


The state $(A,\sigma)$ will be mechanically stable at stress $\Sigma$, if
\begin{equation}
 -\sigma^-_\alpha < \sigma_\alpha + \Sigma < \sigma^+_\alpha, \quad \forall \alpha \in \Lambda. 
 \label{eqn:stability-sigma}
\end{equation}
We define the {\em bare plastic strengths} $x^\pm_\alpha$ as
\begin{equation}
 x^\pm_\alpha = \sigma^\pm_\alpha \mp \sigma_\alpha.
 \label{eqn:bareplasticstrengths}
\end{equation}
In order for $(A,\sigma)$ to be mechanically stable 
on a non-zero stress range,
it is necessary that 
\begin{equation}
 - \min_{\alpha \in \Lambda}  x^-_{\alpha} < \min_{\beta \in \Lambda} x^+_{\beta}. 
 \label{eqn:stability}
\end{equation}
We will say that $(A,\sigma)$ is  {\em stable}, if the stability condition \eqref{eqn:stability} is satisfied. 

Suppose that $(A,\sigma)$ is  stable and define the extremal sites 
\begin{equation}
 \alpha^\pm[A,\sigma] = \argmin_{\beta \in \Lambda} x^\pm_\beta
 \label{eqn:extremal-sites}
\end{equation}
along with the corresponding critical external stresses
\begin{equation}
 \Sigma^+[A,\sigma] = x^+_{\alpha^+} \quad \mbox{and} \quad \Sigma^-[A,\sigma] = - x^-_{\alpha-}.
\end{equation}
Then $(A,\sigma)$ is mechanically stable over the range of external stresses 
\begin{equation}
 \Sigma^-[A,\sigma] < \Sigma < \Sigma^+[A,\sigma].
 \label{eqn:global-elastic-branch-stresses}
\end{equation}

With each stable EPM state we associate a  {\em global elastic branch}, which describes its response to an externally applied strain $\varepsilon$ or stress $\Sigma$ and is given by
\begin{equation}
 \Sigma = 2 \mu \left ( \varepsilon - \varepsilon^{\rm pl}[A] \right ), 
 \label{eqn:global-elastic-branch}
\end{equation}
over a range of strains
\begin{equation}
  \varepsilon^-[A,\sigma] < \varepsilon < \varepsilon^+[A,\sigma],
  \label{eqn:global-elastic-branch-strains}
\end{equation}
where 
\begin{equation}
 \varepsilon^\pm[A,\sigma] = \varepsilon^{\rm pl}[A] + \frac{1}{2\mu} \, \Sigma^\pm[A,\sigma]
 \label{eqn:meso_strain_limits}
\end{equation}
are the strain limits of the elastic branch. Therefore, a state $(A,\sigma)$ is stable at stress $\Sigma$ or strain $\varepsilon$, if $(A,\sigma)$ is mechanically stable and $\Sigma$ or $\varepsilon$ are such that, respectively, \eqref{eqn:global-elastic-branch-stresses} or \eqref{eqn:global-elastic-branch-strains} hold. 

When $\varepsilon$ is changed beyond the stability range $(\varepsilon^-[A,\sigma], \varepsilon^+[A,\sigma])$, or alternatively, the applied stress is changed to move out of the range  $(\Sigma^-[A,\sigma], \Sigma^+[A,\sigma])$, $(A,\sigma)$ ceases to be stable, and local yield events (LYEs) ensue.  

Let $(A,\sigma)$ be an EPM state that is not necessarily stable. A LYE will be defined by the pair $(\beta,s)$, where $\beta \in \Lambda$ is the site undergoing the yielding, and $s \in \{-1,+1 \}$ specifies its direction. As a result of the LYE, the local elastic branch at $\beta$ changes as 
\begin{equation}
 ({\sigma}^{\pm}_\beta, {\varepsilon}^{{\rm pl}}_\beta) \to ({\sigma'}^{\pm}_\beta, {\varepsilon'}^{{\rm pl}}_\beta), 
 \label{eqn:def-lye}
\end{equation}
while the local stresses are redistributed  
according to a stress-redistribution kernel $G_{\alpha\beta}$ as 
\begin{equation}
 \sigma'_\alpha = \sigma_\alpha + s a_\beta G_{\beta \alpha}.
 \label{eqn:stress-update}
\end{equation}
The {\em stress-redistribution kernel} $G$ is such that $G_{\alpha \alpha} = -1$  for all $\alpha \in \Lambda$, satisfying in addition 
\begin{equation}
 \sum_{\alpha \in \Lambda} G_{\beta \alpha} = 0 
\end{equation}
for each $\beta \in \Lambda$. As a result, the sum $\sum_\alpha \sigma_\alpha$ of total internal stresses is conserved during local yield events and we will further assume that $\sum_\alpha \sigma_\alpha = 0$. 

The {\em coupling amplitude} $a_\beta$ appearing in \eqref{eqn:stress-update} is chosen as 
\begin{equation}
 a_\beta = 2\mu a \delta \varepsilon_\beta,
\end{equation}
where the slip amplitude
\begin{equation}
\delta \varepsilon_\beta = \vert {\varepsilon'}^{\rm pl}_\beta - {\varepsilon}^{\rm pl}_\beta \vert
\label{eqn:delta_varepsilon_def}
\end{equation}
is the change in local plastic strain due to the change of local elastic branch at $\beta$ and $a$ is a parameter which depend on elastic moduli and tunes the strength of the stress interaction~\cite{Maloney-arxiv26}. 

From \eqref{eqn:plastic-strain} we see that as a result of the LYE at $\beta$,  the plastic strain changes as 
\begin{equation}
 \varepsilon^{\rm pl}[A'] = \varepsilon^{\rm pl}[A] + s \frac{\delta \varepsilon_\beta}{\vert \Lambda \vert}. 
\end{equation}
LYEs are assumed to occur at constant external strain $\varepsilon$. Hence, we see from \eqref{eqn:global-elastic-branch} that this results in a change of external stress given by  
\begin{equation}
 \Sigma' = \Sigma -  s \,  \frac{2 \mu \delta \varepsilon}{\vert \Lambda \vert}.
 \label{eqn:stress-drop}
\end{equation}

Lastly, we will assume that the disorder landscape of the EPM formed by the stress thresholds $\sigma^\pm_\alpha$ and the local plastic strengths $\varepsilon^{\rm pl}_\alpha$ is annealed. Under a LYE the new local elastic branch parameters in  \eqref{eqn:def-lye} are drawn from a probability distribution whose details we will prescribe in Section \ref{sec:numerical-results} where we present our numerical results. 


Let $(A,\sigma)$ be an EPM state that is  not necessarily mechanically stable and suppose that an applied external strain gives rise to an external stress $\Sigma$. Referring to \eqref{eqn:stability-sigma} and \eqref{eqn:bareplasticstrengths}, we define 
\begin{equation}
 \gamma^\pm[A,\sigma,\Sigma] = \argmin_{\alpha \in \Lambda} \left ( x^\pm_\alpha \mp \Sigma \right ),
 \label{eqn:least-stable}
\end{equation}
and call  $\gamma^\pm[A,\sigma,\Sigma]$ the least stable sites at external stress $\Sigma$. Note that if $(A,\sigma)$ is mechanically stable, then $\gamma^\pm$ {\em are} the extremal sites $\alpha^\pm$ defined in \eqref{eqn:extremal-sites}. The quantities 
\begin{equation}
 \tilde{x}^\pm_\alpha = x^\pm_\alpha \mp \Sigma
 \label{eqn:dressed-gaps}
\end{equation}
appearing on the RHS of \eqref{eqn:least-stable} will be referred to as the {\em dressed} plastic strengths. 

For future reference, it will also be useful to define the least stable direction $s^*$  of a state as 
\begin{equation}
 s^*[A,\sigma,\Sigma] = \left \{ \begin{array}{cc}
                                            +1, & \tilde{x}^+_{\gamma^+} < \tilde{x}^-_{\gamma^-}, \\
                                            -1, & \mbox{o/w}.
                                           \end{array}
 \right. 
\end{equation}

\subsection{Thermal Avalanches}

Suppose that $(A,\sigma)$ is stable at some stress $\Sigma$. We will be interested in thermal relaxations at very low temperatures.  By mechanical stability, the dressed plastic strengths $\tilde{x}^\pm_\alpha > 0$ for all sites $\alpha \in \Lambda$, and locally, each cell $\alpha$ is in mechanical equilibrium at local stress $\sigma^{\rm loc}_\alpha = \sigma_\alpha + \Sigma$. 

Observe that the dressed plastic strengths $\tilde{x}^\pm_\alpha$ specify the amounts of additional local stresses that have to be 
applied in the forward or reverse direction
in order for the local stress to reach one of the stability thresholds $\sigma^\pm_\alpha$. Effectively, $\tilde{x}^\pm_\alpha$ give rise to local energy barriers that the Langevin stresses $\sigma^{\rm therm}_\alpha$ will need to overcome in order to thermally trigger a LYE. 

Associate a potential energy $U_\alpha$
with each local elastic branch. Thermally-induced stress fluctuations $\sigma^{\rm th}_\alpha$ move the local stress  away from its mechanical equilibrium at $\sigma^{\rm loc}_\alpha = \sigma_\alpha + \Sigma$ and give way to  activated transitions. 
The  potential energy barriers that need to be overcome by thermal fluctuations in order to trigger a LYE, scale with the dressed plastic strengths as
\begin{equation}
 \Delta U^\pm_\alpha = \frac{1}{2\mu} \, \left ( \tilde{x}^\pm_\alpha \right )^\kappa.
 \label{eqn:u-barriers}
\end{equation}
where the value of the exponent $\kappa$ depends on the precise shape of the saddles, {\it e.g.}  $\kappa=2$ for a cusp-like potential,  $\kappa = 3/2$ for smoother maxima~\cite{ferrero2019criticalityepm, ferrero2021yielding}.

In all cases, in the limit of very low temperatures,  sites $\alpha$ and direction $s_\alpha$ with the smallest barriers are most likely to yield as a result of thermal fluctuations. In the limit that $T \to 0^+$, the least stable site $\gamma^{s^*}[A,\sigma, \Sigma]$ and direction $s^*[A,\sigma, \Sigma]$ will yield first and with an expected Arrhenius-like waiting time given by 
\begin{equation}
 \ln \tau^{s^*}[A,\sigma, \Sigma] \sim \left ( \tilde{x}^{s^*}_{\gamma^{s^*}} \right )^2.
\end{equation}
We will refer to the minimal plastic strengths $\tilde{x}^{\pm}_{\gamma^{+}}$ and $\tilde{x}^{-}_{\gamma^{\pm}}$, respectively, along and opposite to the direction of loading, as the dressed forward and reverse {\em gaps}. 

An event-based formulation that combines mechanical and thermal relaxations at very low temperatures is then given in terms of the following extremal algorithm:

\begin{algorithm}[{\bf Combined mechanical and thermal relaxation at low temperatures}]\label{alg:thermal-relax}
  Given a state $(A,\sigma, \Sigma)$, initialize the algorithm with $(A_0,\sigma_0, \Sigma_0) = (A,\sigma, \Sigma)$, set the step counter $n$ to zero,  and perform the following sequence of LYEs.
  
  \begin{itemize}    \item[(T1)] Given the state $(A_n,\sigma_n, \Sigma_n)$, determine the least stable site $\gamma^{s^*}[A_n, \sigma_n, \Sigma_n]$ and direction $s^*[A_n, \sigma_n, \Sigma_n]$ and perform the corresponding LYE, 
    leading to the state $(A_{n+1},\sigma_{n+1}, \Sigma_{n+1})$.
    \item[(T2)] Let $n \to n + 1$, and go to (T1). 
    
  \end{itemize}
  \label{alg:thermal-avalanche}
\end{algorithm}

Mechanically unstable states $(A,\sigma, \Sigma)$ are such that there is at least one site $\alpha$ and direction $s$ with $\tilde{x}^s_\alpha \le 0$. We will assume that such relaxation processes are much faster than thermal relaxation processes. Thus given an EPM state $(A,\sigma, \Sigma)$, the least stable direction $s^*[A,\sigma, \Sigma]$ will determine the site $\gamma^{s^*}$ that relaxes next, while the mode of its relaxation, i.e. whether it is mechanical or thermal, will be given by the sign of $\tilde{x}^{s^*}_{\gamma^{s^*}}$. 

In this way, a mechanically stable state which is driven to one of its stability thresholds will first undergo a sequence of very fast and purely mechanical relaxation events, 
resulting in a mechanically stable state. This will then be followed by a sequence of local yield events that can be either thermal or mechanical. In the following we will refer to the combination of mechanical and thermal relaxation events as a {\em thermal avalanche}. 

\subsection{Evolution via thermal avalanches} 

With $n$ indexing the sequence of local yield events, we start out with an initial condition $(A_0,\sigma_0, \Sigma_0)$. Let $s$ be the direction of the least stable site, and denote the corresponding dressed plastic strength by $\tilde{x}_0$, so that 
\begin{equation}
 \tilde{x}_0 = \min_{\alpha \in \Lambda} \, x^s_\alpha - s \Sigma_0. \
 \label{eqn:mindressedx}
\end{equation}
In order to ease notation, we adopt the following convention. When referring to collection of local branch variables, the superscript $\pm$ indicates their sense $s = \pm 1$, while the subscript indicates their location $\alpha$ in the lattice $\Lambda$. For such variables, we will not explicitly specify the step index $n$. Minima over collections of plastic strengths, as in \eqref{eqn:mindressedx}, will carry an index $n$. Thus $s_n$ will refer to the direction of the least stable site at step $n$. Consequently, 
\begin{equation}
 \tilde{x}_n = \min_{\alpha \in \Lambda} \, x^{s_n}_\alpha - s_n \Sigma_n, 
 \label{eqn:mindressedxn}
\end{equation}
denotes the smallest dressed plastic strength.
 
The thermal avalanche algorithm \ref{alg:thermal-avalanche} prescribes how the state $(A_n,\sigma_n, \Sigma_n)$, and hence $\tilde{x}_n$, evolves with $n$ under both mechanical and low-temperature relaxations. Following the approach of \cite{Paczuski96, korchinski2025thermal}, we define a thermal avalanche as a sequence of consecutive local yield events that terminates with the first event $n$ such that $\tilde{x}_n > \tilde{x}_0$. Indexing avalanches by $k$, we have the sequence of avalanche initiation steps $n_k$, such that 
\begin{equation}
 \tilde{x}_{n_k} = \max \left \{ \tilde{x}_0, \tilde{x}_1, \ldots, \tilde{x}_{n_k} \right \}.
 \label{eqn:avalanche_def}
\end{equation}
In other words, the sequence $\left (\tilde{x}_{n_k} \right )_k$ has as its elements the upper records of the stochastic process $\tilde{x}_n$, while the differences $S_k = n_{k + 1} - n_k$ are the avalanche sizes, i.e. the number of LYEs during the $k$th avalanche. Observe that if the initial state is a mechanically stable state, and hence $\tilde{x}_0 > 0$, a subsequent thermal avalanche must terminate in a state which is also mechanically stable, as the termination condition requires that $\tilde{x}_n > \tilde{x}_0 > 0$. Thus the evolution from avalanche to avalanche leads to stable states with increasingly higher thermal activation barriers. 

\section{Numerical Results: Strain-like Kovacs effect and stress relaxations}
\label{sec:numerical-results}

We consider realizations of our elastoplastic model (EPM) with lattice sizes ranging from $32^2$ to $256^2$. The EPM is initialized with local stress thresholds $\sigma^\pm_\alpha$ drawn randomly and independently from initial distributions $f^\pm_0(\sigma^\pm_\alpha)$. The specific forms of these distributions will reflect the degree of initial aging of the sample. 
When a site $\alpha$ undergoes a local yield event, the local plastic strain changes by an amount $\delta \varepsilon_\alpha$, cf. 
\eqref{eqn:delta_varepsilon_def}. Following earlier work \cite{kumar2022}, we let $\delta \varepsilon_\alpha$ depend on the corresponding local stress threshold $\sigma^s_\alpha$ that has been exceeded as 
\begin{equation}
 \delta \varepsilon = u \frac{\sigma^s_\alpha}{2\mu},
 \label{eqn:deltaeps-variable}
\end{equation}
where $u$ is a random variable drawn independently from a uniform distribution over the unit interval. In all simulations to be shown, the value of the shear modulus is taken to be $\mu = 10$. Details about the particular form of stress redistribution kernel $G_{\alpha \beta}$ used can be found in \cite{kumar2022} and references therein.  

Any threshold that is renewed will we independently drawn from a Weibull distribution with probability density 
\begin{equation}
 r(\sigma^\pm) = \beta \, \left ( \frac{\sigma^\pm}{\lambda} \right )^{\beta - 1}\, e^{-\left (\sigma^\pm/\lambda \right )^\beta}.
 \label{eqn:weibull}
\end{equation}
For the numerical results to be shown next, we chose $\lambda = 1$, $\beta = 2$. The initial values of stress thresholds $\sigma^\pm_\alpha$ are drawn from $r$ as well, so that initially, $f^\pm_0 = r$. For the distributions and parameter values chosen, the yield stress under uniform loading by strain is about $0.85$.  

We start out by demonstrating that our EPM exhibits the  Kovacs effect. 
We assume that initially the model is prepared in a state $(A, \sigma, \Sigma)$ with zero internal stresses ($\sigma_\alpha = 0$) and zero plastic strain ($\varepsilon^{\rm pl}[A] = 0$). Therefore, the EPM is initially mechanically stable at zero external strain and stress. Next, we apply a strain step $0 \to \varepsilon_0 > 0$. For sake of simplicity, we assume that it  is applied rapid enough so that the instantaneous response is elastic and the stress rises to a value $\Sigma_0 = 2 \mu \varepsilon_0$\footnote{The  results and their discussion to be presented do not depend on this assumption and apply to arbitrary initial conditions, i.e. choice of stress thresholds and external stress. Such initial conditions could have been obtained by mechanical deformations applied to an aged sample or otherwise.}. We are interested in the subsequent stress relaxation by thermal avalanches. 
We let the relaxation continue until a given number of local yield events $n_w$, at which point we make another step-like change in strain from $\varepsilon_0 \to \varepsilon_1$.  We the follow how stress relaxation resumes after this sudden strain step.

\begin{figure}[h]
\includegraphics[width=\columnwidth]{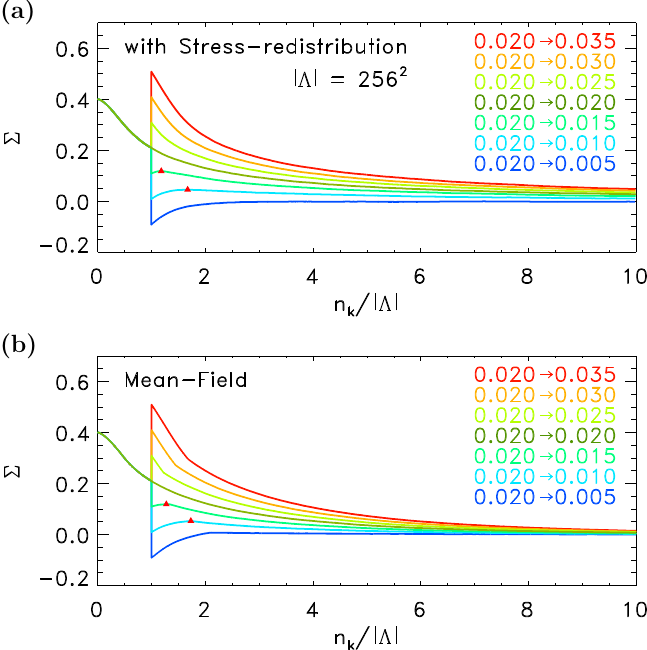}
\caption{{\bf The strain-driven Kovacs effect in the EPM  with and without stress redistributions.} (a) Stress relaxation of a single realization of the EPM  with $\vert \Lambda \vert = 256^2$ following a Kovacs type strain protocol where subsequent to an initial strain jump to $\varepsilon_0$, the system is allowed to relax up to a time $n_k/\vert \Lambda \vert = 1$ before the strain is changed to a value of $\varepsilon_1$. Different colors correspond to different values of $\varepsilon_1$, as indicated in the legend. Local stress maxima reached after the waiting time are marked by red triangles.  The full stress relaxation without subsequent strain change corresponds to the case $\varepsilon_0 = \varepsilon_1$ and is shown in dark green. (b) Same as in (a), but for the mean-field version of the EPM.} 
\label{fig:kovacs-evol}
\end{figure}

Fig.~\ref{fig:kovacs-evol}(a) shows the strain-like Kovacs stress relaxation obtained from  a single $\vert \Lambda \vert = 256^2$ realization of our EPM. The horizontal axis shows the cumulative number $n_k$ of local yield events at the beginning of the $k$th thermal avalanche, rescaled by the system size $\vert \Lambda \vert$. Each curve corresponds to a relaxation $\varepsilon_0 \to \varepsilon_1$ after an initial strain step $\varepsilon_0 = 0.020$ and a common wait time of $n_w /\vert \Lambda \vert = 1$, before the strain is changed to $\varepsilon_1$. The colored curves correspond to the different choices for $\varepsilon_1$, as indicated in the legend. 

We see that the EPM model with its stress relaxation by thermal avalanches exhibits non-monotonic stress relaxation for values of $\varepsilon_1 < \varepsilon_0$.  For comparison, we display in Fig.~\ref{fig:kovacs-evol}(b) the same deformation protocol but applied to the mean-field version of the model. 
Both models exhibit rather similar stress relaxation features.  

\begin{figure*}[t!]
\includegraphics[width=\textwidth]{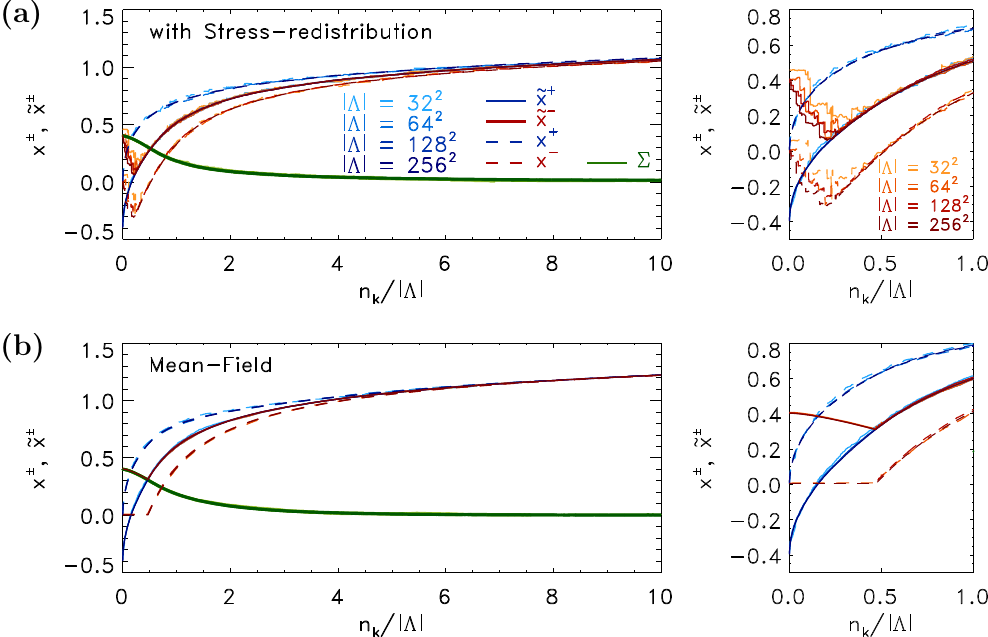}
\caption{ {\bf The evolution of the bare and dressed gaps, $x^\pm_{n_k}$ and $\tilde{x}^\pm_{n_k}$ from avalanche to avalanche, subsequent to a strain step $\varepsilon_0 = 0.02$.} {\bf (a)}: Stress relaxation under redistribution of stresses. The horizontal axis is the cumulative number of plastic events rescaled by the number of lattice sites $\vert \Lambda \vert$. The panel to its right shows a detailed view of the initial evolution. System sizes are as indicated in the legend with the shading of the color getting darker with systems size. The solid and dashed lines indicate the dressed and bare gaps, with the tones of blue and red corresponding to the gaps in the forward and reverse directions, respectively. The external stress $\Sigma$ for the different system sizes in indicated in shades of green. {\bf (b):} The mean-field model without stress-redistribution but starting from the same initial conditions as in panel (a). The panel to its right shows the initial evolution of the gaps. Refer to text for further details. The initial stress thresholds and subsequent renewals were drawn from a Weibull distribution with $\beta = 2$ and $\lambda = 1$, cf. \eqref{eqn:weibull}. } 
\label{fig:gap-evol}
\end{figure*}

This non-monotonic behavior can be understood by analyzing first the mechanism of pure stress relaxation, i.e. under a single  strain step. This is the green curve in Fig.~\ref{fig:kovacs-evol}(a) labeled by $\varepsilon_0 = \varepsilon_1 = 0.020$. 
The left panel of Fig.~\ref{fig:gap-evol}(a) shows the corresponding evolution of the bare and dressed gaps, $x^\pm_{n_k}$ and $\tilde{x}^\pm_{n_k}$ 
against the accumulated number of local yield events $n_k$. The data was obtained for different lattice sizes $\vert \Lambda \vert$, with the coloring such that darker colors correspond to larger system sizes, as indicated in the legend. Shades of red and blue correspond to the reverse and forward gaps. Dashed (solid) lines indicate the bare (dressed) gaps. In addition, the value of the external stress is shown in shades of green for the different system sizes.  

Observe that by rescaling the number of plastic events $n_k$ by the lattice size $\vert \Lambda \vert$, the evolution of the gaps and external stress all collapse onto single curves. The collapse improves with increasing system size, as fluctuations become less pronounced. These findings suggest that there is dynamic regime where the evolution of the external stress and gaps are self-averaging.

\subsection{Isophragmic vs. Unidirectional Stress Relaxations}

Fig.~\ref{fig:gap-evol}(a) also shows that  in the regime $n/\vert \Lambda \vert \gtrsim 0.5$ we have $\tilde{x}^\pm_{n_k} > 0$. This means that the stress relaxations are triggered predominantly by thermal fluctuations rather than mechanical instabilities. These fluctuations apparently drive the system towards a state in which -- from avalanche to avalanche --  the lowest {\em dressed} barriers in the  forward and reverse directions, i.e. the dressed gaps $\tilde{x}^\pm_{n_k}$, are equal and remain so. We will refer to this as the {\em isophragmic aging} regime \footnote{In biology, phragm refers to a wall or barrier. We have chosen this term to emphasize the equality of barriers along and opposite to the direction of loading}. Note however, that since the external stress $\Sigma_{n_k}$ contributes to the values of the dressed gaps as $\tilde{x}^\pm_{n_k} = x^\pm_{n_k} \mp \Sigma_{n_k}$, the  bare gaps $x^\pm_{n_k}$, are different, as revealed by the dashed lines marking their evolution. As the stress relaxes to zero, this difference vanishes.

The panel to the right of Fig.~\ref{fig:gap-evol}(a) is a detailed view of the evolution prior to the isophragmic aging phase. While the minimum reverse bare and dressed gaps $x^-_{n_k}$ and $\tilde{x}^-_{n_k}$ undergo considerable system size fluctuations, the fluctuations of the gaps  $x^+_{n_k}$ and $\tilde{x}^+_{n_k}$ in the direction of initial loading are rather small. In fact, during the initial phase of this evolution, almost all of the local yield events involve only the positive thresholds (see also Fig.~\ref{fig:aval-combo} below). However, the stress redistributions under such events do not only lead to replacements of the stress-thresholds at the sites undergoing yielding, but also alter the internal stresses at the other sites. As a result, reverse bare plastic strengths that are initially positive but small can become negative due to changes in internal stresses arising from local yield events elsewhere. As long as the corresponding dressed gap $\tilde{x}^-_{n_k}$ remains larger than $\tilde{x}^+_{n_k}$, these yield events give rise to fluctuations of $\tilde{x}^-_{n_k}$, but local yield events are triggered only along the forward direction of loading, causing a gradual decrease of the external stress. We will refer to the regime of aging, in which only one of the two directions of loading repeatedly triggers avalanches, as the {\em unidirectional aging} regime.  

\subsection{Stress relaxation in a mean-field EPM}

We consider next in more detail stress relaxation in the  mean-field version of our elastoplastic model. {We set $G_{\alpha \beta} = 0$, so that stresses are democratically redistributed. In this limit all cells  receive the same contribution  $\delta \sigma_\alpha$ which equals the net stress drop at the activated cell. In such conditions, there is no spatial fluctuations and the stress increments can be directly absorbed into a change of the external stress. In practice, a local plastic event induces no change of the internal stress field and only a microscopic stress drop in the external stress, cf.~\eqref{eqn:stress-drop} and the visible effect on stress apparent from Fig.~\ref{fig:kovacs-evol}(b). Note that, in so doing, we suppress mechanical noise, i.e. in reference to kinetic models~\cite{hebraudlequeux1998,bocquet2009kinetic,Agoritsas-SM15}, we remove stress diffusion and keep only the advection mechanism.

The main panel of Fig.~\ref{fig:gap-evol}(b) shows the evolution of gaps under pure stress relaxation for the mean-field version of our elastoplastic model. The evolutions start from the same initial conditions as in (a) and are seen to be qualitatively rather similar to the EPM results with stress redistributions of panel (a). Rescaling $n_k$ by the lattice size, all curves are seen to collapse onto single curves. Moreover, around $n/\vert \Lambda \vert \sim 0.5$, the dressed gaps $\tilde{x}^\pm_{n_k}$ (shown as solid lines in shades of blue and red) merge and thereupon evolve together. This marks the onset of isophragmic aging.  The main qualitative difference of the stress relaxation of the models with and without redistribution of local stresses, panels (a) and (b), is the evolution of gaps prior to the isophragmic aging regime. The right panel of  Fig.~\ref{fig:gap-evol}(b) is a detailed view of evolution in the mean-field limit. It can be seen that for the system sizes shown, $\vert \Lambda \vert = 64^2$ and larger, the corresponding curves collapse onto a single curve with little fluctuations. This is a direct consequence of the absence of stress redistributions in the mean-field model, where only the sites that yield change their plastic strengths.  

\subsection{Transition from Unidirectional to Isophragmic Aging}

In order to highlight better the transition from an unidirectional to isophragmic aging regime, we consider next the sense $s_\alpha$ of the local yield events during stress relaxation. Recall that the start of the $k$th avalanche is given by the record $\tilde{x}_{n_k}$, as defined in \eqref{eqn:avalanche_def}. Between avalanches, the locally yielding sites have dressed gaps $\tilde{x}^\pm_n < \tilde{x}_{n_k}$, for $n_{k-1} \le n < n_k$. In Fig~\ref{fig:aval-combo} we show the evolution of the records $\tilde{x}_{n_k}$ (in dark green) and the intermediate values of $\tilde{x}^+_n$ (blue dots) and $\tilde{x}^-_n$ (red dots) for systems sizes $\vert \Lambda \vert = 32^2$ and $256^2$, both in the presence and absence of stress-redistributions, as indicated in the legends of the panels.  Note again that with increasing system size, the evolution of the minimal dressed gap $\tilde{x}_{n_k}$ becomes smoother. In all four panels, the local yield events involving the reverse thresholds $\tilde{x}^-_n$ (red dots) have been plotted on top of those involving the forward ones $\tilde{x}^+_n$ (blue dots). For the larger systems it is readily seen that in the initial phase of the stress relaxation, local yield events predominantly involve the forward barriers and this behavior continues up to $n /\vert \Lambda \vert \approx 0.5$ after which local yields in both directions start to occur, marking the cross-over from unidirectional to isophragmic aging.   

\begin{figure}[h]
\includegraphics[width=\columnwidth]{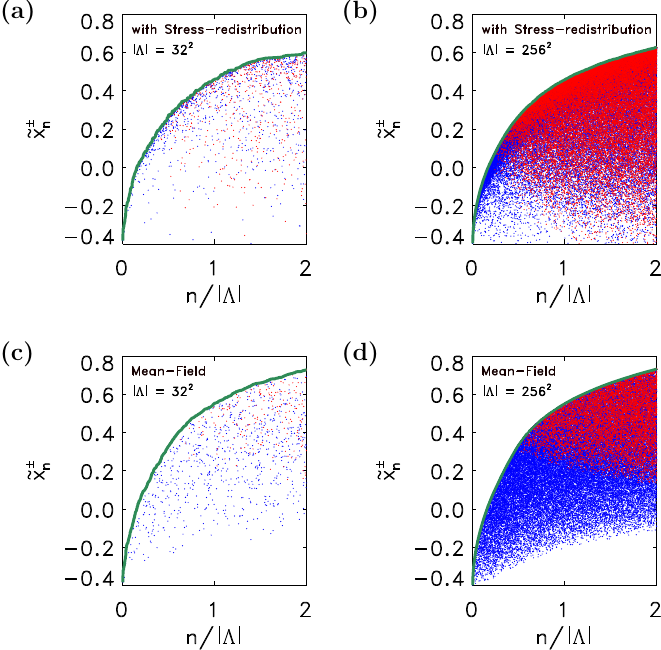}
\caption{{\bf Avalanches of local yield events.} Evolution of smallest barrier $\tilde{x}_{n_k}$  from avalanche to avalanche (dark green) along with the values of the barriers $\tilde{x}^+_{n}$ and $\tilde{x}^-_{n}$ undergoing local yield events, colored in blue and red, respectively, Shown are the results for various system sizes and in the presence and absence of stress-redistribution, as indicated in the legends of the panels. The strain step was $\varepsilon_0 = 0.02$. Refer to text for further details.} 
\label{fig:aval-combo}
\end{figure}

The numerical results shown in Fig.~\ref{fig:gap-evol} suggest that independently of the nature of the stress redistribution, the onset $n/\vert \Lambda \vert$ of the isophragmic aging regime is system-size independent for sufficiently large sizes. In the case of the mean-field model, the bare gap $x^-$ remains initially constant (approaching zero with increasing system size), until the dressed gaps merge around $n/\vert \Lambda \vert = 0.5$. In fact, since $\tilde{x}^-_{n_k} = x^-_{n_k} + \Sigma_{n_k}$, we see that in the unidirectional aging regime, i.e.  prior to the onset of isophragmic aging,  $x^-_{n_k}$ differs from zero by an amount that becomes negligible with increasing system size  $\vert \Lambda \vert$\footnote{This observation is a consequence of extreme order statistics: the minimum of $\vert \Lambda \vert$ random variables $x_\alpha$ drawn independently from a distribution with support $x_\alpha \ge 0$ approaches zero in a manner that is inversely proportional to $\vert \Lambda \vert^\alpha$ with the power $\alpha > 0$ depending on the choice of distribution.}  and therefore $\Sigma_{n_k} \approx \tilde{x}^-_{n_k}$ , as can be clearly seen in Fig.~\ref{fig:gap-evol}(b). The curves for $\Sigma_n$ and $\tilde{x}^-_{n_k}$ separate near the onset of isophragmic aging, i.e. when the forward and reversed dressed gaps become equal and merge. Subsequent avalanches are then triggered by instabilities in both directions. The transition to isophragmic aging becomes more sharp and well-defined with increasing system size.

\section{Analysis of stress relaxations in the mean-field EPM}
\label{sec:analysis}

As we demonstrated in the previous section, the mean-field model obtained with democratic stress redistribution, reproduces qualitatively the key features of the stress relaxation under a step-like change in applied strain, namely the transition from a regime of unidirectional aging to one of isophragmic aging. These features turn out to be responsible for the strain-like Kovacs effect. In the next two sections we therefore carry out a theoretical analysis of stress relaxation in the mean-field version of our EPM. The results of this analysis will also confirm and clarify the numerical results and observations made in the previous section.  

We start out by modifying our assumption \eqref{eqn:deltaeps-variable} of variable spacing of local elastic branches. While this does not qualitatively change our findings, it simplifies the analytical treatment.  We keep the spacing  $\delta \varepsilon$ of local elastic branches constant   so that local yield events in the forward or reverse direction gives rise to a fixed change $\Delta \Sigma$ in external stress that is given by, cf. Eq.~\eqref{eqn:stress-drop},  
\begin{equation}
 \Delta \Sigma = \frac{2 \mu \delta \varepsilon}{\vert \Lambda \vert}.
 \label{eqn:delta-sigma-def}
\end{equation}
Each local yield event in the forward direction ($s = + 1$) causes a reduction in external stress by $\Delta \Sigma$, while a yield event in the reverse direction ($s = - 1$) causes an increase  by $\Delta \Sigma$. 

As already pointed out, since only the external stresses evolves in the mean-field limit, the internal stress $\sigma_\alpha$ at a site $\alpha$ does not change under a local yield event We will set $\sigma_\alpha = 0$, meaning that $x^\pm_\alpha = \sigma^\pm_\alpha$, i.e. stress thresholds and bare plastic strength coincide in the mean-field model. However, in order to facilitate comparisons with the case under stress redistributions, we will continue using the bare and dressed plastic strengths. 

Our focus will be on the evolution of stresses from avalanche to avalanche. We therefore drop the subscript $k$ and let $n$ denote the total number of local yield events up to the beginning of the $k$th avalanche. Henceforth, $n$ increases step-wise. For the regime of interest, the changes $\delta n$ will turn out to be generally much smaller than $n$, and for large system sizes, $n$ will eventually become a continuous parameter.

In the mean-field model, a local yield event consists of (i) replacing the pair $(x^-_{\gamma_n},x^+_{\gamma_n})$ at the least stable site $\gamma_n$  with a new pair $(y^-,y^+)$ of plastic strengths drawn from the renewal distribution $r(y^\pm)$, cf. \eqref{eqn:weibull}, and (ii), updating the external stress  
according to
\begin{equation}
 \Sigma_{n+1} = \Sigma_n - s_n \Delta \Sigma.
\end{equation}
The least stable sites and directions are identified anew and the local yield events described above are carried out until the first step $n' =  n + \delta n$ such that $\tilde{x}_{n'} > \tilde{x}_{n}$, marking the end of the current thermal avalanche and the beginning of the next one. The mean-field limit of the stress relaxation algorithm \ref{alg:thermal-avalanche} under evolution by thermal avalanches can then be summarized as follows:   

\begin{algorithm}[{\bf Stress relaxations by thermal avalanche in the mean-field limit}]\label{alg:stress-relax-mf}
  Given a set $\Lambda$ of pairs of plastic strengths $(x^-_\alpha, x^+_\alpha)_{\alpha \in \Lambda}$ at step $n$ and stress $\Sigma_n$, we perform the following stress relaxation via a thermal avalanche:
  
  \begin{itemize}
    \item[(M1)] Let $n' = n$, $\tilde{x} = \tilde{x}_n$ and set $\Sigma' = \Sigma_n$. 
    \item[(M2)] Determine the least stable site $\gamma$ and direction $s$  and perform the following local yield event:
    \begin{itemize}
      \item[(M2.1)] Sample $y^-$ and $y^+$ independently from the renewal distribution $r$, and replace the pair 
      $(x^-_\gamma,x^+_\gamma)$ by $(y^-, y^+)$.
      \item[(M2.2)] Let $\Sigma' \to \Sigma' - s \Delta \Sigma$ and $n' \to n' + 1$.
    \end{itemize}
    \item[(M3)] Determine $\tilde{x} = \min (\tilde{x}^-_{n'}, \tilde{x}^+_{n'})$ for the renewed configuration. 
    If $\tilde{x} > \tilde{x}_n$, the avalanche has completed, set $\Sigma_{n'} = \Sigma'$ and return. 
    Otherwise, repeat step (M2).
      \end{itemize}
      \label{alg:mean-field}
\end{algorithm}

The quantities describing the evolution under local yield events are the pair of smallest plastic strengths $\tilde{x}^\pm_n = x^\pm_n \mp \Sigma_n$ and the stress $\Sigma_n$ at the beginning of an avalanche. It turns out to be more convenient to work with bare plastic strengths. We will therefore track the evolution of the triplet $(x^-_n,x^+_n, \Sigma_n)$ from avalanche to avalanche. 

Observe that the renewal of pairs of thresholds as a result of local yield events is a sequence of Bernoulli trials which terminate when the smallest {\em dressed} plastic strength  $\tilde{x}_{n'}$ is larger than its value at the beginning of the avalanche $\tilde{x}_{n}$. 

As already noted, the stochastic process governing the evolution of  
$\tilde{x}_n$ is a record-breaking process. However, there are key differences. The quantities renewed during each Bernoulli trial, step (M2) of the above algorithm, are {\em pairs} of {\em bare} plastic strengths $(x^-_{\gamma_n},x^+_{\gamma_n})$, which in combination with the external stress $\Sigma_n$ determine the minimum dressed plastic strength $\tilde{x}_n$. However, it is the evolution of the {\em dressed} plastic strengths that determines the end of an avalanche and hence drives the stochastic process of stress relaxation from one record to the next. Depending on the direction of the local yield event, the external stress increases or decreases by a fixed amount $\Delta \Sigma$, thereby making it easier or harder to fulfill the termination condition (M3) for an avalanche
\footnote{The non-monotonic change of $\Sigma_n$ distinguishes also the stochastic evolution of our mean-field model from a class of record breaking processes which incorporate a linear trend, as considered in \cite{ledoussal2009lineartrend,schimmenti2021crecords}, analyzed further in \cite{Borovkov_1999,Franke2010records,wergen2011correlations,franke2012correlations}, and reviewed in \cite{Wergen2013record_review}. Historically, such record-breaking process with a drift were first introduced by Ballerini and Resnick \cite{Ballerini_Resnick_1985, Ballerini_Resnick_1987}.}. 

Lastly, let us stress again that the main ingredient of the stress relaxation exhibited by our EPM is its directional nature. This is implemented in a minimal manner by associating with each site $\alpha$ of the lattice a pair of plastic strengths. The dynamics of these pairs drives the record-breaking process: The pair of least stable plastic strengths $(x^-_n, x^+_n)$ are the lowest instability thresholds in the direction of loading and opposite to it. In addition, their values are coupled to the external stress $\Sigma_n$, which evolves in a fluctuating manner. 

The inclusion of the directional aspects of stress relaxation under mechanical loading and its implication for the strain-driven Kovacs effect, distinguishes our approach from earlier ones, where the relaxation process has been described by a directionless scalar parameter \cite{sekimoto2002memory,sekimoto2009internal,amir2012relaxation,lahini2017kovacs, murphy2020kovacs-granular,mandal2021stress-relax,pineda2023strain,mandal2025kovacs}.      

\subsection{Stress-relaxation in the limit of large lattice sizes}

Having described the dynamics of local yield events in the mean-field model, we turn next to a description of the process of stress relaxation. The evolution of the bare and dressed gaps shown in Fig.~\ref{fig:gap-evol} and the suppression of fluctuations with increasing system sizes $\vert \Lambda \vert$ suggests that there is a regime where the dynamics is self-averaging. We will refer to this as the {\em hydrodynamic regime}, and characterize the magnitude of relevant quantities in orders of the reciprocal lattice size $\vert \Lambda \vert^{-1}$, which will set a microscopic scale.   

Recall that during local yield events, plastic strengths undergo renewals with values drawn from a Weibull distribution, cf. \eqref{eqn:weibull} with scale parameter $\lambda$, which is of order one. Since we neglect internal stresses, all bare plastic strengths $x^\pm_\alpha$ are positive and of order one as well. Likewise, we shall assume that the spacing $\delta \varepsilon$ of local elastic branches is also of order one. This implies that $\Delta \Sigma$ is of order $\vert \Lambda \vert^{-1}$, cf. \eqref{eqn:delta-sigma-def}. 

We will treat all quantities of order $\vert \Lambda \vert^{-1}$ and smaller as microscopic. 
We are making the assumption that changes in external stress due to local yield events are microscopic. Therefore, a large number of local yield events are needed in order to produce macroscopic stress changes. By considering a dynamic regime where the sizes of avalanches remain of order one, macroscopic changes in the stress will be due to the nucleation of many local yield events whose total number will scale as $\vert \Lambda \vert$. The hydrodynamic description emerges when we consider collections of successive avalanches so that the minimal dressed plastic strength, i.e. the dressed gap, changes as 
\begin{equation}
   \tilde{x}_{n} \to \tilde{x}_{n + \delta n} = \tilde{x}_{n} + \delta \tilde{x}. 
   \label{eqn:tildex-evol} 
\end{equation}
As we will show next, \eqref{eqn:tildex-evol}  can be cast into the form of a differential equation with $\tau = n/\vert \Lambda \vert$ playing the role of (material) time. This differential equation turns out to play a role similar  to the {\em gap equation} that was originally introduced in the context of the Bak-Sneppen model \cite{Paczuski96} and was later revisited by Korchinski et al. within the context of stress relaxations in amorphous solids \cite{korchinski2025thermal}. We will therefore refer to the continuum limit of \eqref{eqn:tildex-evol} as the gap equation.  We turn next to the derivation of the gap equation in the hydrodynamic limit.   

\subsection{The gap-plane, the admissibility quadrant and cavitation}
\label{subseq:gap-plane-cavitation}

We formulate the gap equation in terms of the pair of bare gaps $(x^-_n, x^+_n)$, whose evolution takes place on the {\em gap-plane}, as shown in Fig.~\ref{fig:gap-plane-cavitation}. 
Since  in the mean-field approximation internal stresses are absent, the plastic strengths $x^\pm_\alpha$ are all non-negative. With $n$ marking the end of an avalanche, the plastic strengths $(x^-_\alpha, x^+_\alpha)$ of all sites $\alpha \in \Lambda$ must lie in the interior of the quadrant  
\begin{equation}
\mathcal{S}_n = \{ (x^-_\alpha, x^+_\alpha): x^-_\alpha \ge x^-_n, x^+_\alpha \ge x^+_n \},
\end{equation}
which is shaded in dark blue. 

\begin{figure}[h]
\includegraphics[width=\columnwidth]{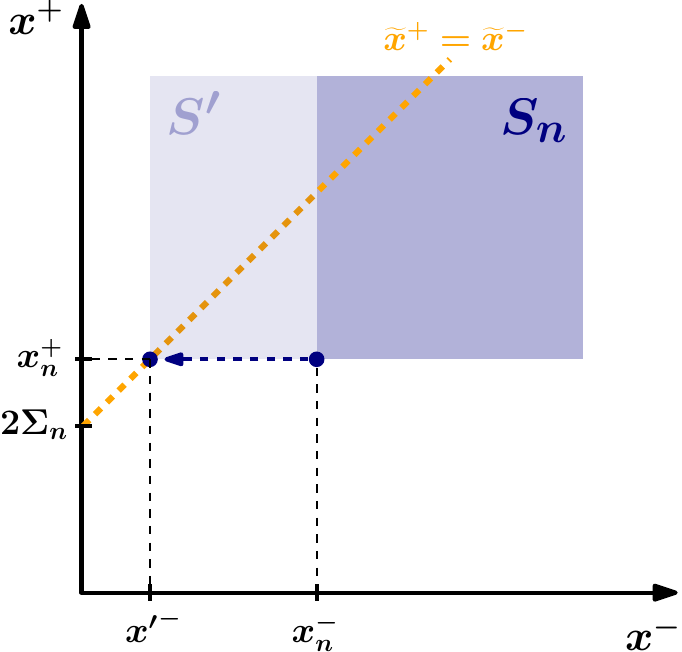}
\caption{{\bf The admissibility quadrant and cavitation.} The pair $\bm{x}_n = (x^-_n, x^+_n)$ denotes the location of the gap at the end of a thermal avalanche, where $n$ is the cumulative number of local yields events.  Under conditions of isophragmic aging and at stress $\Sigma_n$, the dressed forward and reversed gaps $\tilde{x}^\pm_n$ are equal so that $x^+_n = x^-_n + 2 \Sigma_n$. This defines the isophragmic aging line on the gap plane, indicated in orange. A subsequent avalanche will terminate at the first step $n' > n$ such that $\min(\tilde{x}^-_{n'}, \tilde{x}^+_{n'}) > \min(\tilde{x}^-_{n},\tilde{x}^+_{n})$. In the figure, $\bm{x}_n$ lies below the isophragmic aging line and therefore $\min(\tilde{x}^-_{n},\tilde{x}^+_{n}) = \tilde{x}^+_n = x^+_n - \Sigma_n$. Suppose that the next avalanche terminates at $n'$. This implies that $x^+_{n'} > x^+_{n}$ and $x^-_{n'} > {x'}^-$, where ${x'}^- = \max(0, x^+_n - 2\Sigma_n)$. Thus $\bm{x}_{n'}$ must lie in the quadrant $\mathcal{S}_{n'} = \mathcal{S} \cup \mathcal{S}_n$. The extension $\mathcal{S}'$ of $\mathcal{S}_n$ to $\mathcal{S}_{n'}$ is indicated by the dashed arrow. We refer to $\mathcal{S}'$ as a {\em cavity}. Refer to the text for further details. 
} 
\label{fig:gap-plane-cavitation}
\end{figure}

Consider a triple $(x^-_n, x^+_n, \Sigma_n)$ at the beginning of an avalanche at time $n$. 
Without loss of generality, assume that $\Sigma_n \ge 0$. Consider the case where $\tilde{x}^+_n < \tilde{x}^-_n$, so that the current record value of the minimum dressed plastic strength is given as $\tilde{x}_n = \tilde{x}^+_n$. The dashed line in orange represents the pairs of plastic strengths $(x^-_n, x^+_n)$, for which $\tilde{x}^-_n =   
\tilde{x}^+_n$, i.e. 
\begin{equation}
 x^+_n = x^-_n - 2 \Sigma_n.
 \label{eqn:isotropic-aging-line}
\end{equation}

Each value of $\Sigma$ \eqref{eqn:isotropic-aging-line} defines a line in the gap-plane on which dressed gaps are equal. We will refer to this as the {\em isophragmic aging line} at stress $\Sigma$. Since we assumed that $\tilde{x}^+_n < \tilde{x}^-_n$, the gap pair $(x^-_n, x^+_n)$ lies below the isophragmic aging line of $\Sigma_n$, 
as shown in Fig.~\ref{fig:gap-plane-cavitation}. During the subsequent thermal avalanche local yield events will continue until the first time $n' =n + \delta n$ such that $\tilde{x}_{n'} > \tilde{x}_n$. 

Consider a {\em single} site $\alpha$ with plastic strengths in the vicinity of $(x^-_n, x^+_n)$. The site $\alpha$ will keep renewing its pair of plastic strengths until it draws a pair $(y^-, y^+)$ as a result of which the minimum dressed plastic strength of the EPM  is larger than $\tilde{x}_{n}$. We determine next the region in the gap plane where the successfully renewed plastic strengths of $\alpha$ must lie. 

Recall that the contributions of the renewal of single sites to the macroscopic stress are assumed to be of order $\vert \Lambda \vert^{-1}$, and hence are negligible. In terms of the individual bare plastic strengths $(x^-_\alpha, x^+_\alpha)$, the condition for a successful renewal therefore becomes 
\begin{equation}
 x^+_\alpha \ge x^+_n, \quad \quad \mbox{and} \quad \quad x^-_\alpha \ge {x'}^-,
 \label{eqn:isotropic-aging}
\end{equation}
where 
\begin{equation}
 {x'}^- = \max \left \{ 0, x^+_n - 2 \Sigma_n \right \}. 
 \label{eqn:termination-area}
\end{equation}

The plastic strengths satisfying \eqref{eqn:isotropic-aging} thus lie in a quadrant-like region that is formed from the augmentation of $\mathcal{S}_n$ by the set
\begin{equation}
 \mathcal{S}' =  \{ (x^-_\alpha, x^+_\alpha): {x'}^- \le x^-_n \le x^-_\alpha, \, \, x^+_n \le x^+_\alpha   \}, 
\end{equation}
as  shown in Fig.~\ref{fig:gap-plane-cavitation}. 


With the change in stress as a result of these renewals assumed to be negligible, the region of plastic strengths corresponding to a successful renewal of site $\alpha$ will be almost identical to $\mathcal{S}' \cup \mathcal{S}_n$. In other words, the pair of plastic strengths at $\alpha$ will be renewed until 
$(y^-, y^+) \in \mathcal{S}' \cup \mathcal{S}_n$. We will refer to the set $\mathcal{S}' \cup \mathcal{S}_n$ as the {\em admissibility region} or  {\em admissibility quadrant} for the triple $(x^-_n, x^+_n, \Sigma_n)$.

Since initially $\tilde{x}^+_n < \tilde{x}^-_n$, the domain of admissible renewal sites $(y^-, y^+)$ was augmented by the finite strip $\mathcal{S}'$.
This means that although just prior to the avalanche the support of the set of plastic strengths $(x^-_\alpha, x^+_\alpha)$ had been $\mathcal{S}_n$, the moment sites in $\mathcal{S}_n$ start to undergo local yield events, the admissibility region changes to $\mathcal{S}' \cup \mathcal{S}_n$. We will refer to such abrupt changes of the gap as {\em cavitation}. Thus 
a {\em cavity} $\mathcal{S}'$ has opened up which will be populated with plastic strengths. 
Specifically, a fraction of sites will populate this cavity upon termination of their renewals. Moreover, by making $\vert \Lambda \vert$ sufficiently large, the total number of sites in the cavity can be made arbitrarily large as well. As a result, in the limit of large system sizes, there will be a large number of sites arbitrarily close to either the left or the lower boundary of $\mathcal{S}'$. Thus on a time scale $\delta n/\vert \Lambda \vert$ that is of order $\vert \Lambda \vert^{-1}$, the cavity will be populated densely. We conclude that once a cavity opens up, it is populated rapidly and on a time scale that gets shorter with increasing system size. 

To summarize, since the initial gap pair $(x^-_n, x^+_n)$ shown in Fig.~\ref{fig:gap-plane-cavitation} is below the isophragmic aging line, stress relaxation will cause the formation of a cavity and its rapid population. As a result, the gap pair moves almost instantly to $({x'}^-, x^+_n)$, as indicated by the dashed arrow in the figure. 

Note that each $\Sigma_n$, defines a set of points  $({x'}^-, x^+_n)$ on the gap plane,  given by \eqref{eqn:termination-area}. We will refer to this set of points as the {\em cavitation line} at $\Sigma_n$. As a result of cavitation, gaps $(x^-_n, x^+_n)$ to the right of the cavitation line, i.e. when $\tilde{x}^+_n < \tilde{x}^-_n$, give rise to the formation of a cavity with a rapid {\em horizontal}  movement of the gap pair onto the cavitation boundary, as indicated in Fig.~\ref{fig:gap-plane-cavitation}. Likewise, for for gaps $(x^-_n, x^+_n)$ above the cavitation line,  i.e. when $\tilde{x}^+_n > \tilde{x}^-_n$, the population of the cavity will cause the gap pair to rapidly move {\em vertically} onto it, i.e.  at constant $x^-$. 

As we will work out in Section \ref{subseq:analytical-results}, the set of points $(x^-_n, x^+_n)$ on the vertical segment of cavitation line, i.e. the points with $x^-_n = 0$ and $x^+_n < 2\Sigma_n$, will initially undergo a phase of unidirectional aging:  for these points $\tilde{x}^-_n > \tilde{x}^+_n$ (and we have assumed $\Sigma_n > 0$), and hence thermal avalanches will be triggered by forward local yield events only. Note that for all other points on the cavitation line the dressed gaps are equal, $\tilde{x}^-_n = \tilde{x}^+_n$, and therefore these will undergo isophragmic aging. 

\subsection{Isophragmic aging and the admissibility quadrant}



Our numerical results suggest that the isophragmic aging regime once attained will be preserved for all later times, as long as we do not change the loading conditions, cf. Fig.~\ref{fig:gap-evol}. We will provide a detailed microscopic description underlying the isophragmic aging  at the end of this section. Here we note however, that the aging dynamics involves two time scales. A fast time scale of order $n \sim 1$ over which the isophragmic aging condition is stochastically maintained with fluctuations $ \vert \tilde{x}^+_n - \tilde{x}^-_n \vert$, vanishing as  $ 1/\vert \Lambda \vert $ with increasing system size $\vert \Lambda \vert$. This is coupled to a slow time scale with $n \sim \vert \Lambda \vert$ over which the stress relaxes and the gaps $x^\pm_n$ evolve. In the following we will therefore assume that the isophragmic aging condition is maintained for all times and focus on the slow evolution of the stresses and gaps.  



By coupling the dynamics of the external stress $\Sigma_n$ to that of the bare gaps $x^\pm_n$, the isophragmic aging condition \eqref{eqn:isotropic-aging}
restricts the flow of $(x^-_n,x^+_n)$ in the gap-plane and thus becomes a constraint. Note in particular that when $\tilde{x}^+_n = \tilde{x}^-_n = \tilde{x}_n$, this implies that all pairs of plastic strengths $(x^-_\alpha, x^+_\alpha)_{\alpha \in \Lambda}$ have to be located in the quadrant $\mathcal{S}_n$ in the gap plane given by 
\begin{equation}
 \mathcal{S}_n = \left \{ (y^-, y^+) : y^- \ge x^-_n, \, y^+ \ge x^+_n \right \}, 
 \label{eqn:admissibility-iso}
\end{equation}
whose corner point $(x^-_n,x^+_n)$ lies on the isophragmic aging line of $\Sigma_n$, as indicated in Fig.~\ref{fig:gap-equation-general}. As already shown, the set $\mathcal{S}_n$ given by \eqref{eqn:admissibility-iso},  is the {\em admissibility region} of plastic strengths in the isophragmic aging regime.

\begin{figure}[t!]
\includegraphics[width=\columnwidth]{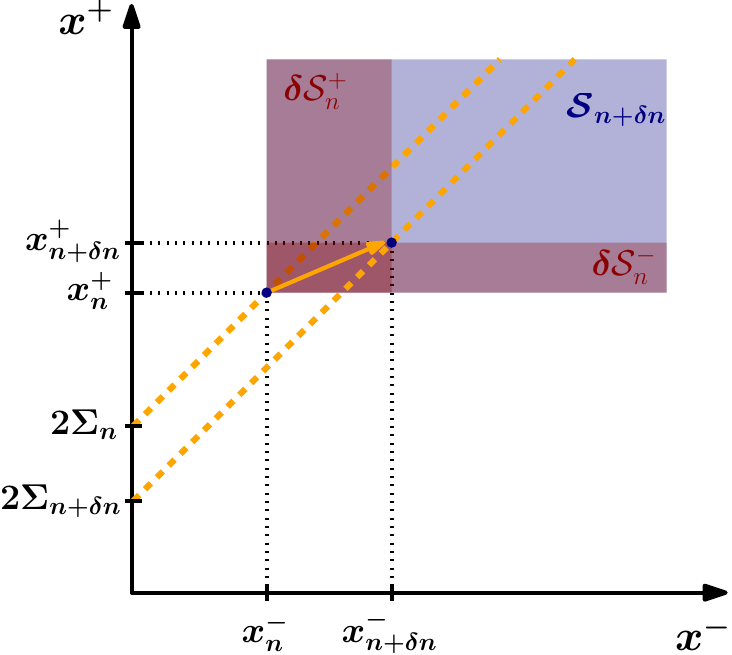}
\caption{{\bf Isophragmic aging and the gap equation.} Under isophragmic aging condition the minimal dressed forward and reverse gaps remain equal so that $\tilde{x}^+_n = \tilde{x}^+_n$ at the beginning of each avalanche. On the gap plane this implies that at any stress $\Sigma_n$, the gap $\bm{x}_n = (x^-_n,x^+_n)$ has to remain on the isophragmic aging line $x^+_n = x^-_n + 2\Sigma_n$ (dashed orange line). Suppose that under a series of avalanches the gap has moved from $\bm{x}_n$ to $\bm{x}_{n + \delta n}$, as indicated in the figure. This implies that all sites $\alpha$ with pairs of plastic strengths lying in the union of the two strips $\delta \mathcal{S}^\pm_n$ must have undergone a series of local yield events. As a result of these events, all plastic strengths must now lie in the admissibility quadrant $\mathcal{S}_{n + \delta n}$. At the same time, the local yield events change the stress to $\Sigma_{n + \delta n}$. The conditions of isophragmic aging require that $\bm{x}_{n + \delta n}$ lies on the isophragmic aging line of $\Sigma_{n + \delta n}$.
} 
\label{fig:gap-equation-general}
\end{figure}

\subsection{The gap equation}
\label{subsec:gap-equation}

We turn now to a derivation of the gap equations for the mean-field EPM in the hydrodynamic limit and under conditions of isophragmic aging. Unidirectional aging is a special case, which we will handle in Section \ref{subseq:analytical-results}. 

Fig.~\ref{fig:gap-equation-general} illustrates our approach. 
At the beginning of the avalanche at time $n$, we assume that the external stress and gaps are given by the triple $(x^-_n, x^+_n, \Sigma_n)$, so that the population of plastic strengths is confined to the admissibility region $\mathcal{S}_n$ whose bottom left corner is given by  $(x^-_n, x^+_n)$. We are particularly interested in sites $\alpha$ with $(x^-_\alpha, x^+_\alpha)$ close to the boundaries of this quadrant, as indicated by the union of the strip-like regions shaded red and blue in Fig.~\ref{fig:gap-equation-general}. Denote these strips as $\delta \mathcal{S}^-_n$ and $\delta \mathcal{S}^+_n$. They  are defined as the pairs of plastic strengths $(x^-_\alpha, x^+_\alpha)$ of sites $\alpha$ for which $x^-_n \le x^-_\alpha < x^-_n + \delta x^-_n$ or $x^+_n \le x^+_\alpha < x^+_n + \delta x^+_n$, as indicated by the purple regions in  Fig.~\ref{fig:gap-equation-general}. In the following, it will be important to keep in mind that in the limit of
large system sizes $\vert \Lambda \vert$, the two strips $\delta \mathcal{S}^\pm_n$ will be densely populated. 

Assume next that under isophragmic aging all sites in $\delta \mathcal{S}^-_n \cup \delta \mathcal{S}^+_n$ undergo local yield events. As a result, 
\begin{align}
 n &\to n + \delta n, \nonumber \\
 (x^-_n, x^+_n) &\to 
 (x^-_n + \delta x^-_n, x^+_n + \delta x^+_n), \nonumber \\
 \Sigma_n &\to 
 \Sigma_n + \delta \Sigma_n,
\end{align}
with $\delta \Sigma_n$ such that the 
isophragmic aging conditions is maintained, 
\begin{equation}
 \delta x^+_n - \delta x^-_n = \delta \Sigma_n. 
 \label{eqn:delta-isotropic}
\end{equation}
As a result of these yield events, all sites $\alpha$ with $(x^-_\alpha, x^+_\alpha) \in \delta \mathcal{S}^-_n \cup \delta \mathcal{S}^+_n $  will have acquired new plastic strengths $(y^-_\alpha, y^+_\alpha) \in \mathcal{S}_{n + \delta n}$. 

In the limit of large system sizes, it is natural to represent the set of all plastic strengths by their (empirical) distribution. We thus take the point of view that the plastic strengths  $\{ (x^-_\alpha, x^+_\alpha) \}_{\alpha \in \Lambda}$ at time $n$ are sampled from a parent distribution with support on $\mathcal{S}_n$. The evolution from $\mathcal{S}_n$ to $\mathcal{S}_{n + \delta n}$, induces a corresponding evolution in its parent distribution. Specifically, the subset of sites $\alpha$  with $(x^-_\alpha, x^+_\alpha) \in \delta \mathcal{S}^-_n \cup \delta \mathcal{S}^+_n$ will renew their bare plastic strengths from a renewal distribution as a result of which their new values $(y^-_\alpha, y^+_\alpha)$ all finally lie in  $\mathcal{S}_{n + \delta n}$. These renewals alter the parent distribution.  We will refer to this as {\em aging} of the parent distribution and describe its evolution in detail in the next section. In the following, we assume that the parent distribution of plastic strengths at time $n$ is given.   

We assume next that $\delta x^\pm_n$ and $\delta \Sigma_n$ are much smaller than $x^\pm_n$ and $\Sigma_n$ and hence will be treated as infinitesimals.  This means that the total number $\delta \nu$ of sites that will undergo yielding is given in terms of the densities $f^\pm_n$ of sites in the strips $\delta \mathcal{S}^\pm_n$ as
\begin{equation}
 \delta \nu = \delta \nu^- + \delta \nu^+ = \vert \Lambda \vert \, \left ( f^-_n \delta x^-_n +  f^+_n \delta x^+_n \right ).
 \label{eqn:delta-nu-pm}
\end{equation}
We are thus neglecting the sites in the intersection $\delta \mathcal{S}^-_n \cap \delta \mathcal{S}^+_n$, which give contributions of higher order, i.e. $\delta x^-_n \delta x^+_n$.

With the admissibility region $\mathcal{S}_n$ given by \eqref{eqn:admissibility-iso}, let $\mathcal{S}_{n + \delta n}$ be the corresponding region at $n + \delta n$. For the renewal distribution $r(y)$ given by \eqref{eqn:weibull}, define the  probability $P_n$ of a successful renewal as 
\begin{equation}
 P_n = \int_{\mathcal{S}_n} \, r(y^-) \, r(y^+) {\rm d} y^- {\rm d} y^+ = R(x^-_n) \, R(x^+_n),
\end{equation}
where, $R(x) = {\rm Prob} \left \{ y \ge x \right \}$ is the cumulative renewal distribution, cf. \eqref{eqn:weibull}, 
\begin{equation}
  R(x) = \int_x^\infty \, r(y)  {\rm d} y = e^{-\left ( \frac{ x}{\lambda} \right )^\beta}.
\end{equation}
Since we are assuming that $\delta x^\pm_n$ are infinitesimal, $P_n$ and $P_{n + \delta n}$ will differ by an infinitesimal amount, which we will therefore neglect. 

The average number of failed renewal attempts that a site in the purple shaded strips in 
Fig.~\ref {fig:gap-equation-general} will undergo before the renewal is successful is given by $1/P_n$. Note that while the number of renewals of individual sites will fluctuate considerably from site to site, the quantity we are interested in is the total number of renewal attempts of all sites $\alpha$ in the boundary strip  $\mathcal{S}_{n + \delta n} \setminus \mathcal{S}_n = \delta S^-_n \cup \delta S^+_n$. 
It is this total that will determine the change in stress $\delta \Sigma_n$.

The total number of {\em sites} undergoing a local yield event is given by \eqref{eqn:delta-nu-pm}. Thus on average the total number of {\em local yield events} that they trigger will be
\begin{equation}
  \delta n = \frac{\vert \Lambda \vert}{P_n} \, \left ( f^+_n \delta x^+ + f^-_n \delta x^- \right ).
  \label{eqn:deltan}
\end{equation}
It is apparent that $\delta n$ is proportional to $\vert \Lambda \vert$. 
As we show next, in the hydrodynamic regime we are interested in, the fluctuations of $\delta n$ can be neglected, so that we replace $\delta n$ by its average, \eqref{eqn:deltan}.  

Turning to the change in stress $\delta \Sigma_n$, recall that each local yield event in the forward, respectively reverse direction  gives rise to a stress decrease, respectively increase by an amount $\Delta \Sigma$. 
Denote by $\eta_n$ the fraction of failed renewals that are in the forward direction. We then find that 
\begin{align}
 \delta \Sigma_n &= \left (\delta \nu^- - \delta \nu^+ \right ) \Delta \Sigma \nonumber \\
   &+ \left (\delta \nu^+ + \delta \nu^- \right ) \,  \left ( \frac{1}{P_n} - 1 \right ) \, ( 1 - 2 \eta_n) \, \Delta \Sigma.
   \label{eqn:deltaSigma}
\end{align}
Here the first term on the RHS of \eqref{eqn:deltaSigma} is the net contribution to the change in external stress due to the first renewal attempt of sites undergoing local yield events. Depending on their location in the region $\mathcal{S}_n \setminus \mathcal{S}_{n + \delta n}$, each of these contributes to a reduction or increase of the external stress by $\Delta \Sigma$. The second term is the contribution from the subsequent ``facilitated'' yield events, i.e. those resulting from their failed first renewals (hence the $1$ subtracted from $1/P_n$, since the initiating events are being accounted for in the first term). Their total number is given by the products of the first two factors of this term, while the bias $1 - 2 \eta_n$ takes care of their net contribution to the external stress. We will refer to the combination
\begin{equation}
\chi = \left ( \frac{1}{P} - 1 \right ) \, ( 1 - 2 \eta)
\label{eqn:chidef_first}
\end{equation}
as the {\em failed renewal bias}, and rewrite \eqref{eqn:deltaSigma} as  
 \begin{align}
 \delta \Sigma_n &= \left (f^-_n \delta x^-_n - f^+_n \delta x^+_n \right ) \, \vert \Lambda \vert \Delta \Sigma \nonumber \\
   &+ \left (f^+_n \delta x^+_n + f^-_n \delta x^-_n \right ) \,  \chi_n \, \vert \Lambda \vert \Delta \Sigma.
   \label{eqn:deltaSigma-hydro}
\end{align}
From \eqref{eqn:delta-sigma-def} we see that $\vert \Lambda \vert \Delta \Sigma$ is of order one. 
The only expression in \eqref{eqn:deltaSigma-hydro} that can  grow without bounds is $1/P_n$ in the failed renewal bias term $\chi_n$, cf. \eqref{eqn:chidef_first}. As the gaps get larger, $P_n$ becomes smaller and thus $1/P_n$ increases, meaning that eventually $P_n$ becomes of order $\vert \Lambda \vert^{-1}$ or smaller.  However, by taking $\vert \Lambda \vert $ sufficiently large we can ensure that $\vert \Lambda \vert P_n$ remains of order $\vert \Lambda \vert$ initially. Thus a Poisson regime of rare events, where $\vert \Lambda \vert P_n$ is of order one,  can always be avoided by making the system size sufficiently large \footnote{Note however that as the gaps increase,  the success probability $P$ will become exponentially small. This implies that the system size has to accordingly grow exponentially.}. Conversely, given a system size $\vert \Lambda \vert$, there is a cross-over time $N_{\vert \Lambda \vert}$ such that for $n > N_{\vert \Lambda \vert}$ we have $\vert \Lambda \vert P_n \sim 1$, or equivalently avalanche sizes become comparable with the system size. To summarize, by making the system size sufficiently large, we can confine ourselves to a dynamical regime where this cross-over time has not been reached yet. This is the dynamic regime that we will be interested in. Accordingly, in this regime the terms multiplying $\delta x^\pm$ in \eqref{eqn:deltaSigma-hydro} are all of order one. This justifies treating $\delta x^\pm$ as well as $\delta \Sigma$ as infinitesimals of the same order.

\begin{figure}[h]
\includegraphics[width=\columnwidth]{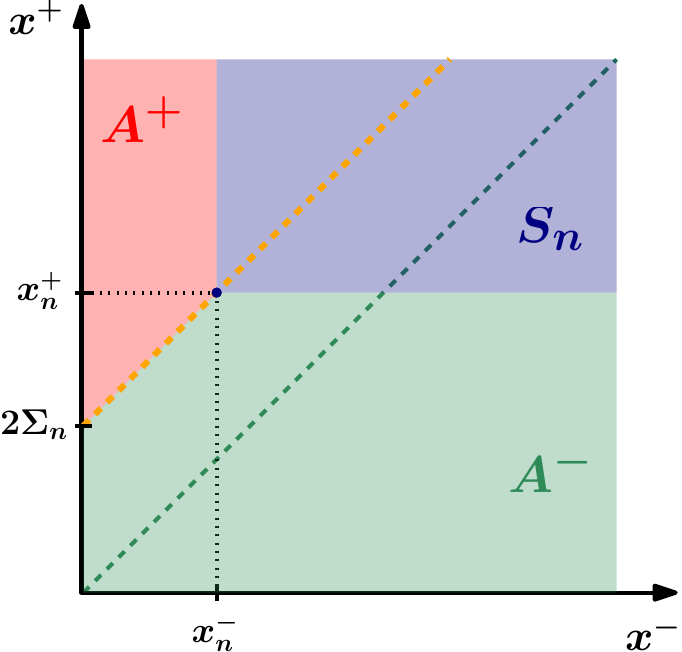}
\caption{{\bf The sign of the external stress induces a renewal bias.} Suppose that $\Sigma_n > 0$ and let the gap $\bm{x}_n = (x^-_n, x^+_n)$ be  on the isophragmic aging line (orange dashed line). The admissibility quadrant $\mathcal{S}_n$ and the isophragmic aging line partition the region outside of $\mathcal{S}_n$ into the two domains $A^+$ and $A^-$. Consider sites $\alpha$ that are very close to the boundary between $\mathcal{S}_n$ and the two domains $A^+$ or $A^-$, i.e. the sites located in the strips $\delta \mathcal{S}^\pm_n$, defined in Fig.~\ref{fig:gap-equation-general}. Once these sites yield, their plastic strengths have to be replaced by pairs $\bm{y} = (y^-,y^+)$. These replacements fail if $\bm{y} \notin \mathcal{S}_n$ and constitutes a failed renewal. Either $\bm{y}$  belonged to $A^+$ or $A^-$, but in either case has to be renewed once more. If $\bm{y} \in A^+$ then $\tilde{y}^+ > \tilde{y}^-$ and hence the next renewal gives rise to an increase of external stress by an amount of $\Delta \Sigma$. Conversely, if $\bm{y} \in A^-$, the external stress decreases by $\Delta \Sigma$.  Since the forward and reverse plastic strengths are assumed to be drawn independently from an identical distribution, the probabilities that $y^+ > y^-$ or $y^+ < y^-$ are equal. The pair of plastic strengths of a failed renewal is equally likely to lie below or above the bi-sector $y^+ = y^-$, indicated by the dashed green line. Since $\Sigma_n > 0$, the region $A^-$ extends into the region above the bi-sector. Hence given that a renewal failed, it is more likely to reduce the stress than to increase it. This is the stress-dependent renewal bias, and it gives rise to the stress relaxation by thermal avalanches. Refer to text for further details.    
} 
\label{fig:gap-equation-renewals}
\end{figure}

We next turn to the bias term $1 - 2\eta_n$ in\eqref{eqn:chidef_first}. Fig.~\ref{fig:gap-equation-renewals} shows the gap plane at $n$ with $(x^-_n, x^+_n)$ defining the admissibility region $\mathcal{S}_n$. Recall that the dashed orange line is the isophragmic aging line at $\Sigma_n$ which separates the regions where $\tilde{x}^-_\alpha > \tilde{x}^+_\alpha$ and vice versa. Any failed renewal lies in the complement $\mathcal{S}^c_n$ of $\mathcal{S}_n$, which can be partitioned into the sets $A^+$ and $A^-$, as shown. The set $A^+$ is locus of failed renewal attempt $(y^-,y^+)$ for which $\tilde{y}^- < \tilde{y}^+$ so that the next renewal is triggered by the reverse threshold $y^-$, giving rise therefore to an increase of the external stress by $\Delta \Sigma$. Likewise,       
$A^-$ is the set of sites of failed renewals that trigger a renewal by a forward yield event, since $\tilde{y}^+ < \tilde{y}^-$, and thereby give rise to a decrease of the stress by $\Delta \Sigma$. 

The dashed line in green is the bi-sector $y^- = y^+$. Observe that since the reverse and forward plastic strengths are drawn independently from the same distribution $r$, the probability that a renewed pair lies above or below the bi-sector is $1/2$. From Fig.~\ref{fig:gap-equation-renewals} we therefore see that for $\Sigma_n > 0$, part of the bi-sector is within the region $A^-$. Hence, repetitions of failed renewals are more likely to decrease the stress. The opposite is the case for $\Sigma_n < 0$, in which case part of the bi-sector is within $A^+$ and renewals will tend to increase the stress. Thus under isophragmic aging, the position of the bi-sector relative to the regions $A^-$ or $A^+$ introduces a drift into the stochastic stress relaxation process, which drives the external stress towards zero. 

It is not hard to see that this stress-induced renewal bias applies to the full model with stress redistribution as well, i.e. it is not an artifact of the mean-field model. This is the microscopic feed-back mechanism governing the stress relaxation in our EPM. As we have already seen, this relaxation mechanism maintains also the isophragmic aging regime  once it has been attained. 

The probability of a failed renewal triggering a stress reduction is given by the conditional probability 
\begin{equation}
 \eta_n = {\rm Prob} \left \{ A^- \,  \vert \,  S^c_n \right \}, 
  \label{eqn:eta-n}
\end{equation}
so that the probability of a stress increase following a failed renewal is ${\rm Prob} \left \{ A^+ \,  \vert \,  S^c_n \right \}  = 1 - \eta_n$. The bias factor $ {\rm Prob} \left \{ A^+ \,  \vert \,  S^c_n \right \} -  {\rm Prob} \left \{ A^- \,  \vert \,  S^c_n \right \} = 1 - 2\eta_n$ can be worked out from the renewal distribution $r$ given by \eqref{eqn:weibull}, using \eqref{eqn:eta-n}. From Fig.~\ref{fig:gap-equation-renewals} and \eqref{eqn:eta-n} it is clear that $\eta_n$ is a function of $x^+_n$ and $x^-_n$.   

An explicit analytical expression for $\eta_n$ is not available for the Weibull distribution with general $\beta$, except for the case $\beta = 1$ when the Weibull distribution reduces to the exponential distribution.  
For future use, we state here the result for $\beta = 1$,    
\begin{equation}
 1 - 2\eta_n = - \, {\rm sgn} \left (x^+_n - x^-_n \right ) \, 
 \frac{ 1- e^{ - \vert x^+_n - x^-_n \vert /\lambda}}{ 1- e^{ - (x^+_n + x^-_n ) /\lambda}}. 
 \label{eqn:bias-term}
\end{equation}

Combining now \eqref{eqn:delta-isotropic} and \eqref{eqn:deltaSigma-hydro},
we arrive at the following condition:
\begin{align}
&\delta x^-_n \, \left [ 1 + 2 \vert \Lambda \vert \, \Delta \Sigma \, f^-_n \left (
  1 + \chi_n \right ) \right ] \nonumber \\
+ \, &\delta x^+_n \, \left [ -1 + 2 \vert \Lambda \vert \, \Delta \Sigma \, f^+_n \left (
  -1 + \chi_n \right ) \right ]  = 0.  
  \label{eqn:pre-gap-eq}
\end{align}
Eq.~\eqref{eqn:pre-gap-eq} can be simplified by introducing the quantities
\begin{align}
 f_n &= \frac{1}{2} \left ( f^-_n - f^+_n \right ), \nonumber \\
 \phi_n &= \frac{1}{2} \left ( f^-_n + f^+_n \right ), 
 \label{eqn:fphidef}
\end{align}
along with 
\begin{equation}
 a_n = 1 + 2 \vert \Lambda \vert \, \Delta \Sigma \, \left ( \phi_n 
 +    f_n  \, \chi_n \right ),
 \label{eqn:adef}
\end{equation}
and
\begin{equation}
 b_n = 2 \vert \Lambda \vert \, \Delta \Sigma \, \left (f_n 
 +   \phi_n \, \chi_n \right ), 
 \label{eqn:bdef}
\end{equation}
yielding
\begin{equation}
 \left ( \begin{array}{c} \delta x^-_n \\ \delta x^+_n  \end{array} \right )
 \, \cdot \, \left [ a_n \, \left ( \begin{array}{r} 1 \\ -1  \end{array} \right )
                    + b_n \, \left ( \begin{array}{c} 1 \\ 1  \end{array} \right )
 \right ] = 0.
\end{equation}
This implies that 
\begin{equation}
 \left ( \begin{array}{c} \delta x^-_n \\ \delta x^+_n  \end{array} \right ) = \delta s \,  \left (
 \begin{array}{c} a_n-b_n \\  a_n + b_n  \end{array}
 \right ),
 \label{eqn:deltax}
\end{equation}
where $\delta s > 0$, is a proportionality constant that can be determined as follows. Rewriting \eqref{eqn:deltan} in vector form as 
\begin{equation}
 \delta n = \frac{ \vert \Lambda \vert}{P_n} \, \left ( \begin{array}{c} 
                                                       f^-_n \\ f^+_n 
                                                      \end{array} \right ) \, \cdot \, 
 \left ( \begin{array}{c} \delta x^-_n \\ \delta x^+_n  \end{array} \right ),                                                     
\end{equation}
and using \eqref{eqn:fphidef} and \eqref{eqn:deltax}, we obtain
\begin{equation}
 \delta n = 2 \frac{\vert \Lambda \vert }{P_n} \, \left ( a_n \phi_n - b_n f_n \right ) \, \delta s.
\end{equation}
Finally, rescaling the time by $\delta \tau = \delta n / \vert \Lambda \vert$, we arrive at the gap equation
\begin{equation}
 \frac{\rm d}{ {\rm d}\tau}  \left ( \begin{array}{c}
                                         x^- \\  x^+
                                       \end{array}
                                \right )
= \frac{1}{2}\, \frac{P}{a\phi - bf} \, 
\left [ a\, \left ( \begin{array}{c} 
                 1 \\ 1
                \end{array}
\right )  - b \,  \left ( \begin{array}{r} 
                 1 \\ -1
                \end{array}
\right ) 
\right ].
\label{eqn:gapeq}
\end{equation}

The functions $\phi$ and $f$ describe the densities of bare plastic strengths in the strips $\delta \mathcal{S}^\pm_\tau$, cf. Fig.~\ref{fig:gap-equation-general}. As we will show in the next section, they depend only on the gap location. In other words, their  dependence on time $\tau =  n/\vert \Lambda \vert$ is implicit. Therefore, the terms $a,b$ and $P$ on the RHS of \eqref{eqn:gapeq} depend also only on the gap location, and hence have an implicit $\tau$-dependence. Consequently, the gap equation  \eqref{eqn:gapeq} is an autonomous system of non-linear ODEs.  

\subsection{Microscopic dynamics underlying isophragmic aging}
\label{subsec:microscopic}

We have derived the gap equations and the evolution of the external stress under the assumption  that the isophragmic aging condition, once it is attained, is maintained throughout the aging process as long as the external loading conditions are not changed. In the following, we describe how the isophragmic aging process is maintained at the microscopic level of the stress relaxation algorithm. 

We observe the stress relaxation from avalanche to avalanche and use the index $k$ to label the avalanches. We denote the time at the beginning of the $k$th avalanche as $\tau_k$. Assume that at the beginning of the  $k$'th avalanche $\tilde{x}^+_k = \tilde{x}^-_k - \epsilon$, with the difference $\epsilon > 0$ being arbitrarily small. Thus the $k$th avalanche is initiated by a forward local yield event. We can order the values of the forward and reverse dressed plastic strengths from smallest to lowest as 
\begin{align}
 \tilde{x}^+_{\alpha_1} &< \tilde{x}^+_{\alpha_2} < \ldots < \tilde{x}^+_{\alpha_{\vert \Lambda \vert}}, \nonumber \\
 \tilde{x}^-_{\beta_1} &< \tilde{x}^+_{\beta_2} < \ldots < \tilde{x}^-_{\vert \Lambda \vert}, 
 \label{eqn:stackordering}
\end{align}
which we will refer to as the forward and reverse {\em stack}. 

By our assumption that $\tilde{x}^+_k$ is slightly lower than  $\tilde{x}^+_k$, the site $\alpha_1$ will undergo next a forward yield event, triggering an avalanche. As as result, the stress will be modified by an amount, 
\begin{equation}
 - ( 1 + u_k) \Delta \Sigma,
\end{equation}
where $-\Delta \Sigma$ is the decrease in stress due to the forward yield event at $\alpha$ which triggered the avalanche, while  $ -u_k \Delta \Sigma $ is the microscopic failed renewal bias, i.e. the net difference of the number of subsequent failed forward and reverse renewals in the ensuing avalanche.

The renewal of $\alpha_1$ causes the replacement of the pair of plastic strengths $(x^-_{\alpha_1},x^+_{\alpha_1})$ by a new pair. This leads to a reordering of the forward and reverse stacks. Fixing some integer $m \ll \vert \Lambda \vert$, note that in the limit of large $\vert \Lambda \vert$, the following two events are extremely unlikely, i.e. have probabilities of order $1/\vert \Lambda \vert$:  (i) the event that the renewed pair will be located within the first $m$ elements of the forward and reverse stacks, and (ii) the event that $\alpha_1 = \beta_1$, i.e. that site $\alpha_1$ also has the lowest reverse plastic strength. 

We can therefore think of the local yield event triggered by $\alpha_1$ as the removal of site $\alpha_1$ from the forward stack, along with a removal of the same site from the reverse stack. The latter  will happen at a location sufficiently far away from the first $m$ elements of the reverse stack. Likewise, the successfully renewed sites will be added with high probability  somewhere far away from the lower ends of the two stacks. As a result, the ordering of the lower end of the stack will be maintained with high probability for the duration of the first $m$ avalanches. Hence, $\alpha_2$ is now the lowest element of the forward stack, while $\beta_1$ is still the site with the lowest reverse plastic strength. Thus over a number $m$ of avalanches, we remove the left-most sites from the forward or reverse stacks, which lead to a re-arrangement of the stacks somewhere far away from their left-boundaries. 

As a result of the $k$th avalanche, which is triggered by $\alpha_1$, the lowest dressed gaps on the stack at the beginning of the $k+1$st avalanche become 
\begin{align}
\tilde{x}^+_{k+1} &= \tilde{x}^+_{\alpha_2} + (1 + u_k) \Delta \Sigma, \nonumber \\
\tilde{x}^-_{k+1} &= \tilde{x}^-_{\beta_1} - (1 + u_k) \Delta \Sigma.
\end{align}
Let 
\begin{equation}
\zeta_k = \tilde{x}^+_k - \tilde{x}^-_k,
\end{equation}
express the deviation from the isophragmic aging condition $\zeta = 0$. We then have
\begin{equation}
\zeta_{k + 1} = \zeta_k + \Delta^+_k,
\end{equation}
where by assumption the avalanche is triggered by a forward yield event, so that $\zeta_k < 0$.  
The change in the difference of forward and reverse gap as a result of a forward local yield event is given by  
\begin{equation}
\Delta^+_k = x^+_{\alpha_2} - x^+_{\alpha_1} + 2 (1 + u_k) \Delta \Sigma.
\label{eqn:Delta_k_plus}
\end{equation}

Likewise, for an avalanche triggered by a reverse yield event, we have $\zeta_k > 0$ and the external stress will change by an amount 
\begin{equation}
- (1 - u_k) \Sigma.
\end{equation}
Repeating the above steps we find that the net change $\Delta^-_k = \zeta_{k+1} - \zeta_k$ is then given by 
\begin{equation}
\Delta^-_k = -(x^-_{\beta_2} - x^-_{\beta_1} ) - 2 (1 - u_k) \Delta \Sigma,
\label{eqn:Delta_k_minus}
\end{equation}

Depending on whether $\zeta_k$ is positive or negative, we thus find that 
\begin{equation}
\zeta_{k+1} = \zeta_k + \left \{ \begin{array}{cc}
    \Delta^+_k, & \zeta_k < 0,\\
    \Delta^-_k, & \zeta_k > 0. 
                                 \end{array}
                                 \right.
\label{eqn:zeta_eq}                                 
\end{equation}

We see that as long as both  $\Delta^+_k > 0$ and $\Delta^-_k < 0$, the evolution given by \eqref{eqn:zeta_eq} will cause $\zeta_k$ to fluctuate around zero, and hence the regime of isophragmic aging will be maintained.

The quantities $\Delta^\pm_k$ are random variables that depend on the spacing of the lowest undressed forward and reverse plastic strengths as well as the difference of failed forward and reverse renewals in the course of the avalanche.  It is therefore instructive to consider their expectation values. Let $f^\pm_k$ denote the densities of forward and reverse plastic strengths at the gap. In the limit of large $\vert \Lambda \vert$, the typical separation of forward and reverse plastic strengths near their gaps is given as 
\begin{align}
\bbE \left (\tilde{x}^+_{\alpha_{j+1}}  - \tilde{x}^+_{\alpha_j}\right ) &= \frac{1}{\vert \Lambda \vert f^+_k}, \nonumber \\
\bbE \left (\tilde{x}^-_{\beta_{j+1}} - \tilde{x}^-_{\beta_j} \right ) &= \frac{1}{\vert \Lambda \vert f^-_k}.
\label{eqn:spacing}
\end{align}
Thus with $f^\pm_k$ being of order one, the typical spacing between successive lowest plastic strengths goes as $1/\vert \Lambda \vert$.
Moreover, it is clear that the densities $f^\pm_k$ at the gap change only very slowly with $k$, since this requires a number of sites of order $\vert \Lambda \vert$ to be modified. Recall that in the hydrodynamic regime we are considering, the typical avalanche size is of order one. In the next section we show that the evolution of $f^\pm_k$ is coupled to the evolution of the gap. 

Recall that $\Delta \Sigma$ is given by \eqref{eqn:delta-sigma-def}, and scales as $1/\vert \Lambda \vert$ too,   
\begin{equation}
 \Delta \Sigma = \frac{\delta \sigma}{\vert \Lambda \vert}.
\end{equation}
Finally, from \eqref{eqn:deltaSigma} and \eqref{eqn:chidef_first} we see that the expectation value of $u_k$ is given by 
\begin{equation}
\overline{u}_k = \bbE(u_k) =  -\left ( \frac{1}{P_{\tau_k}} - 1 \right ) \left (1 - 2\eta_{\tau_k} \right ) = - \chi_k. 
\label{eqn:baru_kdef}
\end{equation}
Again,  $P_{\tau_k}$ and $\eta_{\tau_k}$ depend only on the position of the gap at time $\tau_k$, and therefore change very slowly with $k$. 

Combining the above two expressions, we find that 
\begin{equation}
\bbE (\Delta^+_k) = \frac{1}{\vert \Lambda \vert} \, 
\left ( \frac{1}{f^+_k} + 2(1 + \overline{u}_k) \delta \sigma \right ), 
\label{eqn:delta_plus_ave}
\end{equation}
and 
\begin{equation}
\bbE (\Delta^-_k) = -\frac{1}{\vert \Lambda \vert} \, 
\left ( \frac{1}{f^-_k} + 2(1 - \overline{u}_k) \delta \sigma \right ).
\end{equation}

For $\Sigma_k > 0$ the failed renewal bias $\chi_k$ gives rise to a reduction of stress. From its definition in \eqref{eqn:chidef_first}, we see that this implies that $\chi_k < 0$, and hence from \eqref{eqn:baru_kdef} it follows that $\overline{u}_k > 0$. Assuming that $\Sigma_k > 0$, we therefore have $\bbE (\Delta^+_k) > 0$. When $\tilde{x}^+_k < \tilde{x}^-_k$, the resulting avalanche will on average tend to move the gaps towards the isophragmic aging regime. Conversely, the sign of $\bbE (\Delta^-_k)$ depends on the magnitude of $\overline{u}_k$. If $\overline{u}_k$ is sufficiently large, $\bbE (\Delta^-_k) > 0$ as well. Hence if $\tilde{x}^+_k > \tilde{x}^-_k$, then the subsequent reverse avalanche will on average move the gap even further away from isophragmic aging. 

A sufficient condition for isphragmic aging to be maintained on average is requiring that 
\begin{equation}
\vert \overline{u}_k \vert < 1. 
\label{eqn:u_kcondition}
\end{equation}
In this case, the isophragmic condition will be maintained on average, with short excursion during which there are deviations from it, i.e. $\zeta_k \ne 0$. However, the duration of these excursions, measured in number of avalanches $\delta k$, is of order one and hence much shorter than the slow time scale $\tau = n /\vert \Lambda \vert$, for which the cumulative number of yield events being of the order of $\vert \Lambda \vert$. At the same time, the maximum deviation $\zeta_k$ of these excursions scales as $\vert u_k \vert$, and hence on average goes to zero, when $\vert \Lambda \vert \to \infty$. In addition, as we will show explicitly for the case of exponentially distributed plastic strengths in Section \ref{subseq:analytical-results}, once the isophragmic aging condition is attained, $\overline{u}_k \to 0$ exponentially fast in time. This means that it gets increasingly harder for the system break out of the isophragmic aging regime. 

Lastly, let us briefly consider what happens if $\overline{u}$ is sufficiently large so that for $\Sigma_k > 0$ the deviation from isophragmic aging tend to worsen, i.e. the difference $\zeta_k = \tilde{x}^+_k - \tilde{x}^-_k$ gets more and more negative with $k$. It is not hard to see that this causes a forward cavity to open up, which will have an increasingly larger probability to be populated. In particularly this implies a break-down of our stack-dynamics where sites are removed from its lower end and inserted far away down the stack. Within the stack description, the creation and population of the forward cavity means that there is now a non-vanishing probability that renewed sites appear to the left of the lower end of the forward stack.

\section{Aging of distributions}
\label{subsec:aging-dists}

In this section we turn to the evolution of the distributions of plastic strengths as the gap $(x^-_\tau,x^+_\tau)$ moves along the gap-plane. We will first consider the case of evolution under cavitation-free aging conditions and then turn to the case with cavitation. 

\subsection{Cavitation-free aging}
\label{subsub:cavitation-free-aging}

As we have shown in the previous section, the gap $(x^-_\tau,x^+_\tau)$ defines the admissibility region $\mathcal{S}_\tau = \{ (x^-_\alpha, x^+_\alpha) : x^-_\alpha \ge x^-_\tau, x^+_\alpha \ge x^+_\tau \}$ in the gap-plane where all pairs of bare plastic strengths must lie. The gap-equation describes the evolution of $\bm{x}_{\tau} = (x^-_{\tau},x^+_{\tau})$ as a function of $\tau$. The conditions of cavitation-free aging, i.e. aging without creating any cavity, imply that for $\tau' \ge \tau$, $\bm{x}_{\tau'} \in \mathcal{S}_\tau$, so that 
$\mathcal{S}_{\tau'} \subset \mathcal{S}_\tau$. As the gap moves from  $\bm{x}_{\tau}$ to $\bm{x}_{\tau'}$, all sites with plastic strengths  $\mathcal{S}_\tau \setminus \mathcal{S}_{\tau'}$ must have undergone local yield events as a result of which their plastic strengths are now in $\mathcal{S}_{\tau'}$.

We next work out how this renewal process changes the distribution of plastic strengths and start by establishing our notation. We will denote pairs of plastic strengths by bold face letters 
and drop explicitly indicating time dependence of the gaps so that $\bm{x} = (x^-, x^+)$. We will use the letters $\bm{y}$ and $y^\pm$ when referring to arbitrary points on the gap plane. The gap plane is denoted by $\R^2_+$, and we write the admissibility region of a gap $\bm{x} \in \R^2_+$ as 
\begin{equation}
 \mathcal{S}_{\bm{x}} = \left \{ \bm{y} \in \R^2_+ : y^- \ge x^-, y^+ \ge x^+ \right \}. 
\end{equation}

Let $f$ be a probability density on $R^2_+$ and let $A \subset \R^2_+$. We define
\begin{equation}
 f(A) = \int_A  {\rm d}\bm{y} \, f(\bm{y}). 
\end{equation}
The indicator function $\vmathbb{1}_A$ of a set $A \subset \R^2_+$ is given as 
\begin{equation}
 \vmathbb{1}_A(\bm{y}) = \left \{ \begin{array}{cc}
                                   1, & \bm{y} \in A, \\
                                   0, & \bm{y} \notin A.
                                  \end{array}
                         \right.
\end{equation}

Let $r$ be the renewal distribution on $\R^2_+$. We denote the renewal distribution conditioned on $\mathcal{S}_{\bm{x}}$ as $r_{\bm{x}}(\bm{y})$ so that
\begin{equation}
 r_{\bm{x}} = \frac{r}{r(\mathcal{S}_{\bm{x}})} \, \vmathbb{1}_{\mathcal{S}_{\bm x}}. 
\end{equation}
In the following, whenever the meaning is clear from the context, we will drop arguments of distribution functions, as done above. 

\begin{figure}[t!]
\includegraphics[width=\columnwidth]{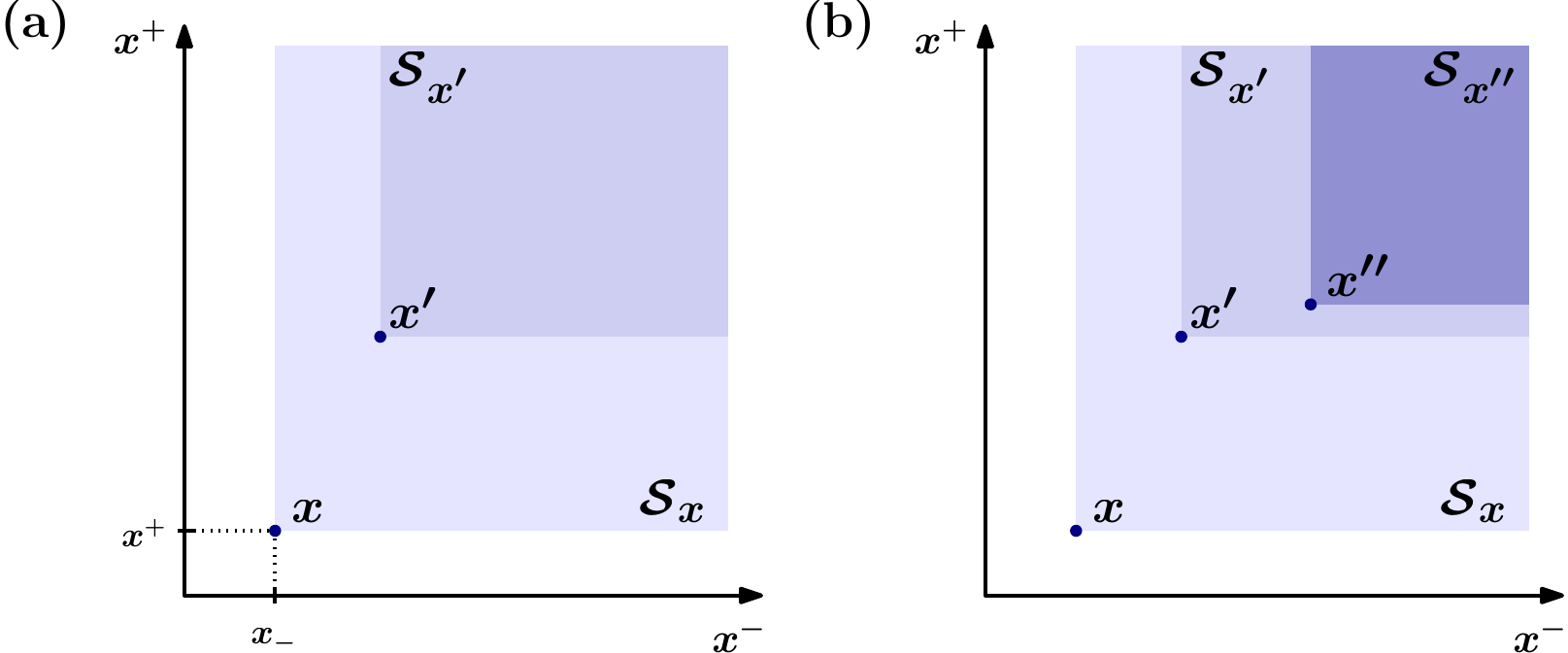}
\caption{{\bf Motion in the gap-plane under cavitation-free aging.} (a) Suppose that initially the gap is at $\bm{x}$. This defines the admissibility quadrant $\mathcal{S}_{\bm{x}}$ in which all pairs of plastic strengths $(x^+_\alpha, x^-_\alpha)$  must lie. Under cavitation-free isophragmic aging conditions the gap moves to a location $\bm{x'}$ such that $\bm{x'} \in \mathcal{S}_{\bm{x}}$. (b) If the aging conditions are maintained, i.e. no cavity is created as a result of altering the external mechanical loading, the gap will continue to evolve to a location $\bm{x''}$ such that $\bm{x''} \in \mathcal{S}_{\bm{x'}}$. Refer to text for further details.} 
\label{fig:isotropic-aging}
\end{figure}

We next define the action of local yield events on the distribution of plastic strengths. This is illustrated in Fig.~\ref{fig:isotropic-aging}(a), where the gap moves from $\bm{x}$ to $\bm{x'} \in \mathcal{S}_{\bm{x}}$, as a result of which the plastic strengths of all sites in $\mathcal{S}_{\bm{x}}  \setminus \mathcal{S}_{\bm{x'}}$ will have been renewed. Let $f_{\bm x}$ be a distribution on $\R^2_+$ with support in $\mathcal{S}_{\bm{x}}$, so that $f_{\bm x}(\mathcal{S}_{\bm{x}}) = 1$. Given $\bm{x'} \in \R^2_+$, define  
\begin{equation}
f_{\bm x'}({\bm y}) = f_{\bm x}({\bm y}) \, \vmathbb{1}_{\mathcal{S}_{\bm x'}}({\bm y}) + 
 r_{\bm x'}({\bm y}) \, \int_{\mathcal{S}_{\bm x} \setminus \mathcal{S}_{\bm x'}}  {\rm d}\bm{y'} \, f_{\bm x} (\bm{y'}).
\label{eqn:aging2d}
\end{equation}

The first term in \eqref{eqn:aging2d} is the distribution associated with the set of sites which did not undergo any renewals, as their gaps already are in the new admissibility $\mathcal{S}_{\bm x'}$. Their plastic strengths are still distributed according to $f_{\bm x}$, but the support of their distribution is restricted to $\mathcal{S}_{\bm x'}$. 
The second term describes the change of distribution due to local yield events. Here, the integral specifies the fraction of sites that will change their plastic strengths as the gap moves from $\bm{x}$ to $\bm{x'}$. These sites may undergo repeated yield events by resampling plastic strengths from $r$, until they lie in the admissibility region $\mathcal{S}_{\bm x'}$. The distribution of successfully renewed plastic strengths is therefore given by the conditional distribution $r_{\bm x'}$ on $\mathcal{S}_{\bm x'}$. It is readily checked that $f_{\bm x'}$ is normalized, i.e. $f_{\bm x'}(\mathcal{S}_{\bm x'}) = 1$. The definition \eqref{eqn:aging2d} describes how the distribution of plastic strengths changes as the gap is moved from $\bm{x}$ to $\bm{x'}$.   

We can regard \eqref{eqn:aging2d} as defining an operator $\mathcal{A}_{\bm{x', x}}$, which we shall call the {\em aging operator}. Its action on a distribution $f_{\bm x}$ results in a distributions $f_{\bm x'}$,  
\begin{equation}
 f_{\bm x'} = \mathcal{A}_{\bm{x', x}} \, f_{\bm x}.
\end{equation}
From the definition \eqref{eqn:aging2d}, it follows that $\mathcal{A}_{\bm{x', x}}$ is a linear operator: Given two distributions $f$ and $g$ with support in  $\mathcal{S}_{\bm x}$, and letting
\begin{equation}
 h = p f + (1-p) g, \quad p \in [0, 1],
\end{equation}
be a mixture of these, it is readily shown that 
\begin{equation}
 \mathcal{A}_{\bm{x', x}} \, h = p\,  \mathcal{A}_{\bm{x', x}} \,f + (1-p) \, \mathcal{A}_{\bm{x', x}} \,g.
\end{equation}

More importantly, for $\bm{x'} \in \mathcal{S}_{\bm x}$, we have
\begin{equation}
 \mathcal{A}_{\bm{x', x}}\, r_{\bm x} = r_{\bm x'},  
 \label{eqn:auto-aging}
\end{equation}
as follows after substituting $f_{\bm x} = r_{\bm x}$ into \eqref{eqn:aging2d}. The cavitation-free aging of a conditional renewal distribution simply changes its conditioning \footnote{Note that \eqref{eqn:auto-aging} is just an alternative formulation of the idea underlying rejection sampling. To see this, let $A \subset B$ be a pair of events. We want to sample a random variable $X$ conditioned on $A$, but suppose that we have at our disposal only a sample of random variables conditioned on $B$. Rejecting among them those that satisfy $B$ but not $A$, leaves us with a sample random of variables drawn from the same distribution but conditioned on $A$.}.

Consider now a sequence of three successive gap locations $\bm{x}, \bm{x'}$ and $\bm{x''}$ under cavitation-free aging, so that their admissibility regions are nested according to 
\begin{equation}
 \mathcal{S}_{\bm x''} \subset \mathcal{S}_{\bm x'} \subset \mathcal{S}_{\bm x},
\end{equation}
as illustrated in Fig.~\ref{fig:isotropic-aging}(b). 
We are interested in the evolution of $f_{\bm x}$, as the gap moves from $\bm{x}$ via $\bm{x'}$ to $\bm{x''}$. Using the linearity of $\mathcal{A}$ as well as the self-aging property \eqref{eqn:auto-aging}, we find that  
\begin{equation}
 \mathcal{A}_{\bm{x'', x'}} \, \left [ \mathcal{A}_{\bm{x', x}} \, f_{\bm x} \right ] = \mathcal{A}_{\bm{x'', x}} \, f_{\bm x}.
  \label{eqn:double-aging}
\end{equation}
Thus moving the gap from $\bm{x}$ to $\bm{x''} \in \mathcal{S}_{\bm x}$ is path-independent, as long as all intermediate gap positions $\bm{x'} = (x'^-, x'^+)$ are such that $x'^-$ and $x'^+$ are non-decreasing along the path. Eq.~\eqref{eqn:double-aging} is a direct consequence of the self-aging property \eqref{eqn:auto-aging}: any difference between going directly from $\bm{x}$ to $\bm{x''}$ or via an intermediate state $\bm{x'}$ will be due to the fate of plastic strengths 
$\bm{y} \in \mathcal{S}_{\bm{x}} \setminus \mathcal{S}_{\bm{x''}}$. These will have to undergo a second round of renewals, if the first round landed them in $\mathcal{S}_{\bm x'} \setminus \mathcal{S}_{\bm x''}$. The self-aging property \eqref{eqn:auto-aging} ensures that this does not change the final distribution of renewed sites in  $\mathcal{S}_{\bm x''}$.

\subsection{Aging following the formation of a cavity}
\label{subsub:aging-cavity}

We next turn to the case when the motion of the gap from $\bm{x}$ to $\bm{x'}$ involves the creation and subsequent population of a cavity, implying that $\bm{x'}$ does not necessarily have to lie in $\mathcal{S}_{\bm x}$ anymore. Since the formation of a cavity causes either a decrease in the reverse or forward gap, but not both, only the cases with $\bm{x'} \notin \mathcal{S}_{\bm x}$ where  either $x'^- < x^-$ or $x'^+ < x^+$ will be of interest. Fig.~\ref{fig:aging-cavitation}(a) illustrates the case when  $x'^- < x^-$. 

\begin{figure}[t!]
\includegraphics[width=\columnwidth]{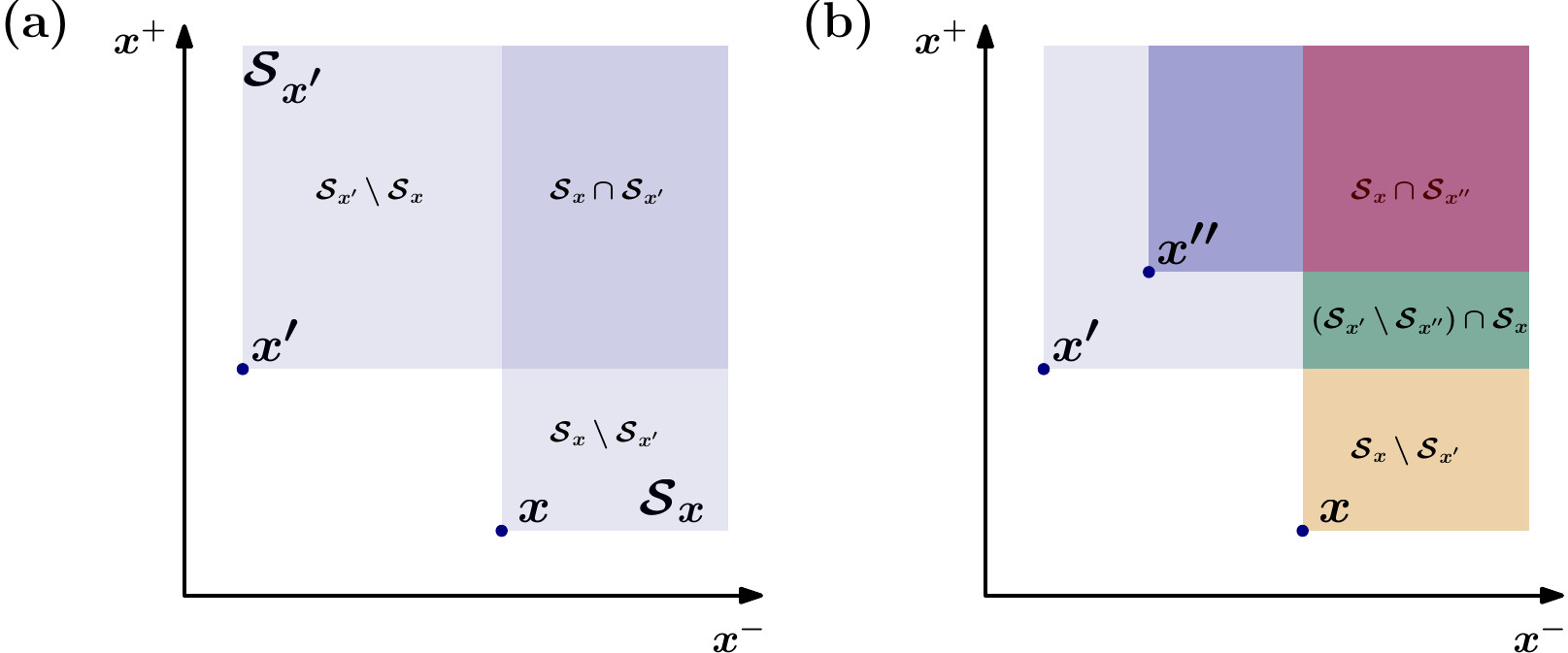}
\caption{{\bf Motion on the gap-plane under cavitation.} (a) Suppose that initially the gap is at $\bm{x}$. This defines the admissibility quadrant $\mathcal{S}_{\bm{x}}$ in which all pairs of plastic strengths lie. Suppose next that the gap reaches $\bm{x'}$ as a result of the introduction of a cavity. (b) Under subsequent cavitation-free isophragmic aging conditions the gap will be at some location $\bm{x''}$ such that $\bm{x''} \in \mathcal{S}_{\bm{x'}}$. The two admissibility quadrants $\mathcal{S}_{\bm{x'}}$ and $\mathcal{S}_{\bm{x''}}$ partition $\mathcal{S}_{\bm{x}}$ into the three regions  $\mathcal{S}_{\bm{x}} \setminus \mathcal{S}_{\bm{x'}}$, $(\mathcal{S}_{\bm{x'}} \setminus \mathcal{S}_{\bm{x''}}) \cap \mathcal{S}_{\bm{x}}$ and $\mathcal{S}_{\bm{x}} \cap \mathcal{S}_{\bm{x''}}$, shown in orange, green and red, respectively.      
} 
\label{fig:aging-cavitation}
\end{figure}

Applying the aging operator $\mathcal{A}_{\bm{x'}, \bm{x}}$ to a distribution $f_{\bm x}$ with $\bm{x'} \notin \mathcal{S}_{\bm{x}}$, we find
\begin{equation}
 \mathcal{A}_{\bm{x'}, \bm{x}} \, f_{\bm x} = f_{\bm x} \, \vmathbb{1}_{\mathcal{S}_{\bm x'}}
 + f_{\bm x} \left ( \mathcal{S}_{\bm x} \setminus \mathcal{S}_{\bm x'} \right ) \, r_{\bm x'}.
 \label{eqn:cavitation-aging}
\end{equation}
Note that the first term has support only on $ \mathcal{S}_{\bm x} \cap \mathcal{S}_{\bm x'}$. We can rewrite \eqref{eqn:cavitation-aging} as 
\begin{equation}
 \mathcal{A}_{\bm{x'}, \bm{x}} \, f_{\bm x} = \left ( 1 - p \right ) \, \frac{f_{\bm x}}{f_{\bm x}(\mathcal{S}_{\bm x} \cap \mathcal{S}_{\bm x'})} \, \vmathbb{1}_{\mathcal{S}_{\bm x} \cap \mathcal{S}_{\bm x'}} 
 +  p \, r_{\bm x'},
\end{equation}
where $p = f_{\bm x} \left ( \mathcal{S}_{\bm x} \setminus \mathcal{S}_{\bm x'} \right )$, 
making it clear that $\mathcal{A}_{\bm{x'}, \bm{x}} \, f_{\bm x}$ is the mixture of two distributions, $f_{\bm x}/f_{\bm x}(\mathcal{S}_{\bm x} \cap \mathcal{S}_{\bm x'})$ and  
$r_{\bm{x'}}$, having supports on $ \mathcal{S}_{\bm x} \cap \mathcal{S}_{\bm x'}$ and $ \mathcal{S}_{\bm x'}$, 
respectively.

The bare plastic strengths in the region $\mathcal{S}_{\bm x'} \setminus \mathcal{S}_{\bm x}$, i.e. the set of plastic strengths that are in $\mathcal{S}_{\bm x'}$  but not in $\mathcal{S}_{\bm x}$, arise from  the population of the cavity. For the case ${x'}^- < x^-$ shown in Fig.~\ref{fig:aging-cavitation}(a), this lead to a {\em rejuvenation} of the reverse plastic strengths, since values $y^-_\alpha < x^-$ become admissible again. 

As we have pointed out before, in the limit of large system sizes, the creation of a cavity and its population occurs  rapidly, so that an isophragmic aging regime is quickly attained. We therefore consider next the action of isophragmically aging  the distribution $\mathcal{A}_{\bm{x'}, \bm{x}} \, f_{\bm x}$ to some gap $\bm{x''} \in \mathcal{S}_{\bm{x'}}$, i.e. without creating any further cavities. This is illustrated in Fig.~\ref{fig:aging-cavitation}(b), and we find that 
\begin{equation}
 \mathcal{A}_{\bm{x'', x'}} \, \left [ \mathcal{A}_{\bm{x', x}} \, f_{\bm x} \right ] = \mathcal{A}_{\bm{x'', x}} \, f_{\bm x}.
  \label{eqn:double-self-aging-cavitation}
\end{equation}

Before deriving \eqref{eqn:double-self-aging-cavitation}, let us first discuss the implications of this result. Suppose that in Fig.~\ref{fig:aging-cavitation}(a) $\bm{x'}$ is chosen such that 
${x'}^- < x^-$ and ${x'}^+ = x^+ + \delta$, with $\delta > 0$. In the limit of large system sizes and with $\delta$ being arbitrarily small, this corresponds to the creation of a cavity, which is just barely populated. The subsequent isophragmic aging then moves the gap to some point $\bm{x''} \in \mathcal{S}_{\bm{x'}}$. Eq.~\eqref{eqn:double-self-aging-cavitation} asserts that the combined effect of these two operations depends only on the initial and final points, $\bm{x}$ and $\bm{x''}$, and is given by $\mathcal{A}_{\bm{x'', x}} \, f_{\bm x}$. Thus in the case where the motion of the gap involves the creation and subsequent population of a cavity -- so that isophragmic aging conditions are established -- the final distribution $f_{\bm{x''}}$ depends only on the initial distribution $f_{\bm x}$ and the final location of the gap $\bm{x''}$, i.e. its form is independent of the path taken. This means that given $f_{\bm x}$, we can determine in advance the distribution of plastic strengths for any possible future gap location $\bm{x'}$ which may involve the creation of a cavity. 

We now turn to the proof of \eqref{eqn:double-self-aging-cavitation}. Applying $\mathcal{A}_{\bm{x'', x'}}$ to $\mathcal{A}_{\bm{x'}, \bm{x}} \, f_{\bm x}$, we find using \eqref{eqn:cavitation-aging}
\begin{align}
 \mathcal{A}_{\bm{x''}, \bm{x'}} \, \left [ \mathcal{A}_{\bm{x'}, \bm{x}} \, f_{\bm x} \right ] &=
  \mathcal{A}_{\bm{x''}, \bm{x'}} \, \left ( f_{\bm x} \, \vmathbb{1}_{\mathcal{S}_{\bm x} \cap \mathcal{S}_{\bm x'}} \right )  \nonumber \\
 &+ f_{\bm x} \left ( \mathcal{S}_{\bm x} \setminus \mathcal{S}_{\bm x'} \right ) \, 
  \mathcal{A}_{\bm{x''}, \bm{x'}} \, r_{\bm x'}. \nonumber 
\end{align}
Since $\bm{x''} \in \mathcal{S}_{\bm{x'}}$, we can apply the self-aging property of the renewal distribution \eqref{eqn:auto-aging} to the expression in the second term. Hence, $\mathcal{A}_{\bm{x''}, \bm{x'}} \, r_{\bm x'} = r_{\bm{x''}}$, and we obtain 
\begin{align}
 \mathcal{A}_{\bm{x''}, \bm{x'}} \, \left [ \mathcal{A}_{\bm{x'}, \bm{x}} \, f_{\bm x} \right ] &=
  \mathcal{A}_{\bm{x''}, \bm{x'}} \, \left ( f_{\bm x} \, \vmathbb{1}_{\mathcal{S}_{\bm x} \cap \mathcal{S}_{\bm x'}} \right )  \nonumber \\
 &+ f_{\bm x} \left ( \mathcal{S}_{\bm x} \setminus \mathcal{S}_{\bm x'} \right ) \, 
  r_{\bm{x''}}.
  \label{eqn:second-term}
\end{align}

Working out the first term using \eqref{eqn:cavitation-aging}, we find 
\begin{align}
\mathcal{A}_{\bm{x''}, \bm{x'}} \, \left ( f_{\bm x} \, \vmathbb{1}_{\mathcal{S}_{\bm x} \cap \mathcal{S}_{\bm x'}} \right ) &= f_{\bm x} \, \vmathbb{1}_{\mathcal{S}_{\bm{x}} \cap \mathcal{S}_{\bm{x'}} }\, \vmathbb{1}_{\mathcal{S}_{\bm{x''}} \cap \mathcal{S}_{\bm{x'}} } \nonumber \\
&+ r_{\bm{x''}} \, 
\int_{\mathcal{S}_{\bm{x'}} \setminus \mathcal{S}_{\bm{x''}}}  {\rm d}\bm{y}
\, f_{\bm x}(\bm{y})\, \vmathbb{1}_{\mathcal{S}_{\bm x} \cap \mathcal{S}_{\bm x'}}(\bm{y}).
\nonumber
%
%
\end{align}
Combining the product of the two indicator functions in the first term by noting that $\mathcal{S}_{\bm{x''}} \subset \mathcal{S}_{\bm{x'}}$, and modifying the integration domain in the second term to take into account the indicator function in the integrand, this becomes
\begin{align}
 \mathcal{A}_{\bm{x''}, \bm{x'}} \, \left ( f_{\bm x} \, \vmathbb{1}_{\mathcal{S}_{\bm x} \cap \mathcal{S}_{\bm x''}} \right )  
&= f_{\bm x} \, \vmathbb{1}_{\mathcal{S}_{\bm{x}} \cap \mathcal{S}_{\bm{x''}} }  \nonumber \\
&+ r_{\bm{x''}} \, 
\int_{[\mathcal{S}_{\bm{x'}} \setminus \mathcal{S}_{\bm{x''}}] \cap \mathcal{S}_{\bm x}}  {\rm d}\bm{y}
 \, f_{\bm x}(\bm{y}), 
\nonumber
\end{align}
which we write as 
\begin{align}
 \mathcal{A}_{\bm{x''}, \bm{x'}} \, \left ( f_{\bm x} \, \vmathbb{1}_{\mathcal{S}_{\bm x} \cap \mathcal{S}_{\bm x''}} \right )  
&= f_{\bm x} \, \vmathbb{1}_{\mathcal{S}_{\bm{x}} \cap \mathcal{S}_{\bm{x''}} }  \nonumber \\  
&+ r_{\bm{x''}} \, f_{\bm x} \left ( [\mathcal{S}_{\bm{x'}} \setminus \mathcal{S}_{\bm{x''}}] \cap \mathcal{S}_{\bm x} \right ).
\label{eqn:first-term}
\end{align}

Combining \eqref{eqn:first-term} and \eqref{eqn:second-term}, we get 
\begin{align}
 &\mathcal{A}_{\bm{x''}, \bm{x'}} \, \left [ \mathcal{A}_{\bm{x'}, \bm{x}} \, f_{\bm x} \right ] 
 = f_{\bm x} \, \vmathbb{1}_{\mathcal{S}_{\bm{x}} \cap \mathcal{S}_{\bm{x''}} } \nonumber \\ 
 &+ r_{\bm{x''}} \, \bigl \{ 
 f_{\bm x} \left ( [\mathcal{S}_{\bm {x'}} \setminus \mathcal{S}_{\bm{x''}}] \cap \mathcal{S}_{\bm x} \right ) + f_{\bm x} \left ( \mathcal{S}_{\bm x} \setminus \mathcal{S}_{\bm x'} \right )
 \bigr \}. \nonumber
\end{align}
Referring to Fig.~\ref{fig:aging-cavitation}(b), observe that the two sets $[\mathcal{S}_{\bm{x'}} \setminus \mathcal{S}_{\bm{x''}}] \cap \mathcal{S}_{\bm x}$ and $\mathcal{S}_{\bm x} \setminus \mathcal{S}_{\bm x'}$ appearing in the above expression in curly brackets are disjoint, while their union is $\mathcal{S}_{\bm x} \setminus \mathcal{S}_{\bm{x''}}$. Thus, 
\begin{equation}
 f_{\bm x} \left ( [\mathcal{S}_{\bm{x'}} \setminus \mathcal{S}_{\bm{x''}}] \cap \mathcal{S}_{\bm x} \right ) + f_{\bm x} \left ( \mathcal{S}_{\bm x} \setminus \mathcal{S}_{\bm x'} \right ) = f_{\bm x} \left (
 \mathcal{S}_{\bm x} \setminus \mathcal{S}_{\bm{x''}}
 \right ), \nonumber
\end{equation}
and we finally obtain, cf. \eqref{eqn:cavitation-aging},
\begin{align}
 \mathcal{A}_{\bm{x''}, \bm{x'}} \, \left [ \mathcal{A}_{\bm{x'}, \bm{x}} \, f_{\bm x} \right ] \nonumber 
  &= f_{\bm x} \, \vmathbb{1}_{\mathcal{S}_{\bm{x}} \cap \mathcal{S}_{\bm{x''}} } 
 +  f_{\bm x} \left ( \mathcal{S}_{\bm x} \setminus \mathcal{S}_{\bm{x''}} \right ) \, r_{\bm{x''}}
 \nonumber \\
 &= \mathcal{A}_{\bm{x''}, \bm{x}} \, f_{\bm x}. \nonumber
\end{align}

\begin{figure}[t!]
\includegraphics[width=\columnwidth]{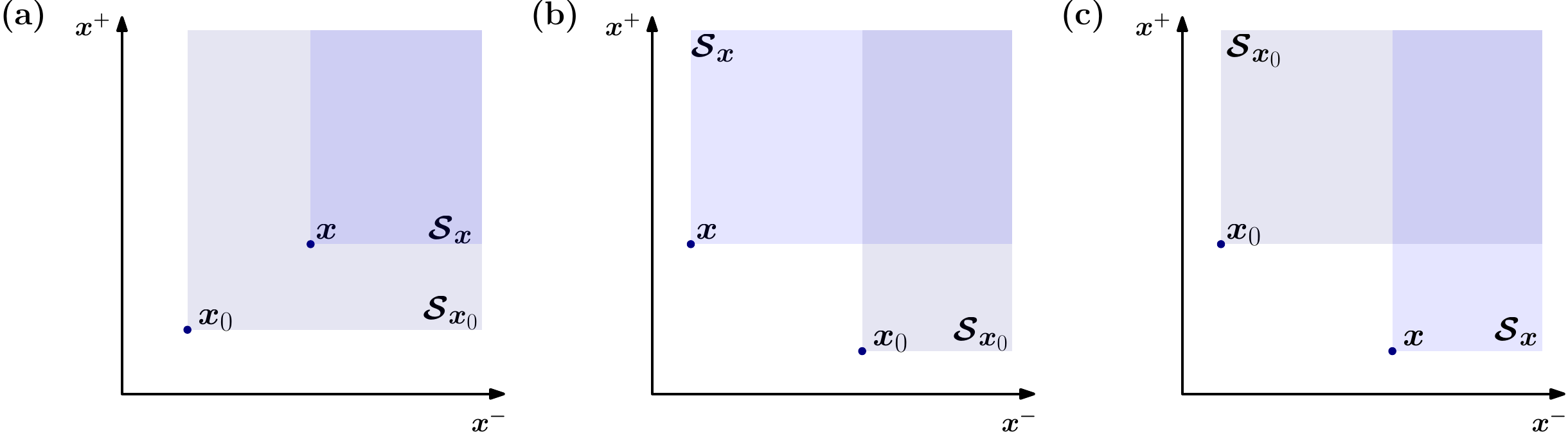}
\caption{{\bf Aging with and without cavitation.} The gap evolves from $\bm{x}_0$ to $\bm{x}$ under (a) cavitation-free-aging, so that $\bm{x} \in \mathcal{S}_{\bm{x}_0}$, or via the creation of a cavity: in the reverse plastic strengths (b), or forward plastic strengths (c).} 
\label{fig:aging-illustration}
\end{figure}

\subsection{Distributions of plastic strengths}

In the previous two subsections we have shown that the distribution of plastic strengths $f_{\bm{x}}$ at  gap $\bm{x}$ can be evolved to any future gap location $\bm{x'}$ on the gap-plane without requiring a knowledge of the actual path that the gap takes from $\bm{x}$ to $\bm{x'}$. Therefore, 
the densities  $f^\pm_{\bm{x}}$ of the plastic strengths at the boundary strips $\delta \mathcal{S}^\pm_{\bm{x}}$ also depend only on the gap location. These densities enter the gap equation \eqref{eqn:gapeq} through their combinations $f$ and $\phi$, as defined in \eqref{eqn:fphidef}. This proves our assertion made at the end of  subsection \ref{subsec:gap-equation} that the gap equations are an autonomous system of ODEs. In this section we work out the explicit form of the distribution of plastic strengths and their probability densities $f^\pm_{\bm{x}}$ at the boundary strips of a gap. 

\begin{figure*}[t!]
\includegraphics[width=\textwidth]{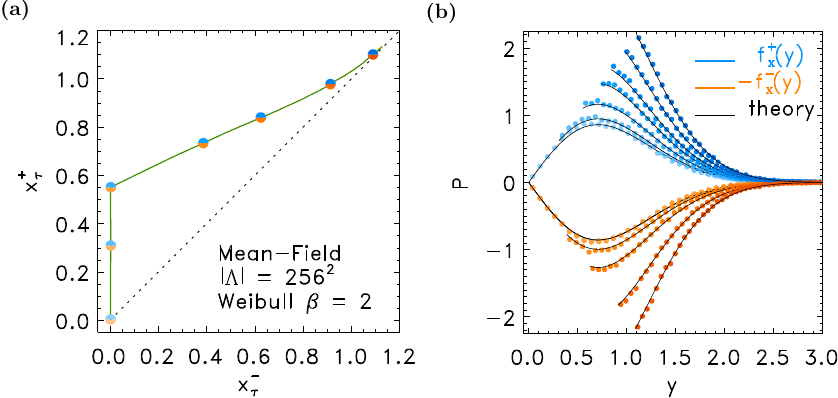}
\caption{{\bf Evolution of the distribution of reverse and forward plastic strengths under cavitation-free aging.} (a) Flow in the gap plane obtained from the simulation of the stress-relaxation algorithm \ref{alg:mean-field} of a single realization with system size $\vert \Lambda \vert^2 = 256$. Initial and renewed plastic strengths were drawn from a Weibull distribution with $\beta = 2$ and $\lambda = 1$. The strain step was $\varepsilon_0 = 0.02$, resulting in an initial stress $\Sigma_0 = 0.4$. The points at which distributions of forward and reverse plastic strengths were sampled from the numerical data are shown by the circles and are plotted in (b) with matching colors of plot symbols and distributions. (b) The sampled distributions of forward (top) and reverse (bottom) plastic strengths. The latter have been reflected around the horizontal axis for clarity. The solid lines are the theoretical predictions \eqref{eqn:cavitation-free-marginal-dists}, using only the numerically determined gap location as an input.}
\label{fig:aging-cavity-free-dists}
\end{figure*}

Suppose now that the initial location of the gap is at $\bm{x}_0 = (x^-_0, x^+_0)$. For simplicity,  assume further that initially the  forward and reverse plastic strengths $y^\pm_\alpha$ are distributed independently, and according to the conditioned renewal distribution $r_{x_0^\pm}$,  so that for $\bm{y} = (y^-,y^+) \in \mathcal{S}_{\bm{x}_0}$, 
\begin{equation}
 f_{\bm{x}_0}(y^-,y^+) = r_{\bm{x}_0}(\bm{y}) =  r_{x^-_0}(y^-)\, r_{x^+_0}(y^+), 
 \label{eqn:f0-dist}
\end{equation}
where 
\begin{equation}
 r_x(y) = \frac{r(y)}{R(x)} \, \vmathbb{1}_{\{ y \ge x\}}
\end{equation}
is the conditional probability of $Y = y$ given that $Y \ge x$, and   $R(x) = e^{-(x/\lambda)^\beta}$ is the probability that $Y \ge x$. Thus the probability that $Y > y$ given $Y \ge x$ becomes
\begin{equation}
 R_x(y) = \frac{R(y)}{R(x)}, \quad y \ge x.
\end{equation}

Specializing to the case where the renewal distribution of plastic strengths is of Weibull type, 
cf. \eqref{eqn:weibull}, it follows that $R(x) = e^{-(x/\lambda)^\beta}$, so that 
\begin{equation}
 R_x(y) =  e^{-\left (y^\beta - x^\beta \right )/\lambda^\beta}, \quad y \ge x.
\end{equation}

We work out first the evolution of the distribution of plastic strengths in the case of cavitation-free aging, as illustrated in Fig.~\ref{fig:aging-illustration}(a). 
Letting $\bm{x}= (x^-,x^+) \in \mathcal{S}_{\bm{x}_0}$ and applying \eqref{eqn:auto-aging}, we find that 
\begin{equation}
 f_{\bm{x}}(\bm{y}) = r_{\bm{x}}(\bm{y}) = r_{x^-}(y^-) \, r_{x^+}(y^+), \quad 
 \bm{y} \in \mathcal{S}_{\bm x}.
 \label{eqn:cavitation-free-dists}
\end{equation}
The forward and reverse plastic strengths remain statistically independent, and their marginal distributions are given by 
\begin{equation}
  f^-_{\bm{x}}(y) = r_{x^-}(y), \quad \mbox{and} \quad  f^+_{\bm{x}}(y) = r_{x^+}(y).
  \label{eqn:cavitation-free-marginal-dists}
\end{equation}
Note that for $\bm{x} \in \mathcal{S}_{\bm{x}_0}$, the distribution of $f_{\bm{x}}(\bm{y})$ of plastic strengths does not depend on the initial location $\bm{x}_0$ of the gap.  

The fractions of sites $f^\pm_{\bm{x}}$ in the strips $\delta \mathcal{S}^\mp_{\bm{x}}$, cf. Fig.~\ref{fig:gap-equation-general}, are then given by 
\begin{equation}
  f^\pm_{\bm{x}}(x^\pm) = r_{x^\pm}(x^\pm) = \frac{r(x^\pm)}{R(x^\pm)}.
  \label{eqn:gap-densities-cavitation-free}
\end{equation}


For Weibull  distributed renewals this simplifies as
\begin{equation}
 f^\pm_{\bm{x}}(x^\pm) = \frac{\beta}{\lambda} \, \left ( \frac{x^\pm}{\lambda} \right )^{\beta - 1}. 
 \label{eqn:edge-weibull-2}
\end{equation}
When $\beta = 1$, the plastic strengths are exponentially distributed, 
\begin{equation}
 f^\pm_{\bm{x}}(x^\pm) = \frac{1}{\lambda}, 
 \label{eqn:cavitation-free-gap-densities}
\end{equation}
and the gap densities in this case are constant, i.e. they do not depend on the location $\bm{x}$ of the gap. 

\begin{figure*}[t!]
\includegraphics[width=\textwidth]{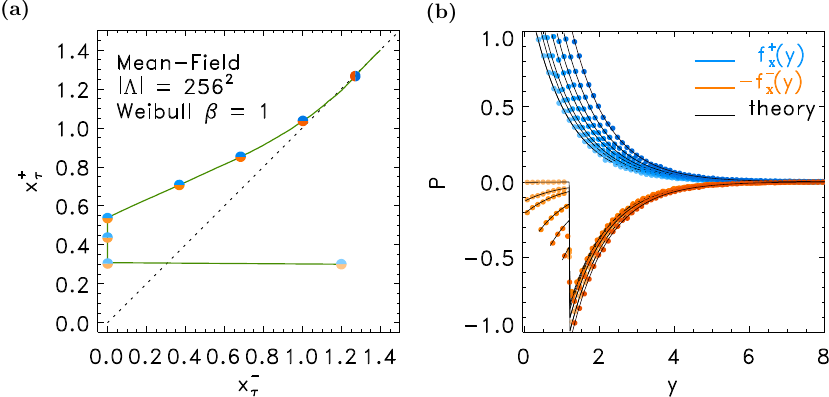}
\caption{
{\bf Evolution of the distribution of reverse and forward plastic strengths under aging with cavitation.}
The simulation of the stress-relaxation algorithm \ref{alg:mean-field} for a single realization with $\vert \Lambda \vert^2 = 256$. The system was prepared with reverse and forward plastic strengths drawn independently from exponential distributions with mean $\lambda = 1$ but conditioned to values larger than $x^-_0 = 1.2$ and $x^+_0 = 0.3$, respectively. Subsequent plastic strengths are sampled independently from an exponential distribution with mean $\lambda = 1$. The strain step was $\varepsilon_0 = 0.02$, resulting in an initial stress $\Sigma_0 = 0.4$.
(a) Flow in the gap plane. A gap in the reverse plastic strengths is formed and was found to be populated densely by time $\tau \approx 0.0015$. Points at which distributions of forward and reverse plastic strengths were sampled from the numerical data are shown by the circles and are plotted in (b) with matching colors of plot symbols and distributions. (b) The sampled distributions of forward (top) and reverse (bottom) plastic strengths. The latter have been reflected around the horizontal axis for clarity. 
The distribution of the reverse plastic strengths highlights the increased population of rejuvenated plastic strengths in the cavity during the unidirectional aging phase. With the onset of isophragmic aging, the width of the cavity narrows until it eventually clears when $x^-_\tau = x^-_0 = 1.2$.  
The solid lines are the theoretical predictions \eqref{eqn:distributions-cminus-general}, using only the initial gap $(x^-_0, x^+_0)$ and the numerically determined final gap location $(x^-_\tau, x^+_\tau)$ as inputs. The dependence of the distributions on the initial gap constitutes a memory. } 
\label{fig:aging-cavity-dists}
\end{figure*}

Fig.~\ref{fig:aging-cavity-free-dists}(a) is a plot of the evolution of the gaps $(x^-,x^+)$ on the gap plane for $\vert \Lambda \vert = 256^2$, obtained from simulations of the stress-relaxation algorithm \ref{alg:stress-relax-mf}, whose results were shown in Fig.~\ref{fig:gap-evol}(b). The initial values of the plastic strengths were drawn from an unconditioned Weibull distribution $r_0$ with $\beta = 2$ and $\lambda = 1$. The evolution starts out with an initial unidirectional aging phase where $x^-$ remains zero until the onset of isophragmic aging when $\tau \approx 0.5$, cf. Fig.~\ref{fig:gap-evol}(b). The data points in darkening shades of orange  and blue indicate the gap locations $\bm{x}_\tau$ at which the distributions $f^\pm_{\bm{x}_\tau}(y)$ of forward and reverse plastic strengths were sampled from the simulations. Fig.~\ref{fig:aging-cavity-free-dists}(b) shows these sampled distributions, with blue (orange) data points corresponding to the forward (reverse) plastic strengths. The distributions of reverse plastic strengths have been plotted as $-f^-_{\bm{x}_\tau}(y)$ for clarity. The analytical predictions, given by \eqref{eqn:cavitation-free-marginal-dists} are shown in black. We observe a very good agreement between simulation results and the predictions. 

Note that the first three gap locations fall within the unidirectional aging regime. Consequently, the distribution of reverse plastic strengths for these values is identical and given by $r_0$, as this distribution self-ages, cf. \eqref{eqn:auto-aging}. This is confirmed by our numerical results, showing that the sampled distributions indeed are statistically indistinguishable.

We turn next to the plastic strength distributions and gap densities, when the formation of a cavity is followed by isophragmic aging.  We consider first the case corresponding to Fig.~\ref{fig:aging-illustration}(b), where  the gap moves from $\bm{x}_0$ to $\bm{x}$ such that ${x}^- < x_0^-$ and ${x}^+ > x_0^+$. 

The distribution of plastic strengths is given by \eqref{eqn:cavitation-aging}. 
With the initial distribution $r_{\bm{x}_0}(\bm y)$ given by \eqref{eqn:f0-dist}, the term $r_{\bm{x}_0}(\mathcal{S}_{\bm{x}_0} \setminus \mathcal{S}_{\bm x})$ becomes
\begin{equation}
 r_{\bm{x}_0} \left (\mathcal{S}_{\bm{x}_0} \setminus \mathcal{S}_{\bm x} \right )  = 1 - \frac{R(x^+)}{R(x_0^+)}.
\end{equation}
Thus, 
\begin{equation}
 \mathcal{A}_{\bm{x}, \bm{x}_0} \, r_{\bm{x}_0} = r_{\bm{x}_0} \, \vmathbb{1}_{\mathcal{S}_{\bm x}}
 +  \left ( 1 - \frac{R(x^+)}{R(x_0^+)} \right ) \, r_{\bm x}.
 \label{eqn:aging3}
\end{equation}
Note that the support of the first term in the above expression is the set $\mathcal{S}_{\bm{x}_0} \cap \mathcal{S}_{\bm x}$, whose indicator function can be rewritten as
\begin{equation}
 \vmathbb{1}_{\mathcal{S}_{\bm{x}_0} \cap \mathcal{S}_{\bm x}} (y^-, y^+) = \vmathbb{1}_{[x_0^-,\infty)}(y^-) \,
 \vmathbb{1}_{[x^+,\infty)}(y^+).
\end{equation}
Therefore, the first term can be re-expressed as a product of conditional distributions on  $y^- > x^-_0$ and  $y^+ > x^+$ as 
\begin{align}
 r_{\bm{x}_0} \, \vmathbb{1}_{\mathcal{S}_{\bm x}} &= r_{x^-_0}(y^-) \, r_{x^+_0}(y^+)  
 \vmathbb{1}_{[x_0^-,\infty)}(y^-) \, \vmathbb{1}_{[x^+,\infty)}(y^+) \nonumber \\
 &= r_{x^-_0}(y^-) \, \frac{R(x^+)}{R(x^+_0)} \, r_{x^+}(y^+).  
\end{align}
Substituting into \eqref{eqn:aging3} and up factorizing the distributions, we obtain
\begin{align}
 &\mathcal{A}_{\bm{x}, \bm{x}_0} \, r_{\bm{x}_0} \label{eqn:dists-cavitation} \\
 &= \left [ \frac{R(x^+)}{R(x^+_0)} \, r_{x^-_0}(y^-) + \left ( 1 - \frac{R(x^+)}{R(x^+_0)} \right ) \, r_{x^-}(y^-) \right ]
 \, r_{x^+}(y^+). \nonumber 
\end{align}

We see from \eqref{eqn:dists-cavitation} that the reverse and forward plastic strengths are still statistically independent, with their marginal distributions given by
\begin{align}
 f^-_{\bm x}(y^-) &= \frac{R(x^+)}{R(x^+_0)} \, r_{x^-_0}(y^-) + \left ( 1 - \frac{R(x^+)}{R(x^+_0)} \right ) \, r_{x^-}(y^-), \nonumber \\
 f^+_{\bm x}(y^+) &= r_{x^+}(y^+).
 \label{eqn:marginals-cavitation}
\end{align}
The domains of support of the conditional distributions are as allowed by their conditioning.

Eq.~\eqref{eqn:marginals-cavitation} shows that the marginal distribution $f^-_{\bm x}(y^-)$ of the reverse plastic strengths is a mixture of two distributions. 
In the limit when $x^- \nearrow x^-_0$, the two conditional distributions become identical, i.e. $f^-_{\bm x}(y^-) \to r_{\bm{x}_0}(y^-)$ as $x^- \nearrow x^-_0$. In fact, if after having reached $\bm{x}$, the subsequent aging continues to be  isophragmic, the reverse gap $x^-$ will eventually become $x^-_0$ again. The cavity $[x^-, x^-_0)$ will have been {\em cleared},   and the marginal distribution of reverse plastic strengths will be given by its initial distribution $r_{x^-_0}(y^-)$. 

To summarize, for initial conditions leading to a cavity in the reverse plastic strengths, the distribution of  plastic strengths are independent with their marginal distributions given by 
\begin{align}
 f^-_{\bm x}(y^-) &= \left \{ \begin{array}{ll} 
                              \frac{R(x^+)}{R(x^+_0)} \, r_{x^-_0}(y^-) + \left ( 1 - \frac{R(x^+)}{R(x^+_0)} \right ) \, r_{\bm x^-}(y^-), & x^- < x^-_0, \\
                              r_{\bm x^-}(y^-), & x^- \ge x^-_0,
                             \end{array}
                             \right. \nonumber \\
 f^+_{\bm x}(y^+) &= r_{\bm x^+}(y^+), \quad x^+ \ge x^+_0. \label{eqn:distributions-cminus-general}
\end{align}
The corresponding  gap densities $f^\pm_{\bm x}(\bm{x}^\pm)$ thus become 
\begin{align}
 f^-_{\bm x}(x^-) &= \left \{ \begin{array}{ll} 
                              \left ( 1 - \frac{R(x^+)}{R(x^+_0)} \right ) \, r_{\bm x^-}(x^-), & x^- < x^-_0, \\
                              r_{\bm x^-}(x^-), & x^- \ge x^-_0,
                             \end{array}
                             \right. \nonumber \\
 f^+_{\bm x}(x^+) &= r_{\bm x^+}(x^+), \quad x^+ \ge x^+_0. \label{eqn:gap-densities-cminus-general}
\end{align}

Observe that the presence of the cavity has encoded a memory into the distributions of reverse plastic strengths.  The density $f^-_{\bm x}(x^-)$ of reverse plastic strengths at the gap does not only depend on the current location of the gap $\bm{x}$, but also on the right boundary $x^-_0$ of the cavity. Once the cavity has been cleared, and hence $\bm{x}$ is located again within $\mathcal{S}_{\bm{x}_0}$, the distribution of plastic strengths and their marginal densities are as if the evolution had been cavitation-free, cf. \eqref{eqn:cavitation-free-dists} and \eqref{eqn:gap-densities-cavitation-free}. The memory of the cavity, and hence $x^-_0$, has been erased.  

For exponentially distributed plastic strengths \eqref{eqn:gap-densities-cminus-general} becomes
\begin{align}
 f^-_{\bm x}(x^-) &= \left \{ \begin{array}{ll} 
                              \frac{1}{\lambda} \, \left ( 1 - e^{-(x^+ - x^+_0)/\lambda} \right ), & x^- < x^-_0, \\
                              \frac{1}{\lambda}, & x^- \ge x^-_0,
                             \end{array}
                             \right. \nonumber \\
 f^+_{\bm x}(x^+) &= \frac{1}{\lambda}, \quad x^+ \ge x^+_0. \label{eqn:gap-densities-cminus}
\end{align}

Finally, consider the case where the gap moves from $\bm{x}_0$ to $\bm{x}$ such that ${x}^- > x_0^-$ and ${x}^+ < x_0^+$, as illustrated in Fig.~\ref{fig:aging-illustration}(c). This produces a cavity in the forward plastic strengths, and the distribution of plastic strengths and gap densities can be derived in an analogous manner. We therefore simply state the results.

Depending on whether the cavity has been cleared or not, the marginal distribution of plastic strengths are given by 
\begin{align}
 f^-_{\bm x}(y^-) &= r_{\bm x^-}(y^-), \quad x^- \ge x^-_0, \label{eqn:distributions-cplus-general} \\
 f^+_{\bm x}(y^+) &= \left \{ \begin{array}{ll} 
                              \frac{R(x^-)}{R(x^-_0)} \, r_{x^+_0}(y^+) + \left ( 1 - \frac{R(x^-)}{R(x^-_0)} \right ) \, r_{\bm x^+}(y^+), & x^+ < x^+_0, \\
                              r_{\bm x^+}(y^+), & x^+ \ge x^+_0,
                             \end{array}
                             \right. \nonumber
\end{align}
while the gap densities $f^\pm_{\bm x}(\bm{x}^\pm)$ become
\begin{align}
 f^-_{\bm x}(x^-) &= r_{\bm x^-}(x^-), \quad x^- \ge x^-_0, \nonumber \\
 f^+_{\bm x}(x^+) &= \left \{ \begin{array}{ll} 
                              \left ( 1 - \frac{R(x^-)}{R(x^-_0)} \right ) \, r_{\bm x^+}(x^+), & x^+ < x^+_0, \\
                              r_{\bm x^+}(x^+), & x^+ \ge x^+_0.
                             \end{array}
                             \right. \label{eqn:gap-densities-cplus}
\end{align}

For exponentially distributed plastic strengths, these densities simply further as
\begin{align}
 f^-_{\bm x}(x^-) &= \frac{1}{\lambda}, \quad x^- \ge x^-_0, \nonumber \\ 
 f^+_{\bm x}(x^+) &= \left \{ \begin{array}{ll} 
                              \frac{1}{\lambda} \, \left ( 1 - e^{-(x^- - x^-_0)/\lambda} \right ), & x^+ < x^+_0, \\
                              \frac{1}{\lambda}, & x^+ \ge x^+_0.
                             \end{array}
                             \right. 
\end{align}

\section{Flows generated by the gap equation}
\label{sec:flows}

In the previous two sections we derived the gap equation and the evolution of the distribution of plastic strengths under aging. As we have seen, the aging of these distributions steers the relaxation process governed by the gap equation. This induces trajectories of gaps $(x^-_\tau, x^+_\tau)$ in the gap plane.  In this section we give a detailed theoretical description of the flow of gaps. We start out by presenting numerical results obtained from simulations of the mean-field stress relaxation algorithm \ref{alg:mean-field} and discuss the main features of the gap flows. We next turn to the gap equations and their exact solutions for a particular set of initial conditions. We conclude this section with a discussion of the general properties of flows generated by the gap equations, and how these flows are constitute an example of directed aging \cite{pashine2019directed}.

\begin{figure}[t!]
\includegraphics[width=\columnwidth]{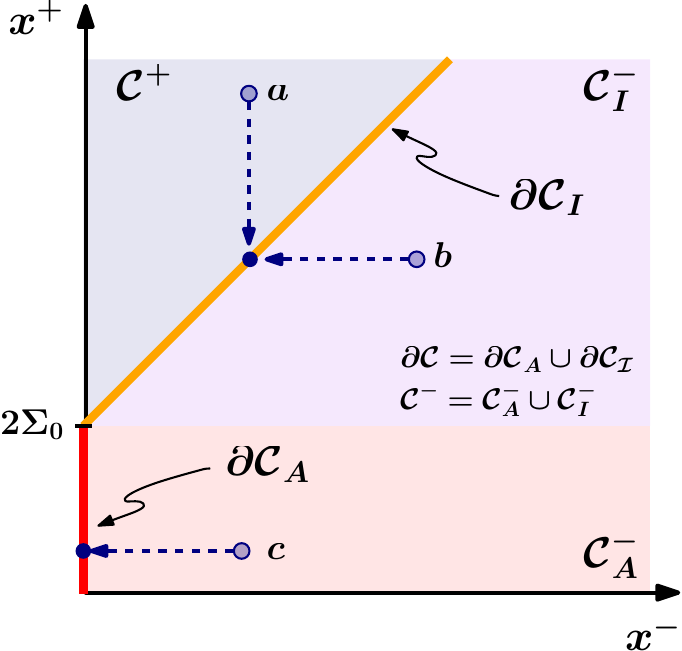}
\caption{{\bf Initial conditions in the gap-plane leading to cavitation.} The initial stress $\Sigma_0$ determines the cavitation boundary $\partial \mathcal{C}$, shown by the segments of red and orange lines, and given by \eqref{eqn:termination-area}. Any initial gap $\bm{x} = (x^-_0, x^+_0)$ that does not lie on the cavitation boundary causes the creation of a cavity at $\tau = 0^+$. For an initial gap $\bm{a}$ above this boundary the cavity is created in the forward plastic strength and its rapid population leads to a projection onto the boundary along the vertical axis, as indicated by the dashed arrow. For initial gaps below the cavitation boundary, a cavity in the reverse plastic strengths is formed. Depending on whether $x^+_0 < 2\Sigma_0$ or not, the projection is onto the unidirectional or isophragmic aging segment of the boundary $\partial \mathcal{C}_A$ and $\partial \mathcal{C}^-_I$, respectively. The initial gaps labeled $\bm{c}$ and $\bm{b}$ illustrate these two cases. }  
\label{fig:ic-gap-plane}
\end{figure}

\subsection{Domains of initial gaps}

As we have seen in section \ref{subseq:gap-plane-cavitation}, given an initial stress $\Sigma_0$, the gap plane 
$x^- \ge 0$, $x^+ \ge 0$ is separated by the cavitation boundary \eqref{eqn:termination-area} into three domains of initial conditions $(x^-_0, x^+_0)$, as illustrated in Fig.~\ref{fig:ic-gap-plane}: 
\begin{itemize}
 \item [$\mathcal{C}^+$:] the region above the cavitation boundary, i.e. the set of points $(x^-_0, x^+_0)$ for which 
$\tilde{x}^+_0 > \tilde{x}^-_0$, 
\item [$\mathcal{C}^-$:] the region to the right of the boundary, i.e. $\tilde{x}^+_0 < \tilde{x}^-_0$, and which is formed by the union of the domains $\mathcal{C}^-_A = \{0 < x^-_0 , 0 \le x^+_0 < 2\Sigma_0 \}$ and $\mathcal{C}^-_I = \{   0< x^-_0, 2 \Sigma_0 \le x^+_0 < x^-_0 + 2\Sigma_0 \}$, 
\item [$\mathcal{\partial C}$:] the cavitation boundary itself, i.e. the set of initial conditions $(x^-_0, x^+_0)$ for which 
$x^-_0 = \max(0, x^+_0 - 2\Sigma_0)$, which is the union of the linear segments $\mathcal{\partial C}_I$ and $\mathcal{\partial C}_A$. 
\end{itemize}

All initial gaps $(x^-_0, x^+_0)$ which do not lie on the cavitation boundary give rise to the creation of a cavity and its population. As explained before, for large system sizes $\vert \Lambda \vert$, the population of the cavity is very fast and can therefore assumed to happen instantaneously and at constant stress. For these initial conditions we therefore assume that at $\tau = 0^+$ a cavity has been formed and is densely populated. Consequently, at $\tau = 0^+$ the external stress is still $\Sigma_0$, while the gap is now located  on the cavitation boundary at some point $(x^-_{0^+},x^+_{0^+})$.

\begin{figure*}[t!]
\includegraphics[width=\textwidth]{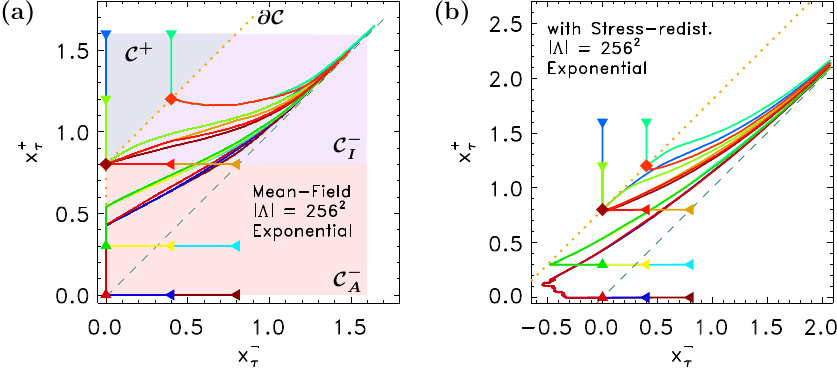}
\caption{{\bf Flow on the gap plane -- numerical results.} Shown are numerical results obtained from a single realization of the elastoplastic model for system size $\vert \Lambda \vert = 256^2$. The initial value of the stress is $\Sigma_0 = 0.4$,  and plastic strengths $(y^-_\alpha, y^+_\alpha)$ at sites $\alpha$ are initially drawn from exponential distribution of unit mean conditioned on $y^\pm \ge x^\pm_0$, where $\bm{x}_0 = (x^-_0, x^+_0)$ is the value of the initial gap. The plastic strengths of sites undergoing local yield events are sampled from an (unconditioned) exponential distribution with unit mean. Flows starting from different initial gap values are shown in different colors, with the initial gaps marked as triangles or diamonds depending on whether the gap lies on the cavitation boundary (orange dashed line) or not. (a) Gap flows generated by the mean-field version of the elastoplastic model, Algorithm \ref{alg:mean-field}. (b) Gap flows from the elastoplastic model with stress redistributions. The flows in panels (a) and (b) are qualitatively similar. Refer to text for further details. } 
\label{fig:phase-evol}
\end{figure*}

Under such conditions, gaps initiallly located in $\mathcal{C}^- = \mathcal{C}^-_I \cup\mathcal{C}^-_A$, i.e. to the right of the cavitation boundary $\partial \mathcal{C} = \mathcal{\partial C}_I \cup \mathcal{\partial C}_A $
move at constant $x^+_0$ to the cavitation boundary $\partial \mathcal{C}$.  
Conversely, when the initial gap lies above the cavitation boundary in $\mathcal{C}^+$,  
the initial gap moves at constant $x^-_0$ to the cavitation boundary $\partial \mathcal{C}$. The rapid changes of gaps due to cavitation are illustrated in Fig.~\ref{fig:ic-gap-plane} for three representative initial conditions, $a$, $b$ and $c$. Hence, in the limit of large system sizes, cavitation induces a projection whereby initial points $(x^-_{0},x^+_{0})$ on the gap plane are projected onto points $(x^-_{0^+},x^+_{0^+})$ on the cavitation boundary defined by $\Sigma_0$. 

As a result of cavity formation, multiple initial conditions $(x^-_{0},x^+_{0})$ are mapped onto the same point $(x^-_{0^+},x^+_{0^+})$ on the cavitation boundary. As we demonstrated in the previous section, the presence of a cavity structures the distribution of plastic strengths, cf. \eqref{eqn:distributions-cminus-general} and \eqref{eqn:distributions-cplus-general}. As a result, these distributions depend also on the initial gap location $(x^-_{0},x^+_{0})$, i.e. its location prior to the formation of the cavity. Therefore, the evolution of the gaps depends also on $(x^-_0, x^+_0)$. In other words, the initial stress $\Sigma_0$ and the projected location $(x^-_{0^+},x^+_{0^+})$ onto the cavitation boundary do not suffice to determine the evolution of stresses and gaps for later $\tau > 0$. Rather, as long as the cavities are not cleared, the flows in the gap plane carry a memory of initial condition, and more generally, their deformation history.

\subsection{Numerical Results}

We next present a summary of the gap flow obtained from simulations of the mean-field stress relaxation algorithm \ref{alg:mean-field}. We assume that the initial bare plastic strengths 
$\{ (x^-_\alpha, x^-_\alpha) \}_{\alpha \in \Lambda}$ have been drawn independently from parent distributions $f^\pm_0$. As in the previous section, we assume these distributions to be conditioned renewal distributions so that 
\begin{equation}
 f^\pm_0 = r_{x^\pm_0},
\end{equation}
and the gap is initially located at $(x^-_0, x^+_0)$ on the gap plane. The initial gaps $x^\pm_0 \ge 0$ can be thought of as parametrizing the prior aging of the sample. 
Unless noted otherwise, for all numerical results to be presented in this section, we chose the distribution $r_0$ to be exponential with unit mean, i.e. Weibull with parameters $\beta = 1$, $\lambda = 1$.  For all simulations shown, we have fixed $\Delta \Sigma$ such that $\vert \Lambda \vert \Delta \Sigma = 0.35$. We assume that initially there has been a step-like increase of shear strain from $\varepsilon = 0$ to $\varepsilon_0 = 0.02$, so that the initial stress is $\Sigma_0 = 2\mu \varepsilon_0 = 0.4$.

Fig.~\ref{fig:phase-evol}(a) shows the evolution of gaps $(x^-_\tau, x^+_\tau)$ out of various initial conditions $(x^-_0, x^+_0)$ which have been marked by triangles or diamonds of different color. The dotted line in orange is the cavitation boundary $\partial \mathcal{C}$, while the green dashed diagonal $x^+ = x^-$ is the isophragmic aging line at zero stress. All of the flows shown eventually converge to this line, meaning that at late times, the stress relaxes to zero.

Consider first the four initial conditions  in Fig.~\ref{fig:phase-evol}(a) which lie in the region $\mathcal{C}^-_A$, i.e. the set of points with $x^-_0 = 0.4$ or $x^-_0 = 0.8$ and $x^+_0 = 0.0$ or $x^+_0 =  0.3$.  
The flow from these initial conditions is marked by the left-pointing triangles colored yellow, cyan, blue and brown. As a result of the cavity formation, these initial conditions first flow towards the segment $\partial \mathcal{C}^-_A$ of the cavitation boundary, for which $x^- = 0$. As already discussed, the change in $x^+$ is negligible and vanishes as $\vert \Lambda \vert \to \infty$.  
Once these trajectories reach $\partial \mathcal{C}_A$, the forward gap $x^+_\tau$ increases while $x^-_\tau = 0$, and the gap  moves  along the  segment $\partial \mathcal{C}_A$ of the cavitation boundary. This is the unidirectional aging regime, where local yield events are triggered by the forward thresholds only. The forward gap $x^+_\tau$ increases, while the reverse gap $x^-_\tau$ remains zero, its lowest possible value. The transition to isophragmic aging is marked by some time $\tau^*$ and a location $x^+_{\tau^*}$ on $\partial \mathcal{C}_A$ beyond which, $x^-_\tau$ starts to become nonzero and  the flow curves moves away from the cavitation boundary  associated with $\Sigma_0$. This happens when the forward and reverse dressed gaps $\tilde{x}^\pm_\tau$ become equal, and the reverse plastic strengths start to trigger local yield events as well. It marks the onset of the isophragmic aging regime. 

Note that until $\tau = \tau^*$, the cavity $[0, x^-_0)$ created at $\tau = 0^+$  gets populated,  while its extent does not change. With the onset of isophragmic aging at $ \tau = \tau^*$, the reverse gap $x^-_\tau$ becomes non-zero, and the left boundary of the cavity $[x^-_\tau, x^-_0)$ starts to increase. For $\tau > \tau^*$, the cavity region $[x^-_\tau, x^-_0)$ continues to narrow until it is cleared at some {\em clearance time} $\tau_c$ when $x^-_\tau =  x^-_0$. 

Consider next the flow out of the three initial conditions in Fig.~\ref{fig:phase-evol}(a),  for which initially $x^+_0 = 0$, and which have been marked in brown, blue and red. These flow curves move together up to the onset of isophragmic aging. From there on, they separate from each other one by one. An inspection of the curves reveals that each of these curves separates when its cavity is cleared, i.e. at a time $\tau_c$ when $x^-_{\tau_c} = x^-_0$. 

Note that for all initial gaps lying in $\mathcal{C}^-_A$, the stress relaxation starts with cavitation followed by an unidirectional aging phase which crosses over into isophragmic aging at $\tau = \tau_c$. An unidirectional aging phase is absent from initial conditions starting in $\mathcal{C}^-_I$ or $\mathcal{C}^+$. Here the aging behavior is characterized by instant formation of a cavity and subsequent isophragmic aging.

For comparison, we show in Fig.~\ref{fig:phase-evol}(b) the gap flow obtained from numerical simulations of our EPM for the same initial conditions and renewal distribution, but with stress-redistribution. We see that the features of the flow of gaps are qualitatively similar. These flows suggest the existence of  cavitation boundaries, whose ``unidirectional aging'' segment is deformed as a result of the stress redistributions, cf. also the discussion  Fig.~\ref{fig:gap-evol}(a) in section \ref{sec:numerical-results}. A more detailed analysis of the flow of gaps and its relation to the prescription of stress redistribution will be left for future work.  
 
\subsection{Analytical Results}
\label{subseq:analytical-results}

The qualitative description emerging from the numerical results presented in the previous section can be substantiated by studying the solutions of the gap equation \eqref{eqn:gapeq}. In order to obtain analytical results, we confine ourselves to the case of exponential renewals of plastic strengths. We will first consider initial condition $(x^-_0, x^+_0)$ that start out on the cavity boundary $\partial \mathcal{C}$ so that the subsequent evolution of gaps remains cavity free. These sets of initial conditions allow for explicit analytic solutions. We then turn to initial conditions $(x^-_0, x^+_0) \in \mathcal{C}^-_A$ whose stress relaxation involves the formation of a cavity and subsequent unidirectional aging that crosses over to isophragmic aging. Here, analytic expressions can be obtained up to the onset of isophragmic aging only \footnote{Approximate solutions can be obtained however in the isophragmic aging regime. Further details are given at the end of Section \ref{subseq:peak-conditions}. We will not pursue these approximate solutions in this paper.}. Beyond this, we obtain our theoretical predictions by numerically integrating the gap equations. Next, we consider initial conditions in $\mathcal{C}^-_I$ and $\mathcal{C}^+$, which right after cavitation undergo isophragmic aging. 
We conclude this section with a general qualitative analysis of the evolution of gaps generated by the gap equation. In particular we explain how the creation of a gap and its eventual clearance bundles trajectories of initial conditions together. Flows separate from such bundles in the isophragmic aging regime when their initial gaps clear. In fact, as we will see, once a cavity is cleared, the subsequent evolution is governed by cavity-free isophragmic aging. 

\begin{figure}[t!]
\includegraphics[width=\columnwidth]{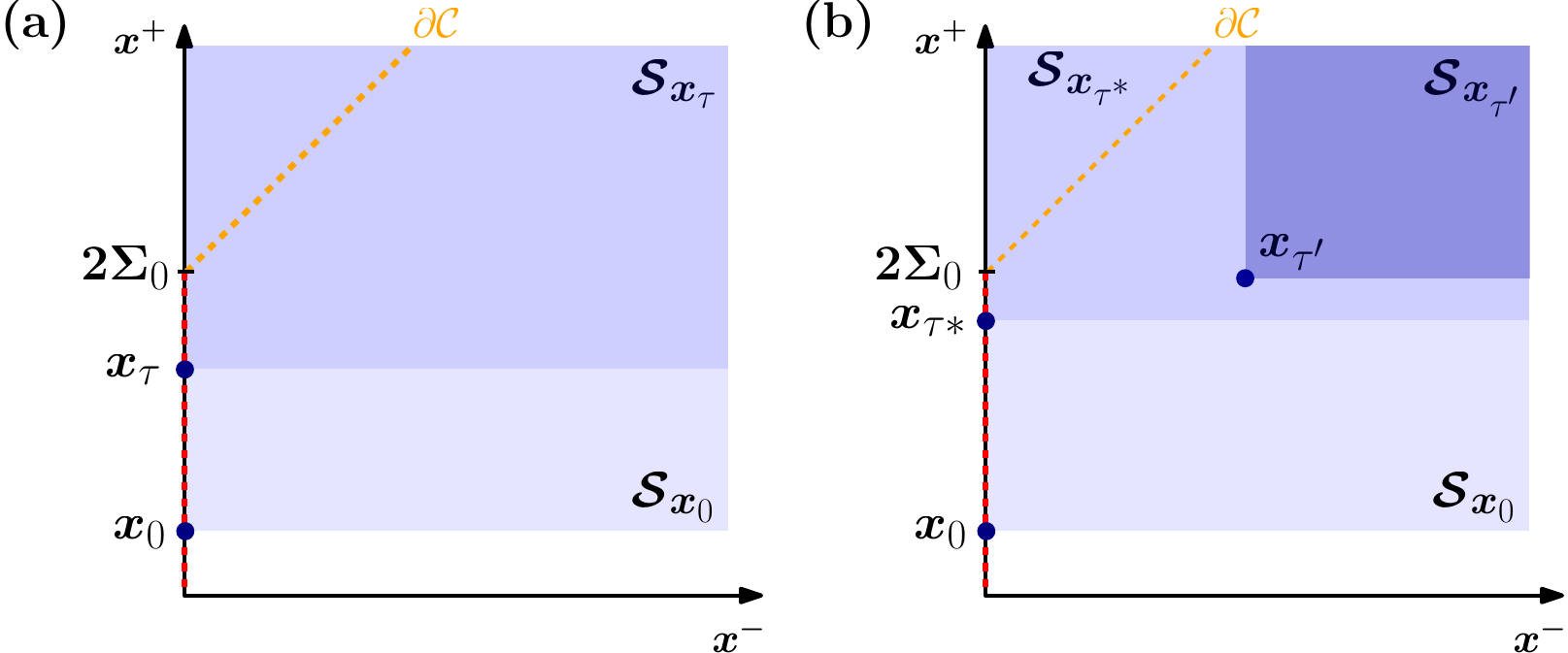}
\caption{{\bf Cavitation-free stress relaxation.} Given the initial stress $\Sigma_0$, gaps starting out on the cavitation boundary (dashed red an orange lines) undergo cavitation-free again. (a) Initial gap $\bm{x}_0$ located on the unidirectional segment of the cavitation boundary (red dashed line). Subsequent aging moves the gap $\bm{x}_\tau$ along the cavitation boundary up to some time $\tau^*$ and gap $\bm{x}_{\tau^*}$, as shown in (b). For $\tau > \tau^*$, isophragmic aging commences where both the forward and reverse gaps, $x^+_\tau$ and $x^-_\tau$ start to increase and  the gap moves away from the cavitation boundary. Through out the stress-relaxations the admissibility quadrants are nested: for all $0 \le \tau \le \tau'$, the corresponding quadrants satisfy $\mathcal{S}_{\bm{x}_{\tau'}} \subset \mathcal{S}_{\bm{x}_{\tau}} \subset \mathcal{S}_{\bm{x}_{0}}$.} 
\label{fig:isotropic-aging-analytics}
\end{figure}

\subsubsection{Stress relaxation without cavities}

We are interested in the evolution of the gaps starting out from an initial point $\bm{x}_0 = (x^-_0, x^+_0)$ at initial stress $\Sigma_0$ on the cavitation boundary $\partial \mathcal{C}$, as illustrated in Fig.~\ref{fig:isotropic-aging-analytics}(a). We will first consider initial points lying on its unidirectional aging segment $\partial \mathcal{C}_A$, i.e. the set of initial conditions with $x^-_0 = 0$ and $0 \le x^+_0 < 2 \Sigma_0$. Since on $\partial \mathcal{C}_A$ the forward dressed gap is smaller than the reverse gap, the initial phase of the evolution is governed by unidirectional aging; therefore the gap equations \eqref{eqn:gapeq}, which assume isophragmic aging, are not applicable. Using a similar approach, we will derive the gap equation under unidirectional aging. The numerical results presented in Fig.~\ref{fig:gap-evol}(b) and Fig.~\ref{fig:phase-evol}(a) reveal that  the unidirectional phase crosses over into the isophragmic aging regime at some time $\tau^*$ and at some point $(0, x^*) \in \partial \mathcal{C}_A$. For $\tau' \ge \tau^*$, the isophragmic aging regime is maintained as long as the externally applied strain is not changed, cf. Fig.~\ref{fig:isotropic-aging-analytics}(b). As we will see shortly, throughout these two aging regimes, the external stress $\Sigma_\tau$ monotonically relaxes to zero. 

For $\tau < \tau^*$, all local yield events are triggered by the forward instabilities. The initial distribution of forward and reverse plastic strengths at the initial gap $\bm{x}_0 = (0, x^+_0)$ is assumed to be of the form
\begin{equation}
 f_{\bm{x}_0}(y^-,y^+)  = r_{\bm{x}_0}(y^-, y^+) = r_0(y^-) \, r_{x^+_0}(y^+), 
 \label{eqn:f0-ini-gap}
\end{equation}
where 
\begin{equation}
 r_x(y) = \frac{1}{\lambda}\, e^{-(y-x)/\lambda}, \quad y\ge x, 
\end{equation}
is the exponential distribution conditioned on the event $y \ge x$. The marginals of $f_{\bm{x}_0}(y^-,y^+)$ are given as
\begin{align}
 f^+_0(y^+) &=  r_{x^+_0}(y^+) = \frac{1}{\lambda} e^{-(y^+ - x^+_0)/\lambda}, \quad y^+ \ge x^+_0, \nonumber \\
 f^-_0(y^-) &=  r_0(y^-) = \frac{1}{\lambda} e^{-y^-/\lambda}, \quad y^- \ge 0.
\end{align}

Suppose that at some time $\tau$ the gap is located at $\bm{x}_\tau$, as depicted in Fig.~\ref{fig:isotropic-aging-analytics}(a). By this time, all sites whose plastic strengths lie in the region $\mathcal{S}_{\bm{x}_0} \setminus \mathcal{S}_{\bm{x}_\tau}$ will have resampled their plastic strengths. 

Since $\bm{x}_\tau \in \mathcal{S}_{\bm{x}_0}$, the conditions of cavitation-free aging hold, and we can apply the results obtained in section \ref{subsub:cavitation-free-aging}.  By our choice of initial distribution \eqref{eqn:f0-ini-gap}, 
and using \eqref{eqn:auto-aging},  we find that 
\begin{equation}
 \mathcal{A}_{\bm{x}_\tau, \bm{x}_0} \, r_{\bm{x}_0}(y^-, y^+) = r_{\bm{x}_\tau}(y^-, y^+),
\end{equation}
where 
\begin{equation}
 r_{\bm{x}_\tau}(y^-, y^+) = r_0(y^-) \, r_{x^+_\tau}(y^+)
 \label{eqn:kernel}
\end{equation}

The fraction of sites undergoing a forward local yield events until time $\tau$ is given by $r_{\bm{x}_0}(\mathcal{S}_{\bm{x}_0} \setminus \mathcal{S}_{\bm{x}_\tau})$. The average number of these sites is therefore  
\begin{equation}
 \nu^+ =  \vert \Lambda \vert \, r_{\bm{x}_0}(\mathcal{S}_{\bm{x}_0} \setminus \mathcal{S}_{\bm{x}_\tau}) =  \vert \Lambda \vert  \, \left ( 1  
 - e^{-( x^+_\tau - x^+_0)/\lambda} \right ). 
\end{equation}
The success probability $P_\tau$ of each of their attempted renewals is  
\begin{equation}
 P = r_{\bm{0}} (\mathcal{S}_{\bm{x}_\tau})  = e^{-x^+_\tau/\lambda}, 
\end{equation}
so that the average number of renewals  up to time $\tau$  is given by 
\begin{equation}
 n = \frac{\nu^+}{P} = \vert \Lambda \vert \, \left ( e^{x^+_\tau/\lambda} - e^{x^+_0/\lambda} \right ).
 \label{eqn:nuplus}
\end{equation}
Noting that $\tau = n/\vert \Lambda \vert$, we obtain  $x^+_\tau$ as 
\begin{equation}
  x^+_\tau = \lambda \, \ln \left ( e^{x^+_0/\lambda} + \tau \right ). 
  \label{eqn:xtau-aniso2}
\end{equation}

Since each failed renewal reduces the external stress by an amount of $\Delta \Sigma$, the stress $\Sigma_\tau$ at time $\tau$ is  given by 
\begin{equation}
 \Sigma_\tau = \Sigma_0 - n \Delta \Sigma = \Sigma_0 - \tau \vert \Lambda \vert \Delta \Sigma. 
 \label{eqn:sigma_tau}
\end{equation}
Recall that in the hydrodynamic regime of interest, the local stress drops $\Delta \Sigma$ are of order $\vert \Lambda \vert^{-1}$, so that $\vert \Lambda \vert \Delta \Sigma$ is of order one. 

With $\tau^*$ being the time of the onset of isophragmic aging, denote by $x^* = x^+_{\tau^*}$ the corresponding position of the forward gap, and define 
\begin{equation}
 v = 2  \, \frac{\vert \Lambda \vert \Delta \Sigma}{\lambda} \, \left ( e^{x^+_0/\lambda} + \tau^* \right ). 
 \label{eqn:udef2}
\end{equation}
Imposing the condition $\tilde{x}^+_{\tau^*} = \tilde{x}^-_{\tau^*}$ and noting that $x^-_{\tau^*} = 0$ at the onset of isophragmic aging, yields
\begin{equation}
 x^* - \Sigma_{\tau^*} = \Sigma_{\tau^*}. 
 \label{eqn:onset-iso}
\end{equation}
Combining \eqref{eqn:onset-iso} with \eqref{eqn:xtau-aniso2} and \eqref{eqn:sigma_tau} in order to eliminate $x^*$ in favor of $\tau$, and re-expressing $\tau^*$ in terms of $v$ using \eqref{eqn:udef2},  we find 
\begin{equation}
 v e^v = 2  \, \frac{\vert \Lambda \vert \Delta \Sigma}{\lambda} \, e^{\frac{2}{\lambda} \, \left [
 \Sigma_0 + \vert \Lambda \vert  \Delta \Sigma \, e^{x^+_0/\lambda} \right ]}.
 \label{eqn:lambert}
\end{equation}
The RHS of this equation is determined by the initial condition and model parameters, which are all known. Thus $v$ is determined from \eqref{eqn:lambert}, given in terms of the Lambert function. Given $v$, \eqref{eqn:udef2} in turn determines $\tau^*$,  and finally, $x^*$ is obtained from \eqref{eqn:xtau-aniso2}. 

We have thus determined the time $\tau^*$ as well as the value of the positive gap $x^*$ at the end of the unidirectional aging regime. These values serve as inputs to the gap equation \eqref{eqn:gapeq} that describes the subsequent regime of isophragmic aging. We turn next to the analytical solution in this regime. 

For times $\tau \ge \tau^*$, the aging is isophragmic, with the position of the gap at its onset given as $(x^-_{\tau^*}, x^+_{\tau^*}) = (0, x^*)$. Since the evolution of gaps remains cavity-free,  the distribution of forward and reverse plastic strengths are initially  given by
\begin{align}
 f^+_{\tau^*}(y^+) &= r_{x^*}(y^+), \nonumber \\
 f^-_{\tau^*}(y^-) &= r_{0}(y^-),
\end{align}
while for any time $\tau > \tau^*$,  they become, cf. \eqref{eqn:cavitation-free-dists}, 
\begin{equation}
 f_{\tau}(y^-, y^+) = r_{x^-_\tau}(y^-) \, r_{x^+_\tau}(y^+). 
\end{equation}
The forward and reverse plastic strengths thus  
remain independently distributed random variables conditioned on the current gap location. In the case of exponentially distributed plastic strengths, we find from \eqref{eqn:cavitation-free-gap-densities} that the gap densities for all $\tau \ge \tau^*$, are given by 
\begin{align}
 f^+_\tau &= f^+_{x^+_\tau}(x^+_\tau) = \frac{1}{\lambda}, \nonumber \\
 f^-_\tau &= f^-_{x^-_\tau}(x^-_\tau) = \frac{1}{\lambda}.
\end{align}
In other words, these gap densities are constant, i.e. independent of the location of the gap, and moreover, they are equal. From \eqref{eqn:fphidef} we see that $f_\tau = 0$ while $\phi_\tau = 1/\lambda$. As a result of these simplification, the gap equation \eqref{eqn:gapeq} becomes
\begin{equation}
 \frac{\rm d}{ {\rm d}\tau}  \left ( \begin{array}{c}
                                         x^- \\  x^+
                                       \end{array}
                                \right )
= \frac{\lambda}{2}\, e^{-(x^- + x^+)/\lambda}  \, 
\left [ \left ( \begin{array}{c} 
                 1 \\ 1
                \end{array}
\right )  - \frac{b}{a} \,  \left ( \begin{array}{r} 
                 1 \\ -1
                \end{array}
\right ) 
\right ].
\label{eqn:gapeq2}
\end{equation}
Using \eqref{eqn:bias-term} we find
\begin{equation}
 \frac{b}{a} = - C  \, {\rm sgn} \left (x^+_n - x^-_n \right )\,  e^{(x^- + x^+)/\lambda} \, \left ( 1 - e^{- \vert x^+ - x^-\vert /\lambda} \right ),  
\end{equation}
with 
\begin{equation}
 C = \frac{\frac{2 \vert \Lambda \vert \Delta \Sigma}{\lambda}}{1 + \frac{2 \vert \Lambda \vert \Delta \Sigma}{\lambda}}.
\end{equation}

Making the variable changes
\begin{align}
 X &= x^+ + x^-, \nonumber \\
 x &= x^+ - x^-,
\end{align}
leads to a system of decoupled ODEs
\begin{align}
 \frac{ {\rm d}X}{ {\rm d} \tau } &= \lambda \, e^{-X/\lambda}, \nonumber \\
 \frac{ {\rm d}x}{ {\rm d} \tau } &= -\lambda C \, {\rm sgn}(x) \, \left ( 1 - e^{-\vert x \vert/\lambda} \right ).
 \label{eqn:gapeqxX}
\end{align}

\begin{figure}[t!]
\includegraphics[width=0.75\columnwidth]{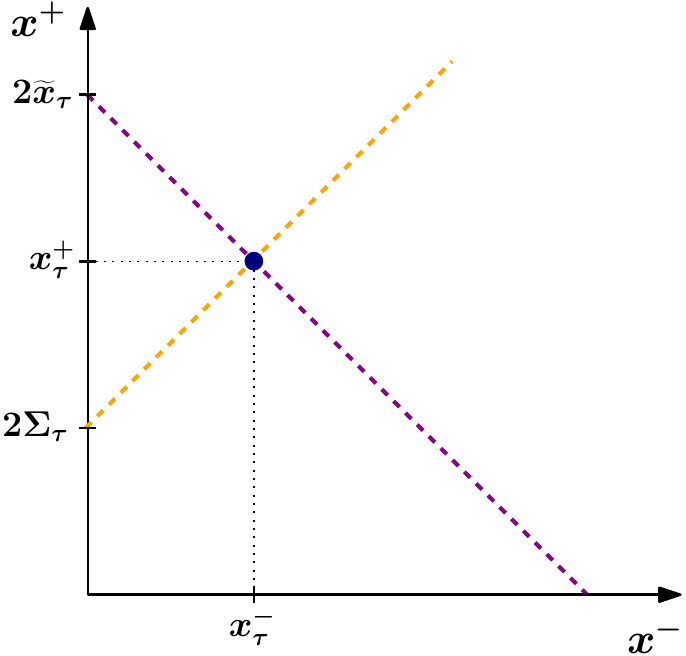}
\caption{{\bf Representation of stress and minimum gap on the gap plane.} Under isophragmic aging conditions, the external stress $\Sigma_\tau$ and minimum gap $\tilde{x}_\tau = \tilde{x}^-_\tau = \tilde{x}^+_\tau$ can be read off from the flow on the gap plane. From \eqref{eqn:sigma_etc_vs_x_X}, we see that when the bare gap is at location $\bm{x}_\tau$, the $x^+$-axis  intercepts of the dashed lines of slopes $1$ and $-1$ passing through $\bm{x}_\tau$, yield the values of $2 \Sigma_\tau$ and 
$2\tilde{x}_\tau$, respectively. 
} 
\label{fig:stress-and-barriers-gap-plan}
\end{figure}

Note that for $\Sigma_0 > 0$, the cavitation boundary lies above the line $x^- = x^+$, meaning that for all points on the boundary $x^+ \ge x^-$. Thus at the onset of isophragmic aging $x = x^+ - x^- \ge 0$. From \eqref{eqn:gapeqxX} we see that this implies that $x \ge 0$ for all later times $\tau \ge \tau^*$ and hence $\vert x \vert = x$. The solution of \eqref{eqn:gapeqxX} is readily determined, and we obtain for $\tau \ge \tau^*$
\begin{align}
 X_\tau &= \lambda \, \ln \left [ e^{X^*/\lambda} + (\tau - \tau^*) \right ], \nonumber \\
 x_\tau &= \lambda \, \ln \left [ 1 +  \left ( e^{x^*/\lambda} - 1 \right ) \, e^{-C(\tau - \tau^*)} \right ].
 \label{eqn:gapsol_zerozero}
\end{align}

Since the \eqref{eqn:gapsol_zerozero} describes the evolution of gaps under isophragmic aging conditions, we have $\tilde{x}^+_\tau = \tilde{x}^-_\tau \equiv \tilde{x}_\tau$. It then follows that 
\begin{equation}
 \Sigma_\tau = \frac{1}{2} \, x_\tau, \quad \mbox{and} \quad \tilde{x}_\tau = \frac{1}{2} \, X_\tau. 
 \label{eqn:sigma_etc_vs_x_X}
\end{equation}
Thus in the isophragmic aging regime, the variables $x$ and $X$ are proportional to the external stress and minimum dressed gap. 
Conversely, using \eqref{eqn:sigma_etc_vs_x_X}, we can read-off $\Sigma_\tau$ and $\tilde{x}_\tau$ from the location $\bm{x}_\tau$ of the gap on the gap-plane, as illustrated in Fig.~\ref{fig:stress-and-barriers-gap-plan}. Thus the second equation of \eqref{eqn:gapeqxX}, describes the relaxation of the stress $\Sigma_\tau = x/2$. In fact, we can rewrite this equation as 
\begin{equation}
 \frac{ {\rm d} \vert x \vert }{ {\rm d} \tau } = -\lambda C \,  \left ( 1 - e^{-\vert x \vert/\lambda} \right ), 
\end{equation}
thereby making explicit that the magnitude of the stress $\vert \Sigma \vert$ decays to zero monotonically. The term on the RHS is due to the bias of stress change under failed renewals and thereby sets up the negative feedback mechanism giving rise to  the stress relaxation. 

We have thus obtained the analytical solution of the gap equation from a cavity-free initial condition for the case when $(x^-_0, x^+_0) \in \partial \mathcal{C}_A$. From \eqref{eqn:xtau-aniso2} we see that the initial values $X^*$ and $x^*$ as well as the time $\tau^*$ marking the end of the unidirectional aging are not independent but given in terms of the initial location $\bm{x}_0 = (0, x^+_0)$ on $\partial \mathcal{C}_A$ as 
\begin{equation}
 X^* = x^* = x^+_{\tau^*}, \quad e^{X^*/\lambda} = e^{x^*/\lambda}  = e^{x^+_0/\lambda} + \tau^*, 
\end{equation}
so that \eqref{eqn:gapsol_zerozero} simplifies further as
\begin{align}
 X_\tau &= \lambda \, \ln \left [ e^{x^+_0/\lambda} + \tau  \right ], \nonumber \\
 x_\tau &= \lambda \, \ln \left [ 1 +  \left ( e^{x^+_0/\lambda} + \tau^* - 1 \right ) \, e^{-C(\tau - \tau^*)} \right ].
 \label{eqn:gapsol_zerozero_v2}
\end{align}

The solution of the case of cavity-free aging where the initial gap $(x^-_0, x^+_0)$ lies on the isophragmic aging segment $\partial \mathcal{C}_I$ are given by \eqref{eqn:gapsol_zerozero} with $X_0 = x^+_0 + x^-_0$ and $x_0 = x^+_0 - x^-_0$, replacing $X^*$ and $x^*$, respectively. This completes the  analytical solution of the gap equation under cavity-free initial conditions.

\begin{figure}[t!]
\includegraphics[width=\columnwidth]{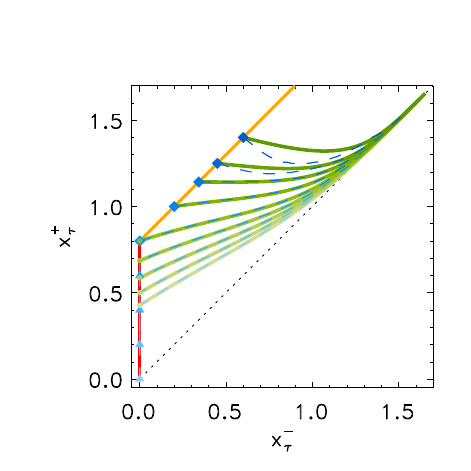}
\caption{{\bf Cavity-free flows on the gap plane -- theoretical results.} Analytical results obtained by solving the gap equation for different initial conditions starting from different out on the cavitation-boundary. The strain step was $\varepsilon_0 = 0.02$, resulting in an initial stress $\Sigma_0 = 0.4$. The predicted flows are in shades of green, with the initial conditions indicated by blue triangles or diamonds, depending on whether the flow starts on the unidirectional or isophragmic segment of the cavitation boundary, indicated in red and orange respectively. The dashed curves in blue are the corresponding numerical results obtained from the stress relaxation algorithm \ref{alg:mean-field} with system size $\vert \Lambda \vert = 256^2$. 
} 
\label{fig:isotropic-aging-analytics-simulations}
\end{figure}

Fig.~\ref{fig:isotropic-aging-analytics-simulations} shows a comparison of the analytical solutions of the gap equation (thick lines in shades of green) with the numerical results obtained from simulations of the Algorithm \ref{alg:mean-field} (dashed thin lines in blue shades). Since the evolution is cavitation-free, all initial gaps lie on the cavitation boundary. They are marked by the blue triangles or diamonds, depending on whether the initial condition lies on its unidirectional or isophragmic segment (shown in red and orange, respectively). For the former, the green circles indicate the locations of the gap $(0, x^*)$ at the transition from unidirectional to isophragmic aging. The dotted back line is the diagonal $x^+ = x^-$, i.e. $x = 0$ corresponding to the asymptotic stress-free limit under isophragmic aging, cf. \eqref{eqn:sigma_etc_vs_x_X}. Note that all solutions approach this asymptotic state.    

For initial conditions on the isophragmic segment, the numerical simulations and analytical solutions start to significantly differ with increasing values of the initial gap $x^-_0$. These differences emerge when the forward gap instead of being non-decreasing, at first decreases. Thus initially, $\bm{x}_\tau \notin \mathcal{S}_{\bm{x}_0}$, and hence the assumption of  cavitation-free aging of the distribution of plastic strengths does not hold anymore. This indicates a break down of our hydrodynamic approximation $\vert \Lambda \vert P \gg 1$. 

Note that the solutions of the gap equations under isophragmic aging also show a qualitatively similar behavior of non-monotonic evolution of gaps. To understand this further, we rewrite the gap equations (with $x_0 = x^+_0 - x^-_0 > 0$) as 
\begin{align}
 \frac{ {\rm d}x^-}{ {\rm d} \tau } &= \frac{\lambda}{2} \, \left [ e^{-X/\lambda} + C  \, \left ( 1 - e^{- x /\lambda} \right ) \right ],  \\
 \frac{ {\rm d}x^+}{ {\rm d} \tau } &= \frac{\lambda}{2} \, \left [ e^{-X/\lambda} - C \,  \left ( 1 - e^{- x /\lambda} \right ) \right ] .
 \label{eqn:gapeqxXv2}
\end{align}
While ${\rm d}x^-/{\rm d}\tau$ is monotonically increasing, ${\rm d}x^+/{\rm d}\tau$ may initially decrease, depending on the location of the gap. Since the initial gap lies on the isophragmic segment of the cavitation line, its initial value is parametrized as
\begin{equation}
X_0 = 2x^-_0 + 2\Sigma_0, \quad \mbox{and} \quad x_0 = 2\Sigma_0, 
\end{equation}
so that the initial rate of change of ${\rm d}x^+/{\rm d}\tau$ becomes 
\begin{equation}
 \left. \frac{ {\rm d}x^+}{ {\rm d} \tau } \right \vert_{\tau = 0} = 
 \frac{\lambda}{2} \, e^{-2\Sigma_0/\lambda} \, \left [e^{-2x^-_0/\lambda} - C \,  \left ( e^{2 \Sigma_0/\lambda} -1   \right ) \right ].
\end{equation}
In order for $x^+_\tau$ to be non-decreasing, it is necessary that  the expression in rectangular brackets is positive, which requires that the second term is smaller than one, i.e.
\begin{equation} 
 \Sigma_0 \le \Sigma^{\rm max}_0 = \frac{\lambda}{2} \, \ln \left ( 2 + \frac{\lambda}{2 \vert \Lambda \vert \Delta \Sigma} \right ),
\end{equation}
and thus
\begin{equation}
 x^-_0  \le  x^-_{\rm max} = - \frac{\lambda}{2} \, \ln \left [ C \, \left ( e^{2\Sigma_0/\lambda} - 1 \right ) \right ].
 \label{eqn:no-cavitation}
\end{equation}
For our choice of $\frac{2 \vert \Lambda \vert \Delta \Sigma}{\lambda} = 0.7$, we obtain $\Sigma^{\rm max}_0 = 0.616$, which is larger then our chosen initial stress $\Sigma_0 = 0.4$ for which $x^-_{\rm max} = 0.342$. When $x^-_0 = x^-_{\rm max}$, the initial growth rate of $x^+$ vanishes, as is confirmed by the corresponding gap evolution shown in Fig.~\ref{fig:isotropic-aging-analytics-simulations}. 

Recall that $\Delta \Sigma$ is the spacing of local elastic branches. Thus by making $\Delta \Sigma$ sufficiently small, $C$ can be made arbitrarily small as well. Hence $x^-_{\rm max}$ can become arbitrarily large, and the regime of cavitation-free isophragmic aging can be extended to larger gap values. We will not pursue this point further.  

Lastly, let us note that the condition \eqref{eqn:no-cavitation} for the suppression of cavitation is equivalent to the condition \eqref{eqn:u_kcondition} for maintaining the isophragmic aging during stress relaxation, discussed in Section \ref{subsec:microscopic}.  This is most easily seen by noting that the expression in rectangular brackets of \eqref{eqn:gapeqxXv2} describing the evolution of $x^+$ is proportional to \eqref{eqn:delta_plus_ave} and noting that for the case of exponentially distributed plastic strengths and with $x = 2\Sigma > 0$ 
\begin{equation}
\overline{u} = -\chi = e^{X/\lambda} \, \left (1 - e^{-x_/\lambda} \right ). 
\end{equation}
In fact, we see from the solution \eqref{eqn:gapsol_zerozero_v2} of the gap equation that under isophragmic aging, the failed  renewal bias $\chi_\tau$ approaches zero exponentially fast.  

\subsubsection{Stress relaxation in the presence of cavities}
\label{subsub:stressrelax}

\begin{figure}[t!]
\includegraphics[width=\columnwidth]{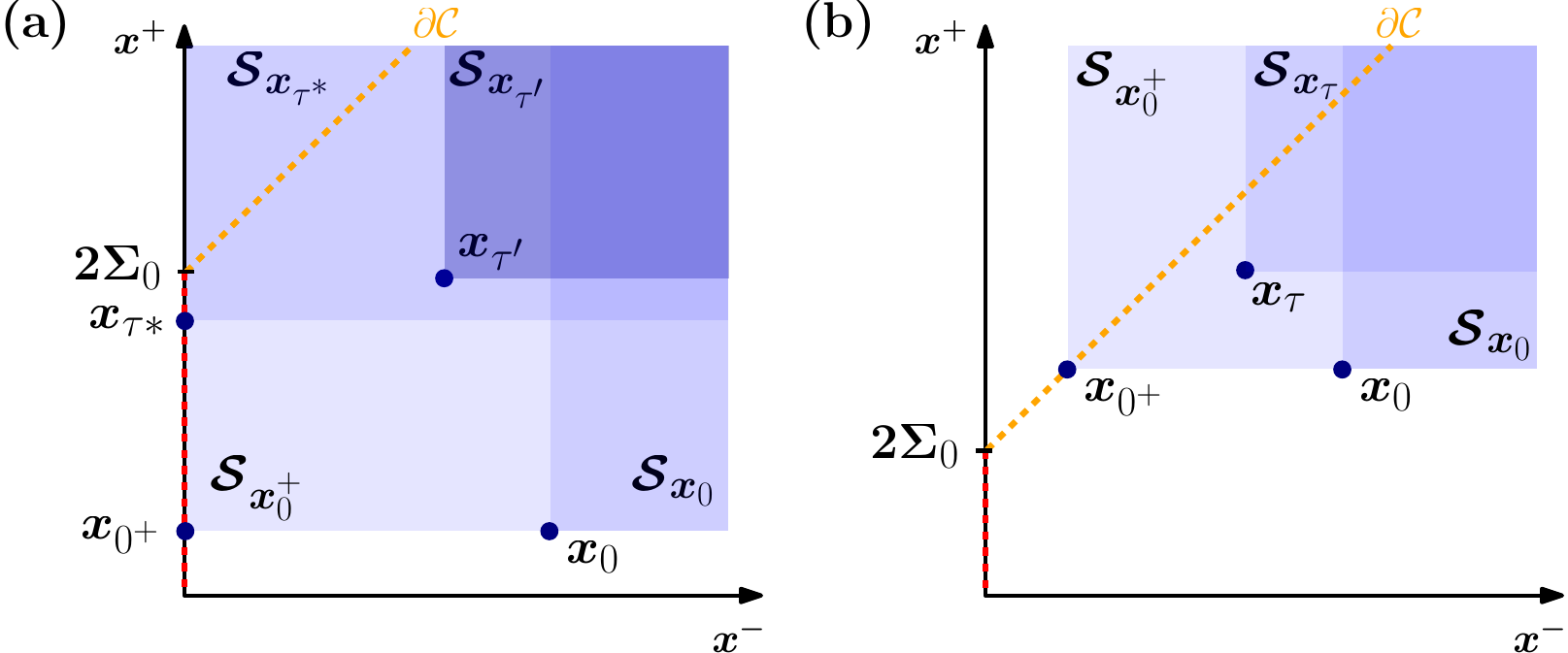}
\caption{{\bf Stress-relaxation with cavitation -- the formation of cavities.} Initial conditions that do not lie on the cavitation boundary (segments in red and orange) start out with the formation of a cavity that is defined by the value of the initial stress $\Sigma_0$. The figure shows a set of initial conditions that lie below the cavitation boundary. For initial gaps lying below the cavitation and for large system sizes, the subsequent gap flow undergoes a rapid motion at near constant forward gap until the cavitation boundary is reached. In (a) this is shown for the case where the initial gap $\bm{x}_0$ is such that a gap $\bm{x}_{0^+}$ lying on the unidirectional aging segment of the cavitation boundary (shown in red), is reached. 
 (b) The case where the initial gap $\bm{x}_0$ is such right after the formation of the cavity the gap $\bm{x}_{0^+}$ lies on the isophragmic segment of the cavitation boundary (shown in orange). In both cases, the subsequent stress relaxation happens under isophragmic aging conditions, so that for $\tau > 0$ we have 
$\mathcal{S}_{\bm{x}_\tau} \subset \mathcal{S}_{\bm{x}_{0^+}}$.
} 
\label{fig:cavitation-aging-analytics}
\end{figure}

We consider next the case where the initial gap is not located  on the cavity boundary and stress relaxation thus involves the creation of a cavity. We consider first initial conditions $\bm{x}_0 = (x^-_0, x^+_0) \in \mathcal{C}^-_A$, shown schematically in Fig.~\ref{fig:cavitation-aging-analytics}(a). The stress relaxation starts with the formation of a cavity at $\tau = 0^+$. Since $\tilde{x}^+_{0^+} < \tilde{x}^-_{0^+}$, this is followed by unidirectional aging which crosses over into isophragmic aging at some time $\tau^*$ and forward gap $x^+_{\tau^*}$ -- as in the cavitation-free case. Note that while $\bm{x}_{0^+} \notin \mathcal{S}_{\bm{x}_0}$, for subsequent isophragmic aging, the forward and reverse gaps are non-decreasing: for $\tau > 0$, we have  $\bm{x}_{\tau} \in 
\mathcal{S}_{\bm{x}_{0^+}}$, and hence the conditions of aging with cavitation are those which we analyzed in subsection \ref{subsub:aging-cavity}, cf. Fig.~\ref{fig:aging-cavitation}(b). 

The initial distribution of plastic strengths prior to the creation of a cavity is again given by
\begin{equation}
 f_{0}(y^-,y^+) = r_{\bm{x}_0}(y^-,y^+) = r_{x^-_0}(y^-) \, r_{x^+_0}(y^+).
\end{equation}
From 
\eqref{eqn:aging3} and \eqref{eqn:marginals-cavitation}, we find that for $\tau > 0$, the distribution of plastic strengths is given by 
\begin{equation}
 \mathcal{A}_{\bm{x}_\tau, \bm{x}_0} \, r_{\bm{x}_0}(y^-,y^+) = f^-_{\bm{x}_\tau}(y^-) \, f^+_{\bm{x}_\tau}(y^+),  
\end{equation}
where 
\begin{align}
 f^-_{\bm{x}_\tau}(y^-) &= \frac{R(x^+_\tau)}{R(x^+_0)} \, r_{x^-_0}(y^-) + \left ( 1 - \frac{R(x^+_\tau)}{R(x^+_0)} \right ) \, r_{x^-_\tau}(y^-), \nonumber \\
 f^+_{\bm{x}_\tau}(y^+) &= r_{x^+_\tau}(y^+),
 \label{eqn:marginals-cavitation-expl}
\end{align}
and the domains of support of the conditional distributions are as allowed by their conditioning. 

For times $0 < \tau < \tau^*$, the gap moves along the unidirectional aging segment, $x^-_\tau = 0$, so that  $\bm{x}_\tau = (0, x^+_\tau)$. The distribution of plastic strengths in this regime \eqref{eqn:marginals-cavitation-expl} 
therefore becomes
\begin{align}
 f^-_{\bm{x}_\tau}(y^-) &= \frac{R(x^+_\tau)}{R(x^+_0)} \, r_{x^-_0}(y^-) + \left ( 1 - \frac{R(x^+_\tau)}{R(x^+_0)} \right ) \, r_{0}(y^-), \nonumber \\
 f^+_{\bm{x}_\tau}(y^+) &= r_{x^+_\tau}(y^+),
 \label{eqn:marginals-cavitation-expl-aniso}
\end{align}
We see that during the unidirectional regime, the forward distribution of plastic strengths ages, while that of the reverse plastic strengths changes, as more and more of the initial values of plastic strengths undergo {\em rejuvenation}, i.e. their values are replaced by plastic strengths drawn from the renewal distribution $r_0$. The fraction of rejuvenated sites is given by $1 - R(x^+_\tau)/R(x^+_0)$.  

Let $(0,x^+_\tau)$ be the position of the gap at time $\tau < \tau^*$. For exponentially distributed plastic strengths, the average number $\nu^+$ of sites that have undergone local yield events up to time $\tau$ is  given  by, cf. \eqref{eqn:nuplus},
\begin{equation}
 \nu^+ =  \vert \Lambda \vert \, r_{\bm{x}_0}(\mathcal{S}_{\bm{x}_0} \setminus \mathcal{S}_{\bm{x}_\tau}) =  \vert \Lambda \vert  \, \left ( 1  
 - e^{-( x^+_\tau - x^+_0)/\lambda} \right ). 
\end{equation}
In fact, the evolution of the gap $\bm{x}_\tau$  is identical to the unidirectional aging of the cavity-free case, which we considered in the previous section. The only difference is the distribution of reverse plastic strengths due to the formation of a cavity.  Thus $x^+_\tau$ evolves according to \eqref{eqn:xtau-aniso2}, while $x^-_\tau$ remains zero throughout this regime. The cross-over time $\tau^*$ into isophragmic aging and the value of the forward gap $x^* = x^+_{\tau^*}$ still follow from the solution of \eqref{eqn:lambert} via \eqref{eqn:udef2}. This means that all initial conditions in $\mathcal{C}^-_A$ with common $x^+_0 \in [0, 2\Sigma_0)$ but different $ x^-_0 \ge 0$ evolve along the same curve in the gap plane up to the onset of isophragmic aging at $\tau^*$ and gap $(0,x^*)$. 

For $\tau > \tau^*$ we enter the isophragmic aging regime, where the evolution of the gap is governed by the gap equation \eqref{eqn:gapeq}. The presence of cavities means that the gap densities $f$ and $\phi$ entering the equation are now dependent on the gap location, cf. \eqref{eqn:gap-densities-cminus-general}. We have not been able to obtain a closed-form analytical expression for this case, and instead integrated numerically the ODEs of the gap equation in this regime. 

\begin{figure}[t!]
\includegraphics[width=\columnwidth]{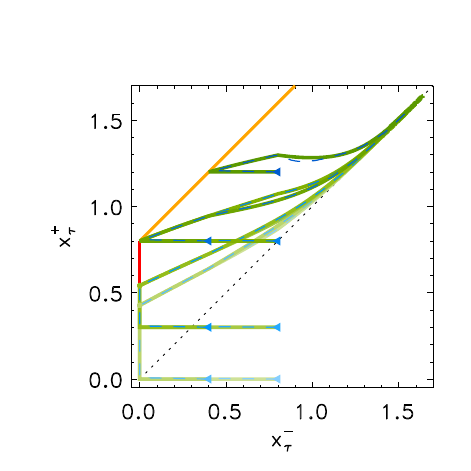}
\caption{{\bf Stress-relaxation with cavitation -- theoretical results.} Initial conditions that do not lie on the cavitation boundary (segments in red and orange) start out with the formation of a cavity. The figure shows a set of initial conditions below the cavitation boundary. In the limit of large system sizes, the subsequent gap flow undergoes a rapid motion at near constant forward gap until the cavitation boundary is reached. The subsequent stress relaxation happens under isophragmic aging conditions. Flows in shades of green were obtained by numerically integrating the gap equations. They differ by the values of the initial gap, whose positions have been marked by triangles in shades of blue. The flows of the same blue-shade are numerical results obtained from the stress-relaxation algorithm \ref{alg:mean-field}. Parameters are as in Fig.~\ref{fig:isotropic-aging-analytics-simulations}.} 
\label{fig:cavitation-aging-analytics-below}
\end{figure}

The observations made above are  confirmed by our numerical results shown in 
Fig.~\ref{fig:cavitation-aging-analytics-below}, which present a comparison of solutions of the gap equations with the evolution of forward and reverse gaps obtained from simulating the stress-relaxation algorithm \ref{alg:stress-relax-mf}. Again, the green curves show solutions of the gap equation, while the dashed blue lines show the results of the stress-relaxation algorithm. For $\tau > \tau^*$, the theoretical results have been obtained by numerically integrating the ODEs of the gap equation \eqref{eqn:gapeq}.

Recall that for initial conditions $x^+_0 \ge 2\Sigma_0$, an unidirectional aging regime is absent, and the evolution of the gap is directly given by the gap equation for time $\tau > 0^+$, i.e. after the projection onto the cavitation boundary. The numerical results also show that the projection assumption, i.e. that the motion towards the cavitation boundary is nearly   instantaneous for sufficiently large system sizes $\vert \Lambda \vert$, holds rather well, as the forward gap obtained from the stress relaxation algorithm rises only barely during this phase.  

Note that the presence of a cavity alters the density of the distribution of forward and reverse plastic strengths at the gap location. For the case where the initial condition is below the cavitation boundary, i.e. in region $\mathcal{C}^-$ of Fig.~\ref{fig:ic-gap-plane}, these densities depend on the location of the gap and are given by \eqref{eqn:gap-densities-cminus}. These densities enter the gap equation through the combinations $f$ and $\phi$, \eqref{eqn:fphidef} and thus become
\begin{equation}
 f_{\bm x} = \left \{ \begin{array}{ll} 
                        -\frac{1}{2\lambda} \,  e^{-(x^+ - x^+_0)/\lambda}, & x^- < x^-_0, \\
                        0, & x^- \ge x^-_0,
                       \end{array} 
                       \right. \label{eqn:gap-density-f-cminus}
\end{equation}
and 
\begin{equation}
\phi_{\bm x} = \left \{ \begin{array}{ll} 
                        \frac{1}{\lambda} \, \left ( 1 - \frac{1}{2} \, e^{-(x^+ - x^+_0)/\lambda} \right ), & x^- < x^-_0, \\  
                        \frac{1}{\lambda}, & x^- \ge x^-_0.
                         \end{array}
                         \right. \label{eqn:gap-density-phi-cminus}
\end{equation}

We see that when $x^- \ge x^-_0$, the cavity is cleared and the edge densities $f$ and $\phi$ take on the location-independent values of the isophragmic aging case. Thus once all cavities are cleared, the subsequent gap evolution is given by the analytical solution \eqref{eqn:gapsol_zerozero}.

Next, consider a pair of initial conditions $(x^-_a, x^+_0)$ and $(x^-_b, x^+_0)$ with common initial forward gap $x^+_0$ but different reverse gaps, and suppose that $x^-_a < x^-_b$. These two initial conditions will reach the same point on the cavitation boundary.  For subsequent times $\tau$ and as long as $x^-_\tau < x^-_a$, neither of the cavities of the two evolutions will have cleared yet. From \eqref{eqn:gap-density-f-cminus} and \eqref{eqn:gap-density-phi-cminus} we see that up to the clearance of the cavity associated with $a$, the solutions of the gap equations are identical and hence $\bm{x}^{(a)}_\tau = \bm{x}^{(b)}_\tau$ until the cavity is cleared. Suppose that this happens at time $\tau_a$. Then for time $\tau \ge \tau_a$, the evolution of $\bm{x}^{(a)}$ will be cavitation-free, and the two gap flows will separate. This is clearly seen in Fig.~\ref{fig:cavitation-aging-analytics-below} for the pair of initial conditions with $x^+_0 = 0.8$.

Lastly, we consider the flow of initial conditions lying above the cavitation boundary in region $\mathcal{C}^+$, cf. Fig.\ref{fig:ic-gap-plane}. These flows do not undergo an unidirectional aging stage but for $\tau > 0^+$ age isophragmically and in the presence of a cavity in the forward plastic strengths.   
 
\begin{figure}[t!]
\includegraphics[width=\columnwidth]{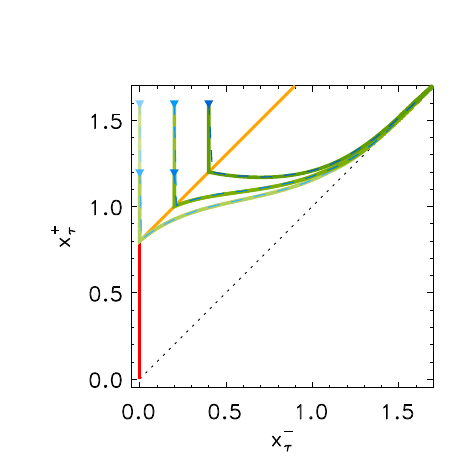}
\caption{{\bf Stress-relaxation with cavitation -- theoretical results.} Shown are gap flows that start above the cavitation boundary. Refer to Fig.\ref{fig:cavitation-aging-analytics-below} for details.  } 
\label{fig:cavitation-aging-analytics-above}
\end{figure}

Fig.~\ref{fig:cavitation-aging-analytics-above} shows a comparison between numerical solutions of the gap equation and the simulation results obtained from the stress relaxation algorithm for this case. Since the cavity is now in the distribution of forward plastic strengths, their gap densities $f^\pm_{\bm x}$ at $\bm{x}$ are given by \eqref{eqn:gap-densities-cplus}. For future reference, we explicitly state the corresponding combined densities $f$ and $\phi$ that enter the gap equation, cf. \eqref{eqn:fphidef}:
\begin{equation}
 f_{\bm x} = \left \{ \begin{array}{ll} 
                        \frac{1}{2\lambda} \,  e^{-(x^- - x^-_0)/\lambda}, & x^+ < x^+_0, \\
                        0, & x^+ \ge x^+_0,
                       \end{array} 
                       \right. \label{eqn:gap-density-f-cplus}
\end{equation}
and 
\begin{equation}
\phi_{\bm x} = \left \{ \begin{array}{ll} 
                        \frac{1}{\lambda} \, \left ( 1 - \frac{1}{2} \, e^{-(x^- - x^-_0)/\lambda} \right ), & x^+ < x^+_0, \\  
                        \frac{1}{\lambda}, & x^+ \ge x^+_0.
                         \end{array}
                         \right. \label{eqn:gap-density-phi-cplus}
\end{equation}

\subsection{The structure of the gap equations and directed aging} 
\label{subsec:structure-gap-equation-directed-aging}

In the previous two subsections we worked out qualitatively and quantitatively the key features of the flows of gaps 
$(x^-_\tau, x^+_\tau)$, as prescribed by the gap equation \eqref{eqn:gapeq}. As we have seen, the complexity of the flow of gaps and the emergent memory effects is due to the fact that the gap equation is ``guided'' by the aging process of the distributions of forward and reverse plastic strengths, which co-evolve with the location of the gap. 

Under mechanical deformations, the plastic strengths in the direction of loading are lowered, while those opposite are raised. This alters the process of renewals of thresholds of the sites undergoing local yield events, because under such events both the forward and reverse plastic strengths are renewed irrespective of  which one triggered the renewal. By shifting these plastic strengths in opposite directions, the external load introduces a direction-dependent condition on the termination of a thermal avalanche. At the end of a thermal avalanche, the thresholds in the direction of loading are typically higher than those opposite to the loading, with the difference being proportional to the magnitude of the external stress. This directional dependence allows thresholds in the direction opposite to the loading to rejuvenate, while it causes those along the direction of loading to age. 

Such effects become more pronounced when the external stress is suddenly changed, e.g. by altering the loading condition via a reduction of external strain or stress. Such changes give rise to cavitation, where stress thresholds in the direction opposite to the resulting stress change are allowed to rejuvenate, while those along it are subject to more stringent avalanche termination conditions and therefore age. In this way the loading conditions actively alter the mechanical properties of the material by guiding its aging process, which in turn results in the modification of the materials microstructure. In the EPMs this microstructure is captured by the distribution of plastic strengths. The picture emerging from these observations is very much in line with the notion of directed aging introduced by Pashine et al. \cite{pashine2019directed}. The simple stress-relaxation algorithm \ref{alg:mean-field} can be regarded as a minimal mechanism of directed aging.

\begin{figure*}[t!]
\includegraphics[width=0.9\textwidth]{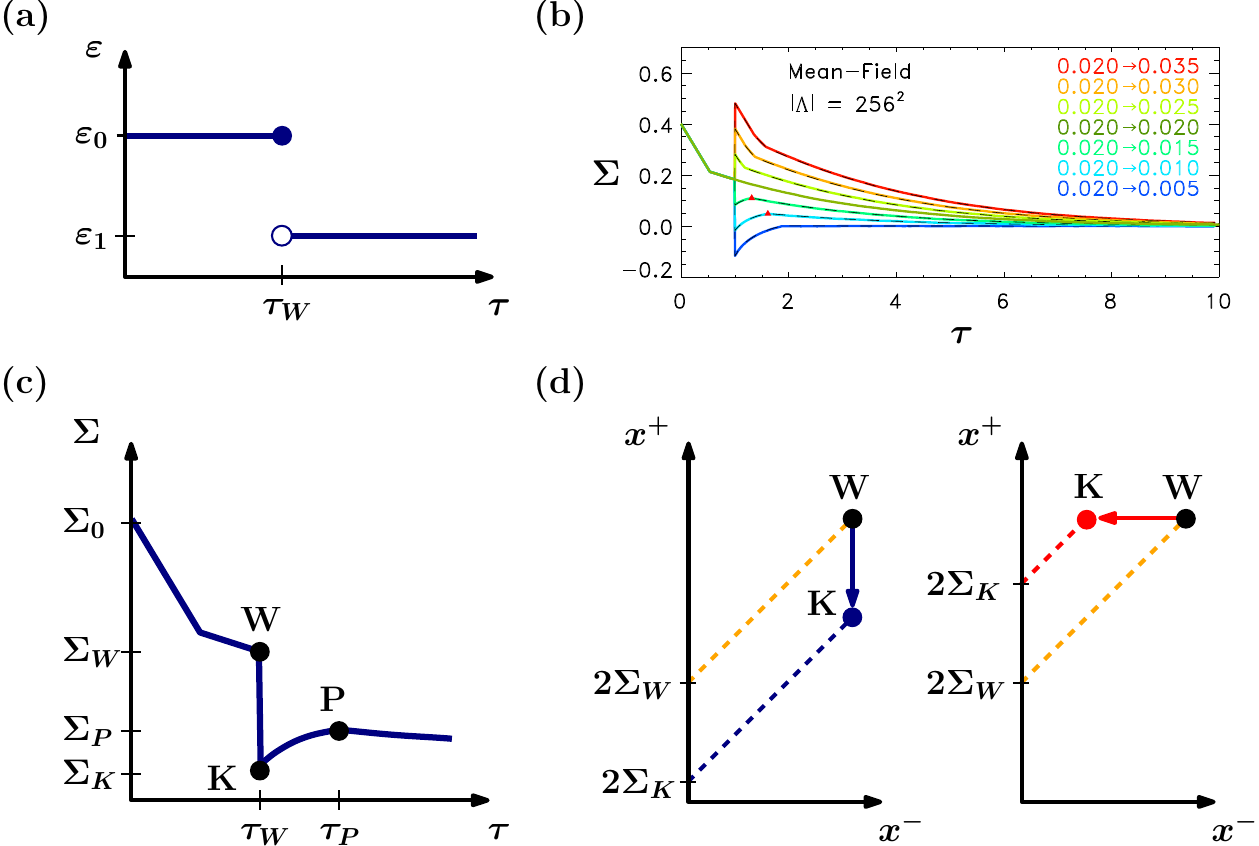}
\caption{{\bf The Kovacs protocol and cavitation.} (a) Implementation of the two-step Kovacs protocol in the elastoplastic model. The system is subject to an initial strain $\varepsilon_1$ for a duration of $\tau_W$, after which the strain is changed to $\varepsilon_1$. (b) Numerical results obtained from simulating the mean-field version of the model, using algorithm \ref{alg:mean-field} with a fixed waiting time of $\tau_W = 1$. A local stress peak (denoted by a red triangle marker) appears for a range of strain values $\varepsilon_1 < \varepsilon_0$. (c) Notation for the case when the stress response for $\tau > \tau_W$ gives rise to a stress peak. The application of the strain at $\tau = 0$ gives rise to an initial stress of $\Sigma_0$, which decays to $\Sigma_W$ at $\tau_W$. The subsequent rapid reduction in strain results in a stress $\Sigma_K$, after which the stress rises to a peak value of $\Sigma_P$ at time $\tau_P$, before it relaxes to zero. Points, $W$, $K$ and $P$ label the different 
way-points of the Kovacs protocol.  (d) The strain change at $W$ gives rise to the formation of a cavity, which can be represented on the gap plane as shown. Depending on whether the external stress is decreased (left panel) or increased, the gap moves towards the left or downwards as indicated. For large system sizes, the transition to isophragmic aging occurs right after the formation of the cavity and the gaps are therefore located on the isophragmic aging line associated with $\Sigma_K$.} 
\label{fig:kovacs_stress_exp_twait}
\end{figure*}

\section{The strain-driven Kovacs effect}
\label{sec:Kovacs}

In the previous sections we have introduced the key features necessary to characterize the stress-relaxation in an elastoplastic model (EPM) when subjected to a step-like change in external strain. We have shown that these features are present already in a mean-field version of the model and performed its detailed analysis. In this section we apply the results of our analysis to the strain-driven Kovacs effect. We start out by presenting numerical results and discussing their features building on the insights gained from the theoretical analysis so far. Using these, we show how properties of the Kovacs stress-peak, its time of occurrence and magnitude, are linked to the microscopic properties of the EPM, and we provide simple estimates based on these.  We then turn to a more detailed analysis of the Kovacs effect and discuss the conditions under which a stress peak occurs. Throughout this paper, we have tracked the evolution of stress and plastic strengths in terms of the material time $\tau$, which essentially counts the number of local yield events.  We conclude with a brief discussion of the connection between material time and actual time.   

Fig.~\ref{fig:kovacs_stress_exp_twait}(a) illustrates the loading protocol for the strain-driven Kovacs effect. After a rapid increase of strain from zero to  $\varepsilon_0$ at $\tau = 0$, the strain $\varepsilon_0$ is kept constant for a duration of $\tau_W$, the waiting time. Next, the strain is changed to a value $\varepsilon_1$ larger or smaller than $\varepsilon_0$. 

In the mean-field stress relaxation algorithm \ref{alg:mean-field}, the two-step Kovacs protocol is implemented by changing the stress $\Sigma_W$ at time $\tau_W$ by an amount $2 \mu (\varepsilon_1 - \varepsilon_0)$ and then continuing the relaxation.   Fig.~\ref{fig:kovacs_stress_exp_twait}(b) shows the evolution of the external stress as obtained from simulations of the algorithm. The results are for a single realization of system size $\vert \Lambda \vert = 256^2$, $\Delta \Sigma = 0.35/\vert \Lambda \vert $  and with both the initial and renewed values of plastic strengths being drawn from an exponential distribution with mean $\lambda = 1$. The initial strain was chosen to be $\varepsilon_0 = 0.020$ with a waiting time of $\tau_W = 1$, corresponding to a little more than a total of $n = \vert \Lambda \vert$ local yield events, since we observe the system from avalanche to avalanche. The various values of $\varepsilon_1$ are indicated in the legend. 

We see that under strain reductions to $\varepsilon_1 = 0.015$ and $0.010$, the stress exhibits a local peak before decaying to zero. Fig.~\ref{fig:kovacs_stress_exp_twait}(c) illustrates the various quantities characterizing the non-monotonic response of the stress. With the initial stress being $\Sigma_0$, its value at time $\tau_W$ is denoted by $\Sigma_W$. The change of external strain at $\tau_W$ causes the stress to change to  $\Sigma_K = \Sigma_W + 2 \mu (\varepsilon_1 - \varepsilon_0)$. If the subsequent response exhibits a local stress-peak $P$, then $\tau_P$ will be the time at which it is attained, while the peak stress will be $\Sigma_P$.  

In the following, we assume that the waiting time $\tau_W$ is sufficiently large so that the isophragmic aging regime has already been  reached. The subsequent  change of stress then creates a cavity. For large system sizes the dense population of the cavity occurs at a fast time scale. Thus isophragmic aging conditions are attained rather quickly. The cavity formation due to the stress change at $W$ is illustrated in Fig.~\ref{fig:kovacs_stress_exp_twait}(d) for the cases of a subsequent stress decrease (left panel) and increase (right panel). The gap at the end of the waiting phase is located at $\bm{x}_W = (x^-_W, x^+_W)$ and lies on the isophragmic aging line of stress $\Sigma_W$ (dashed orange line). The decrease in stress to  $\Sigma_K$ causes a downward translation of the isophragmic aging line. Since isophragmic aging conditions are recovered on a fast time scale, the gap rapidly moves to this new aging line, thereby forming a cavity in the forward plastic strengths. Likewise, a stress increase at $W$ to $\Sigma_K$, leads to an upward shift of the isophragmic aging line. As a result, the gap moves horizontally onto the new aging line, giving thereby rise to a cavity in the reverse plastic strengths. In either case, the stress relaxation under isophragmic aging resumes afterwards.

\begin{figure}[h]
\includegraphics[width=\columnwidth]{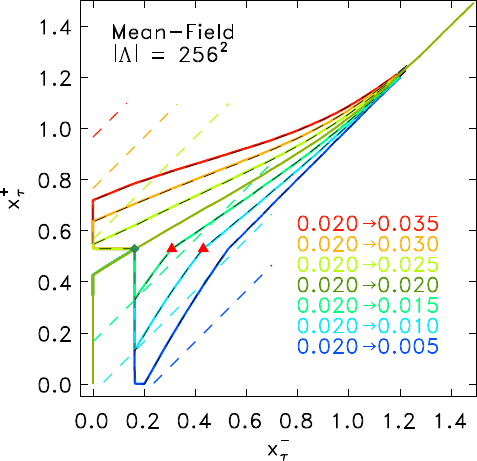}
\caption{{\bf Gap flow under the Kovacs protocol.} Gap flows of the stress relaxations shown in Fig.~\ref{fig:kovacs_stress_exp_twait}(b). The green curve starting at the origin shows the flow of the gap in the first phase of the Kovacs protocol, terminating at the point $W$ marked by a green diamond. Subsequent flows for different choices of $\varepsilon_1$ are coded in different colors, as indicated in the legend. Red triangles indicate the gap location at the Kovacs stress peak $P$. Note that these gap location appear to be rather close to those at which the cavity clears. The colored solid lines are the results obtained from simulating the stress relaxation algorithm \ref{alg:stress-relax-mf}, while the dashed black lines were obtained from a numerical integration of the gap ODEs.} 
\label{fig:kovacs_flow_exp_twait}
\end{figure}

Fig.~\ref{fig:kovacs_flow_exp_twait} shows the flows of the stress relaxations of Fig.~\ref{fig:kovacs_stress_exp_twait}(b) on the gap plane. The case of pure stress relaxation is given by the green central curve. The gap starts out at the origin and undergoes unidirectional aging, moving along the $x^+$ axis. The position of the gap at $\tau_W$ has been marked with a green diamond. It corresponds to an external stress of $\Sigma_W = 0.182$.  The color coding of the subsequent gap flows matches those of Fig.~\ref{fig:kovacs_stress_exp_twait}(b). We have also plotted the isophragmic aging lines associated with the stresses $\Sigma_K$ (dashed lines of matching color). For the strain reduction to $\varepsilon_1 = 0.150$ and $0.100$,  the gap lands on the corresponding isophragmic aging lines. However, as can also be seen from Fig.~\ref{fig:kovacs_stress_exp_twait}(b), for $\varepsilon_1 = 0.050$ the resulting stress $\Sigma_K = \Sigma_W + 2\mu (\varepsilon_1 - \varepsilon_0) = -0.118$ becomes negative, and the gap reaches its smallest possible value $x^+ = 0$, landing  on the $x^-$-axis. The subsequent stress relaxation therefore proceeds first by unidirectional aging before crossing over into isophragmic aging. Note that all   
the flows shown under stress increases start out with a phase of unidirectional aging.  

As already mentioned above, the formation of the cavity due to a change of loading condition alters the relative population of the sites with least stable forward and reverse plastic strengths. In the case of a stress reduction, a cavity in the forward plastic strengths is created, meaning that the relative population of small forward plastic strengths is initially far less than that of reverse plastic strengths. Therefore, the subsequent stress relaxation will be driven by local yield events associated with the reverse plastic strengths so that the stress initially increases. Nevertheless, stress relaxation occurs under conditions of isophragmic aging. This means that both the forward and reverse plastic strengths undergo local yield events, but these event occur in such a way that the minimum (dressed) gaps in the forward and reverse direction remain equal while increasing. As the relaxation continues, the cavity shrinks, since its lower endpoint $x^+_\tau$ increases as the result of forward plastic events. The red triangles in Fig.~\ref{fig:kovacs_flow_exp_twait} indicate the position of the gap at $P$, i.e. when the local stress peak is reached. Note that this happens around the time $\tau_c$ when the cavity is cleared, i.e. when $x^+_\tau = x^+_W$ again.

\begin{figure*}[t!]
\includegraphics[width=\textwidth]{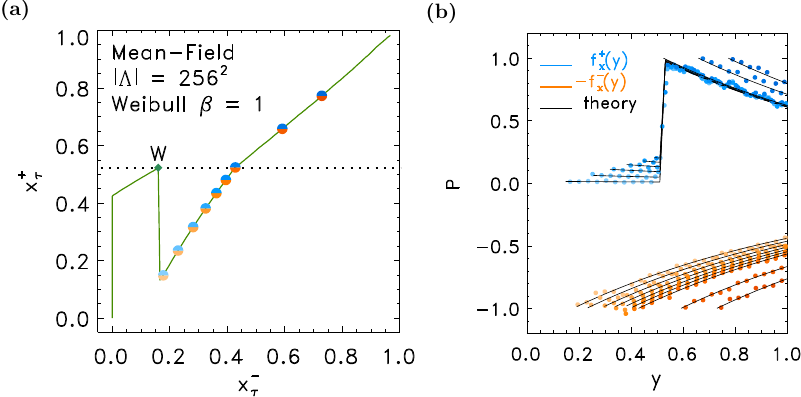}
\caption{{\bf Evolution of the distribution of forward and reverse plastic strengths.} (a) The gap flow shown in \ref{fig:kovacs_flow_exp_twait}(a) for the choice $\varepsilon_1 = 0.010$. The circles in increasing shades of blue and red indicate gap locations at which distributions of plastic strengths were sampled from simulation data obtained from the stress relaxation algorithm. (b) Distribution of forward (blue) and reverse plastic strengths (red) sampled from simulations at the point in (a). The color coding of data points in (a) and (b) matches. The distribution of reverse plastic strengths have been reflected around the axis $P = 0$ for clarity. The distribution of forward plastic strengths develops a cavitation that gets populated and whose width shrinks until it vanishes and the cavity is cleared. Solid black lines are the theoretical predictions of the distribution, using only the gap locations at $W$ and $\bm{x}_\tau$ as inputs.  
} 
\label{fig:kovacs_two_step}
\end{figure*}

Fig.~\ref{fig:kovacs_two_step} shows the setting and clearing of the cavity in terms of the evolution of the distributions of forward and plastic strengths. In Fig.~\ref{fig:kovacs_two_step}(a) we have replotted the flow in the gap plane for the data of the strain change to $\varepsilon_1 = 0.010$. The end of the waiting period is indicated by $W$ with the green diamond marking the gap value $\bm{x}_W$ at this point. The circles indicate the gap locations at which the distributions were sampled. These  distributions are shown in Fig.~\ref{fig:kovacs_two_step}(b), where the distributions in blue shades are those of the forward plastic strengths $y^+$, while those in shades of red correspond to the distributions of reverse ones. The latter have been reflected around the axis $P = 0$ for clarity. The shades and colors of the distribution match those of the gap locations  indicated in panel (a). The distribution of forward plastic strengths shows the opening and clearance of the cavity.  Right after $\tau_W$ the population of plastic strengths in the cavity increases and its width narrows with its right boundary remaining fixed at $y^+ = x^+_W$. The cavity eventually clears, as indicated by the dotted horizontal line in panel (a). The solid lines in panel (b) are the theoretical predictions which were obtained from \eqref{eqn:distributions-cplus-general}, using the gap locations determined from the numerical data as input.   

The picture emerging from these observations is as follows: the strain-driven Kovacs effect amounts to a protocol of applying strains that are piece-wise constant. In each such interval of constant strain, the evolution of the distribution of plastic strengths and stress follows the theoretical description given in the previous sections, namely the evolution of the gap and the plastic strength distribution. These quantities in turn govern the stress relaxation. Whenever the strain is changed,  a cavity is formed. In terms of our theoretical description, the formation of the cavity causes a remapping into a new initial condition for the subsequent stress relaxation. For large system sizes, this amounts to a projection onto the cavitation boundary associated with the new stress values. 

The stress response, following the creation of cavities contains information about the microstructure, such as the density of plastic strengths near the gap. These findings are consistent with earlier observations \cite{sekimoto2009internal, lahini2017kovacs, murphy2020kovacs-granular} emphasizing how deformation history shapes microstructure and thereby alters the distribution of  relaxation times of individual instabilities. Our mean-field elastoplastic model provides a simple plasticity-based microscopic mechanism for this type of structure modification and its history dependence.

\subsection{Analysis of the strain-driven Kovacs effect}
\label{subseq:analysis-kovacs}

We now turn to an application of the gap equations to analyse the behavior of the stress under strain-driven changes of loading conditions. The black dashed lines in Figs.~\ref{fig:kovacs_stress_exp_twait}(b) and \ref{fig:kovacs_flow_exp_twait} were obtained by numerically integrating the gap ODEs and match the results from the stress-relaxation algorithm \ref{alg:mean-field} very well. Using the gap equations, we will focus on the case of stress-reduction and estimate the location of the stress peak $P$, and its dependence on the driving parameters, $\varepsilon_0$, $\varepsilon_1$ or $\tau_W$. 

While we have not been able to obtain explicit solutions of the gap equation in the case of cavitation, most of the results of interest can be obtained under the {\em cavitation approximation} and then linearizing the gap equation. The former is the assumption that the stress peak coincides with the clearance of the cavity. This is certainly true for the two gap flows shown in Fig.~\ref{fig:kovacs_flow_exp_twait}, but as we will see in the next section, it is only one of two mechanisms by which a stress peak is attained. The linearization approximation is equivalent to assuming that the changes in loading conditions by reduction of stress at $W$ are such that up to the subsequent clearing of the cavity, the population of sites within the cavity remains low, so that most yield events are triggered by the reverse plastic strengths \footnote{An analogous argument can be made for stress increases in which case the assumption will be that up to the clearance of the cavity, local yield events are predominantly triggered by forward plastic events.}. We are thus assuming that $\delta \nu^- \gg \delta \nu^+$
for $\tau > \tau_W$ so that the gap densities $f^\pm_{\bm{x}}$ at $K$ and later times satisfy, cf. \eqref{eqn:delta-nu-pm},
\begin{equation}
f^-_{\bm{x}} \delta x^- \gg  f^+_{\bm{x}} \delta x^+. 
\label{eqn:cavitation-approx}
\end{equation}
Note that the gap densities at $W$ are also the gap densities at $K$, as the formation of the cavity involves sites whose number is initially negligible compared to the system size. As the stress relaxation evolves towards clearing the cavity, the change in stress is predominantly due to the yield events triggered by reverse plastic strengths. In \eqref{eqn:deltaSigma-hydro}, we therefore neglect the contributions from $\delta \nu^+$ to obtain
\begin{equation}
 \delta \Sigma = f^-_W \delta x^- \left [ 1 + \,  \left ( \frac{1}{P_K} - 1 \right ) \, ( 1 - 2 \eta_K)  
  \right ]  \, \vert \Lambda \vert \Delta \Sigma . 
   \label{eqn:deltaSigma-hydro_KP}
\end{equation}

Eq.~\eqref{eqn:deltaSigma-hydro_KP} provides the change of stress relative to $\Sigma_K$ for gap locations in the vicinity of $K$. Assuming that the clearance of the cavity happens within this vicinity and noting that this happens under isophragmic aging conditions, so that $\delta x^+ - \delta x^- = 2 \delta \Sigma$, it follows from \eqref{eqn:deltaSigma-hydro_KP} that $\delta x^\pm$ are constrained by 
\begin{equation}
 \delta x^+ = \left \{ 1 + 2f^-_W \, \left [ 1 + \,  \left ( \frac{1}{P_K} - 1 \right ) \, ( 1 - 2 \eta_K)  
  \right ]  \, \vert \Lambda \vert \Delta \Sigma  \right \} \, \delta x^-
  \label{eqn:deltaxpm-KP}
\end{equation}
The almost linear flow of gaps past $K$ shown in Fig.~\ref{fig:kovacs_flow_exp_twait} indicates that the linear approximation is good. At the clearing of the cavity, 
\begin{equation}
 \delta x^+_C = x^+_W - x^+_K = 2 \, ( \Sigma_W - \Sigma_K ).
 \label{eqn:deltaxc-in-stress}
\end{equation}
Thus $\delta x^+_C$ is experimentally accessible, as it corresponds to the stress change of the applied Kovacs protocol.  
Using \eqref{eqn:deltaxpm-KP}, $\delta x^-_C$ is determined as well, and the point at which the cavity is cleared in the gap plane has been obtained. 

Assuming now that the Kovacs peak occurs when the cavity is cleared, we can determine the stress $\Sigma_P$ at the peak from the isophragmic aging condition as 
\begin{equation}
 2 \delta \Sigma_P = 2 \, (\Sigma_P - \Sigma_K) = \delta x^+_C - \delta x^-_C. 
\end{equation}
Defining next
\begin{equation}
 \chi = \left (\frac{1}{P} - 1 \right ) ( 1 - 2 \eta),
 \label{eqn:chidef}
\end{equation}
whose value depends on the gap location $\bm{x}$, we rewrite \eqref{eqn:deltaxpm-KP} as 
\begin{equation}
 \frac{\delta x^+_C}{\delta x^-_C} =  1 + 2f^-_W \, \left ( 1 + \chi_K    
  \right )  \, \vert \Lambda \vert \Delta \Sigma,
  \label{eqn:deltaxpm_C}
\end{equation}
so that 
\begin{equation}
 \frac{\Sigma_P - \Sigma_K}{\Sigma_W - \Sigma_K} = 1 - \frac{\delta x^-_C}{\delta x^+_C},
\end{equation}
which using \eqref{eqn:deltaxpm_C} becomes
\begin{equation}
 \frac{\Sigma_P - \Sigma_K}{\Sigma_W - \Sigma_K} = \frac{2f^-_W \, \left ( 1 + \chi_K \right )  \, \vert \Lambda \vert \Delta \Sigma}{1 + 2f^-_W \, \left ( 1 + \chi_K \right ) \, \vert \Lambda \vert \Delta \Sigma}.
 \label{eqn:kovac-peak-relation}
\end{equation}
The top left panel of Fig.~\ref{fig:kovacs_peak_combo} replots the stress relaxation of Fig.~\ref{fig:kovacs_stress_exp_twait}(b) but with the estimated peak stresses $\Sigma_P$ indicated by open circles (the peak times $\tau_P$ have been taken from the data). We see that the agreement deteriorates with increasing reduction of strain.   

\begin{figure*}[t!]
\includegraphics[width=\textwidth]{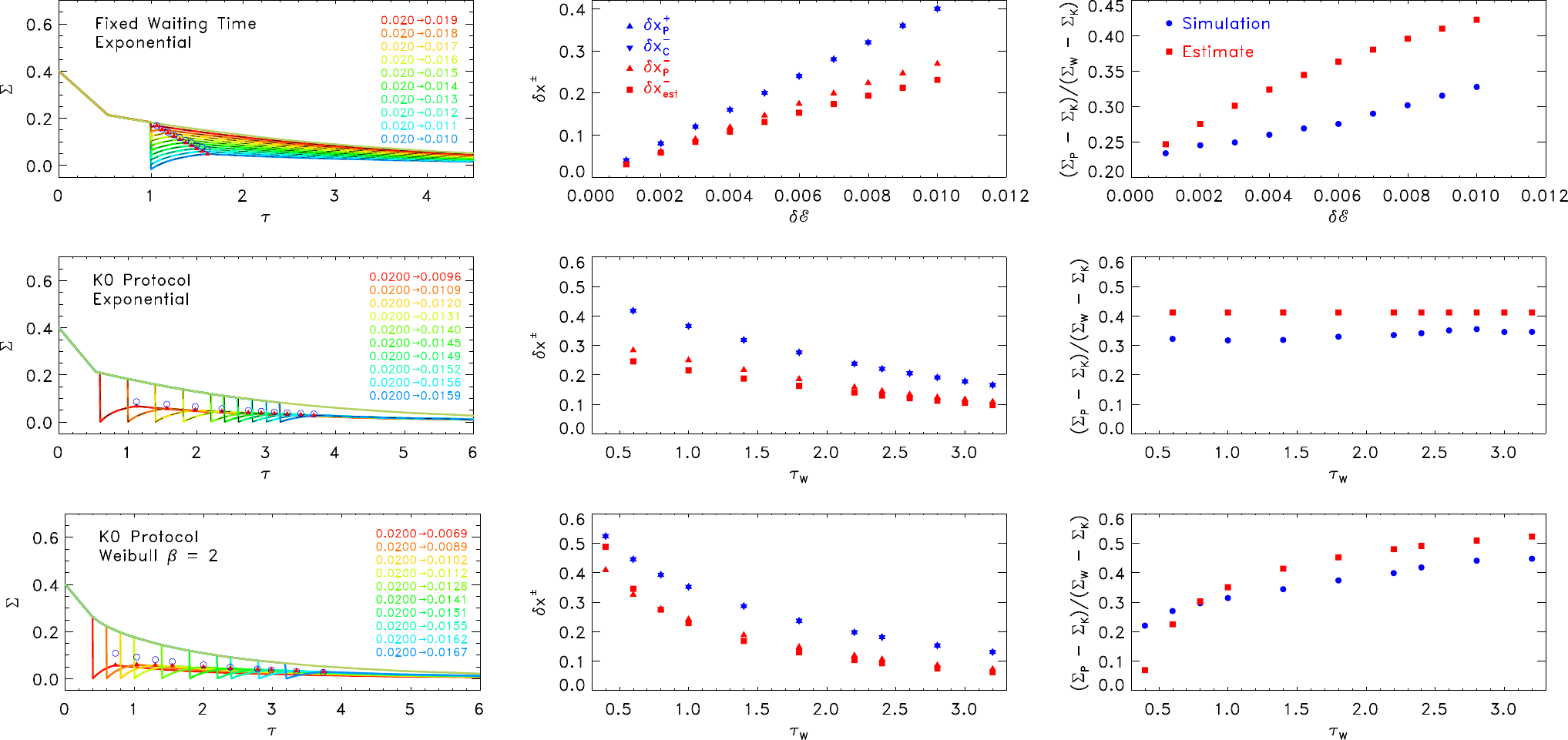}
\caption{{\bf Local stress peaks as probes of microstructure.}  The panels are organized by rows from top to bottom corresponding to these Kovacs protocols: fixed waiting time $\tau_W = 1$ with exponentially distributed plastic strengths (Weibull $\beta = 1$), K0 protocol with Weibull $\beta = 1$ and K0 protocol with Weibull $\beta = 2 $ distributed plastic strengths. The system size is $\vert \Lambda \vert = 256^2$ {\bf Left column:} Stress relaxation from $\varepsilon_0 = 0.02$ to strains as indicated by the legend for the various Kovacs protocols. Red triangles indicate location of stress peaks as obtained from simulations of the stress relaxation algorithm. The circles are the peak stresses $\Sigma_P$ as estimated from the simple linear approximation. {\bf Center column:} Relative location of the gap with respectd to  point $K$ where the cavity is cleared $(\delta x^-_C, \delta x^+_C)$ and at the local stress peak $(\delta x^-_P, \delta x^+_P)$. The blue symbols show the $\delta x^+_C$ and $\delta x^+_P$ as obtained from numerical simulations of the stress relaxation algorithm. The symbols in red compare reverse gap locations of the stress peak obtained from simulations (triangles) and from the simple estimate \eqref{eqn:deltaxpm_C} (boxes).  For all three protocols $\delta x^+_C$ and $\delta x^+_P$ coincide nearly perfectly, justifying the cavitation approximation made. {\bf Right column:} The peak ratio $(\Sigma_P - \Sigma_K)/(\Sigma_W - \Sigma_K)$ against $\varepsilon_1$ for the protocol with fixed waiting time (top) and against waiting time for the K0 protocol (bottom 2 figure). The predictions from the linear approximation are shown in red. Refer to text for further details.  
} 
\label{fig:kovacs_peak_combo}
\end{figure*}

A very useful variation of the two-step protocol, is the one originally introduced by Kovacs and co-workers in a slightly different setting \cite{kovacs1963glass, kovacs1979isobaric}, and we will refer to it as the K0 protocol. Here one chooses the second strain $\varepsilon_2$ such that $\Sigma_K = 0$. Then $\eta_K = 1/2$, and the net contribution of failed renewals to the change in external stress vanishes initially. Hence, $\chi_K = 0$, and we obtain  
\begin{equation}
 \frac{\Sigma_P}{\Sigma_W} = \frac{2f^-_W   \, \vert \Lambda \vert \Delta \Sigma}{1 + 2f^-_W \, \vert \Lambda \vert \Delta \Sigma}.
 \label{eqn:kovac-peak-relation-heuer}
\end{equation}
The bottom two figures of the first row of Fig.~\ref{fig:kovacs_peak_combo} show the stress relaxation from the K0 protocol for the case of Exponentially and Weibull $\beta = 2$ distributed plastic strengths. Here again the agreement between the estimate of $\Sigma_P$ and its value obtained from the simulations improves with longer waiting times, i.e. smaller reduction of strains (as indicated in the legends of the figure).

The numerical data allows also for testing the quality of the cavitation approximation by comparing the locations $P$ in the gap plane where the stress peak is observed with those at which the cavity is cleared, $C$. This is shown in the middle column of Fig.~\ref{fig:kovacs_peak_combo} for the three different Kovacs stress relaxations in the first column. The data points in blue show the relative locations of the forward gaps  $\delta x^+_{C,P} = x^+_{C,P} - x^+_{K}$ at the clearance of the cavity $C$ and at the stress peak $P$. For all three stress relaxations $\delta x^+_C$ and $\delta x^+_P$ differ by a small amount, and thus the cavitation approximation $\bm{x}_C = \bm{x}_P$ is rather good. The triangles in red show the corresponding locations $\delta x^-_P = x^-_P - x^-_K$ of the reverse gaps at $P$, while the red boxes show our estimate $\delta x^-_{\rm est}$ obtained using \eqref{eqn:deltaxc-in-stress} and \eqref{eqn:deltaxpm_C}. 

Note that the LHS of both \eqref{eqn:kovac-peak-relation} and \eqref{eqn:kovac-peak-relation-heuer} contain experimentally measurable quantities, while the RHS depends only on quantities related to the microstructure of the material. This can provide an experimentally feasible method by means of which quantitative insights into material properties underlying the stress relaxation may be inferred from the behavior of macroscopically measurable stress features. To demonstrate this, we have plotted in the third column of Fig.~\ref{fig:kovacs_peak_combo} the peak stress ratios $(\Sigma_P - \Sigma_K)/(\Sigma_W - \Sigma_K)$ against their theoretical estimates \eqref{eqn:kovac-peak-relation} obtained from the linearization approximation.   
While not perfect, for all three stress relaxation modes shown, the prediction from the linearized approximation follows the numerically obtained stress ratios qualitatively well. 

The main source of the discrepancy between the estimates and the actual results is the extrapolation from the linearization approximation at $K$, which completely ignores avalanche initiations by forward yield events. However, as the reverse thresholds age, the population of the cavity of forward plastic strengths gradually increases, and hence forward local yield events start to occur. At the same time, the probability $P$ of a successful renewal, as well as the renewal bias $\chi$ change as well. All of these contribute in a non-negligible way to the slow-down of the stress increase. As a result, the linearization approximation systematically underestimates the location of the gap at the clearance of the cavity. This can be clearly seen in the top panel of the middle column of Fig.~\ref{fig:kovacs_peak_combo} where the estimate $\delta x^-_{\rm est}$ of the location of reverse gap at the clearance of the cavity is below the actual value. This behavior worsens with increasing $\delta \varepsilon$. At the same time, the underestimation of the reverse gap location $\delta x^-_P$ implies that the estimated peak-stress is higher than its actual value, since $2 \delta \Sigma = \delta x^+ - \delta x^-$. This is clearly seen in the figures of the third column of Fig.~\ref{fig:kovacs_peak_combo}.

For the K0 protocol, the peak stress ratio provides a direct estimate of the fraction $f^-_W \vert \Lambda \vert \Delta \Sigma$ of least stable reverse plastic strengths at $W$. Inverting \eqref{eqn:kovac-peak-relation-heuer}, we obtain
\begin{equation}
  2f^-_W   \, \vert \Lambda \vert \Delta \Sigma = \frac{\Sigma_W}{\Sigma_P - \Sigma_W}. 
\end{equation}
Thus, the ratio of stresses provides a direct estimate of the fraction $f^-_W \vert \Lambda \vert \Delta \Sigma$ of least stable reverse plastic strengths at $W$. In this context, the quantity $\vert \Lambda \vert \Delta \Sigma$ should be interpreted as a characteristic macroscopic stress scale. For exponentially distributed plastic strengths, this density should be constant ($f^-_W = 1/\lambda$), and this is borne out by the plots shown in the middle row in the third column of Fig.~\ref{fig:kovacs_peak_combo}. Conversely, for the K0 protocol with Weibull $\beta = 2$ distributed plastic strengths the peak ratio should increase with waiting time, as in this case $f^-_W \sim x^-_W$ grows linearly with $x^-_W$, cf. \eqref{eqn:edge-weibull-2}. This expectation is borne out, as seen in the bottom right panel of Fig.~\ref{fig:kovacs_peak_combo}. 

Within the linearization approximation, the (material) time $\delta \tau_P  = \tau_P - \tau_W$ elapsed until reaching the stress peak can be estimated as well. From our approximation \eqref{eqn:cavitation-approx}, and using \eqref{eqn:deltan}, we find 
\begin{equation}
 \delta \tau_P = \frac{f^-_W \delta x^-_C}{P_K}. 
\end{equation}
Using  \eqref{eqn:deltaxc-in-stress} and \eqref{eqn:deltaxpm_C}, this becomes
\begin{equation}
\delta \tau_P = \frac{1}{P_K} \, \frac{\Sigma_W - \Sigma_K}{\vert \Lambda \vert \Delta \Sigma} \, 
\frac{2f^-_W   \, \vert \Lambda \vert \Delta \Sigma}{1 + 2f^-_W \, \left ( 1 + \chi_K \right ) \, \vert \Lambda \vert \Delta \Sigma}.  
\end{equation}
Substituting \eqref{eqn:kovac-peak-relation}, we arrive at  
\begin{equation}
 \delta \tau_P = \frac{1}{P_K} \, \frac{\Sigma_P - \Sigma_K}{\vert \Lambda \vert \Delta \Sigma} \, \frac{1}{1 + \chi_K}.
 \label{eqn:delta_tauP}
\end{equation}

For the K0 protocol, $\varepsilon_1$ is chosen such that  $\Sigma_K = 0$, so that $\chi_K = 0$, and \eqref{eqn:delta_tauP} becomes
\begin{equation}
 \delta \tau_P = \frac{\Sigma_P}{\vert \Lambda \vert \Delta \Sigma} \, \frac{1}{P_K}.
 \label{eqn:delta_tauP_HD}
\end{equation}
Thus the material peak-time provides information about the rate of successful renewals through $P_K$. Again, $P_K$  depends on the location of $K$ in the gap plane, and hence the aging of the material until $W$. Fig.~\ref{fig:peak-times} show a comparison of $\delta \tau_P$ obtained from numerical simulations with the estimates \eqref{eqn:delta_tauP} and \eqref{eqn:delta_tauP_HD}, for fixed waiting time $\tau_W = 1$ (top) and K0 protocols with exponential and Weibull $\beta = 2$ distributed plastic strengths. Overall, the agreement between simulation and estimates is modest. For the K0 protocols (bottom two figures), the predictions are qualitatively similar to the simulation results. The main source of the discrepancy is again due to neglecting avalanches triggered by forward local yield events. As a result, it takes fewer yield events to reach the stress peak, and therefore the estimated material times are shorter. 

\begin{figure}[t!]
\includegraphics[width=\columnwidth]{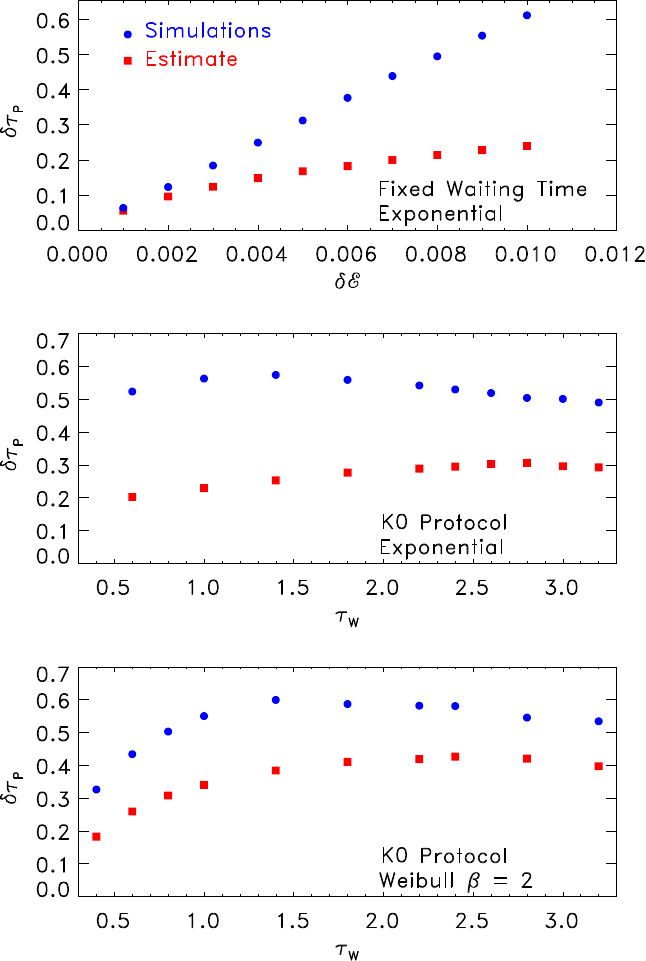}
\caption{{\bf Evolution of peak times $\delta \tau_P$.} Peak times $\delta \tau_P  = \tau_P - \tau_K$ for the three stress relaxation protocols (same order), as shown in the first column of Fig.~\ref{fig:kovacs_two_step} and indicated in the legends. Circles in blue are results obtained from simulations, while the red boxes are the estimates \eqref{eqn:delta_tauP} and \eqref{eqn:delta_tauP_HD} based on the linearization approximations. The agreement between simulation and prediction is modest, but qualitatively similar for the K0 protocols (bottom two figures). Simulation parameters and protocols are as in Fig.~\ref{fig:kovacs_peak_combo}.  
} 
\label{fig:peak-times}
\end{figure}

\subsection{Conditions for a stress-peak after a stress reduction}
\label{subseq:peak-conditions}

We next discuss the condition under which a stress reduction after a wait time $\tau_W$ gives rise to a stress peak. We will again be only interested in the case where $W$ lies in the isophragmic aging regime. As illustrated in Fig.~\ref{fig:kovacs_stress_exp_twait}(c), the stress reduction at $W$ leads to a rapid change of the gap as follows:
\begin{equation}
 W = (x^-_W, x^+_W) \to K = (x^-_K, x^+_K),
\end{equation}
with $x^-_K = x^-_W$ and $x^+_K < x^+_W$. The location of the gap at $K$ depends on the amount of reduction of strain or stress. We assume again that $\vert \Lambda \vert$ is sufficiently large that isophragmic aging conditions are obtained almost instantaneously, so that for $\tau > \tau_W$ we have 
\begin{equation}
 2 \Sigma_K = x^+_K - x^-_K = x^+_K - x^-_W.
 \label{eqn:sigmaK}
\end{equation}
Thus in the gap plane, if the gap at $K$ lies  below the diagonal $x^+ = x^-$, it follows that $\Sigma_K < 0$, and the stress must subsequently increase in order to relax to zero. 

In order to understand the evolution of the gap for times $\tau > \tau_W$, we turn next to an analysis of the gap equation \eqref{eqn:gapeq}. Rather than focusing on the gap-pair $\bm{x} = (x^-, x^+)$, it is more convenient to consider the pair $(X,x)$, where $x = x^+ - x^- = 2 \Sigma$ and $X = x^+ + x^-$. For these, \eqref{eqn:gapeq} becomes  
\begin{equation}
 \frac{\rm d}{ {\rm d}\tau}  \left ( \begin{array}{c}
                                         X \\  x
                                       \end{array}
                                \right )
=  \frac{P}{a\phi - bf} \, 
\left ( \begin{array}{c} 
                 a \\ b
                \end{array}
\right ).
\label{eqn:gapxX}
\end{equation}
Here, the terms $a$ and $b$ depend on the location of the gap and are given by \eqref{eqn:adef} and \eqref{eqn:bdef}, 
while $\phi$ and $\phi$ are linear combinations of the densities of forward and reverse plastic strengths $f^\pm$ at the gap, 
given by \eqref{eqn:fphidef} as
\begin{equation}
  f = \frac{1}{2} \left ( f^- - f^+ \right ), \quad \mbox{and} \quad 
  \phi = \frac{1}{2} \left ( f^- + f^+ \right ). 
\end{equation}
The quantity $a\phi - bf$ in the denominator of \eqref{eqn:gapxX} simplifies to  
\begin{equation}
a\phi - bf =  \phi + 2 \vert \Lambda \vert \Delta \Sigma \left ( \phi^2 - f^2 \right ),
\end{equation}
and is positive, vanishing only if $\phi = f = 0$.

Substituting these expressions into the gap equation, and using $\chi$, as defined in \eqref{eqn:chidef}, we obtain
\begin{equation}
 \frac{{\rm d}X}{ {\rm d}\tau} = \frac{P}{\phi + 2 \vert \Lambda \vert \Delta \Sigma \left ( \phi^2 - f^2 \right )} \, \left [ 1 + 2 \vert \Lambda \vert \Delta \Sigma 
 \left ( \phi + \chi f \right ) \right ], 
 \label{eqn:gap_chifphiX}
\end{equation} 
and 
\begin{equation}
 \frac{{\rm d}x}{ {\rm d}\tau} = \frac{P}{\phi + 2 \vert \Lambda \vert \Delta \Sigma \left ( \phi^2 - f^2 \right )} \,  2 \vert \Lambda \vert \Delta \Sigma 
 \left ( f + \chi \phi \right ).
 \label{eqn:gap_chifphix}
 \end{equation}

 Let us focus on \eqref{eqn:gap_chifphix}, which describes the evolution of stress, since under isophragmic aging conditions 
 $x = 2\Sigma$. The only quantity that can be negative on the right-hand side of \eqref{eqn:gap_chifphix} is the expression $f - \chi \phi$, which has a simple interpretation. Comparing with \eqref{eqn:deltaSigma}, we see that the first term $f$ of this expression gives the contribution to stress reduction due to the net balance of the triggering of reverse and forward local yield events, with the former increasing the stress by an amount $\Delta \Sigma$, while the latter reduce it by the same amount. Therefore, if $f > 0$, i.e. the density of reverse plastic strengths at the gap is higher than that of the forward ones, then this term contributes to an increase in stress. The second term, $\chi \phi$, captures the change in stress as a result of subsequent facilitated, i.e. failed renewal attempts. Here $\phi > 0$ is the combined density of the sites triggering forward or reverse local yield events, while the factor $\chi$ accounts for the net change in the stress due to these. Referring to Fig.~\ref{fig:gap-equation-renewals} and \eqref{eqn:chidef}, if $\Sigma > 0$ it follows that $\chi < 0$ and hence facilitated local yield events are more likely to reduce stress, while the opposite is the case when $\Sigma < 0$ and hence $\chi > 0$. 
 
 To summarize, a reduction of the stress and the subsequent creation of the cavity leads to $f > 0$ and hence a tendency to increase the stress. However, this has to be compared with the contribution from facilitated local yield events, which gets larger with increasing stress and must ultimately dominate, as the stress will eventually relax to zero. The competition of these two effects can therefore give rise to a stress peak. We turn next to an analysis of the conditions under which a stress peak emerges, focusing on the case when the plastic strengths are exponentially distributed.     
 
 \begin{figure*}[t!]
\includegraphics[width=\textwidth]{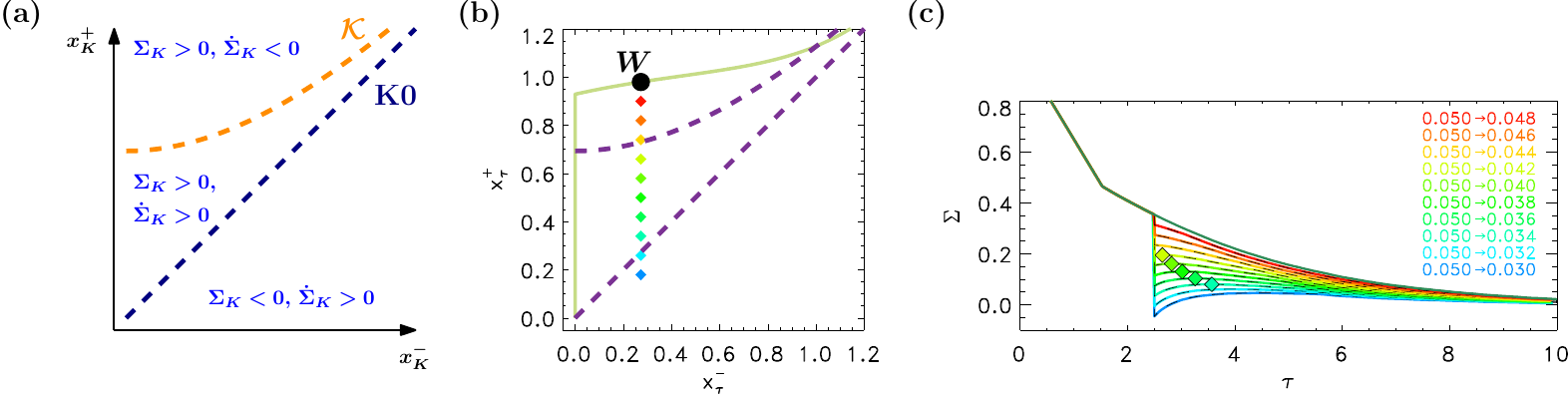}
\caption{{\bf Loci $K$ of increasing stress and the  $\mathcal{K}$-boundary.} {\bf (a)} The curves $\mathcal{K}$, \eqref{eqn:k-boundary} (orange dashed line) and $K0$, $x^- = x^+$ (dark blue dashed line) partition the gap plane into loci of point $K = (x^-_K, x^+)$ of the Kovacs protocol, where the stress rate $\dot{\Sigma}_K$ is initially increasing or decreasing and where the initial stress $\Sigma_K$ is positive or negative, as indicated. {\bf (b)} Flow in the gap plane for an initial conditions $\bm{x}_0 = (0,0)$, initial strain $\varepsilon_0 = 0.050$ and a wait time $\tau_W = 2.5$, leading to the point $W$ (black circle). At $W$ the strain is decreased to $\varepsilon_1$ where $\varepsilon_1$ takes on a range of values between $0.030$ and $0.048$ in increments of $0.002$. Only the chosen values $\varepsilon_1 = 0.034, 0.036, 0.038, 0.040$ and $0.042$ lead to points $K$ that lie between the $\mathcal{K}$- and K0-boundaries.  {\bf (c)} The stress relaxation for the various choices of $K$ indicated in panel (b), with colors of the rhombi in (b) matching those of the stress relaxation curves shown in (c). The light dashed blue lines are results obtained from simulating a system of size $\vert \Lambda \vert = 256^2$, while the thick colored lines are the numerical solutions of the gap equations. The stress peaks, when present, have been marked by rhombi of corresponding color. Only the choices of $\varepsilon_1$ leading to loci $K$ between the $\mathcal{K}$- and K0-boundaries give rise to a local stress peak. All other choices lead to monotonically increasing or decreasing stress for $\tau > \tau_W$.} 
\label{fig:kovacs_k_boundary}
\end{figure*}

In the case of a stress-reduction at $W$, and for exponentially distributed plastic strengths, the gap densities $f$ and $\phi$ are given by, cf. \eqref{eqn:gap-density-f-cplus} and \eqref{eqn:gap-density-phi-cplus},
\begin{equation}
 f = \left \{ \begin{array}{ll} 
                        \frac{1}{2\lambda} \,  e^{-(x^- - x^-_K)/\lambda}, & x^+ < x^+_W, \\
                        0, & x^+ \ge x^+_W,
                       \end{array} 
                       \right. \label{eqn:gap-density-f-cplus-kovacs}
\end{equation}
and 
\begin{equation}
\phi = \left \{ \begin{array}{ll} 
                        \frac{1}{\lambda} \, \left ( 1 - \frac{1}{2} \, e^{-(x^- - x^-_K)/\lambda} \right ), & x^+ < x^+_W, \\  
                        \frac{1}{\lambda}, & x^+ \ge x^+_W.
                         \end{array}
                         \right. \label{eqn:gap-density-phi-cplus-kovacs}
\end{equation}

The initial condition for the gap equation is given by $X_K = x^+_K + x^-_K$ and $x_K = x^+_K - x^-_K$ at $\tau_K$, and the subsequent evolution of $(X,x)$ follows the autonomous system of ODEs given by \eqref{eqn:gap_chifphiX} and \eqref{eqn:gap_chifphix}. Note again however, that the densities $f$ and $\chi$ encode a memory of the plastic strength $x^+_W$ prior to the reduction of stress, since they depend on whether the cavity has been cleared or not, i.e. whether $x^+ \ge x^+_W$ or not.

We will focus first on the regime $\tau_K < \tau < \tau_C$, where the cavity has not cleared yet, and define 
\begin{equation}
 h(X,x) = \frac{1}{2} \, e^{-(x^- - x^-_K)/\lambda} = \frac{1}{2} \, e^{-(X/2 - x/2 - x^-_K)/\lambda}.
\end{equation}
For exponentially distributed plastic strengths, the expression for $\chi$, defined in \eqref{eqn:chidef}, is given in terms of $X$ and $x$ as, cf. \eqref{eqn:bias-term}, 
\begin{equation}
 \chi(X,x) = - {\rm sgn}(x) \, e^{X/\lambda} \, \left ( 1 - e^{-\vert x \vert/\lambda} \right ).  
\end{equation}
The gap equations \eqref{eqn:gap_chifphiX} and \eqref{eqn:gap_chifphix} then take the form
\begin{equation}
 \frac{1}{\lambda} \, \frac{{\rm d}X}{ {\rm d}\tau} = \frac{P}{g(h)} \, \left [ 1 + \frac{2\vert \Lambda \vert \Delta \Sigma}{\lambda} 
 \left ( 1 - h + \chi h \right ) \right ], 
 \label{eqn:gap_chifphiXh}
\end{equation} 
and 
\begin{equation}
 \frac{1}{\lambda} \, \frac{{\rm d}x}{ {\rm d}\tau} = \frac{P}{g(h)} \,  \frac{2 \vert \Lambda \vert \Delta \Sigma}{\lambda} \,  
 \left [ h + \chi \left (1 - h \right ) \right ],
 \label{eqn:gap_chifphixh}
 \end{equation}
where 
\begin{equation}
 g(h) = 1 - h + \frac{2 \vert \Lambda \vert \Delta \Sigma}{\lambda} (1 - 2h)
\end{equation}
is a function of $x^- = (X - x)/2$ only.

We are interested in the regime where $X_K > 0$ and $X$ is increasing in time. It is then convenient to use $X$ as a variable parametrizing the evolution of $x$ and we obtain
\begin{equation}
 \frac{{\rm d}x}{ {\rm d}X} = \frac{\frac{2 \vert \Lambda \vert \Delta \Sigma}{\lambda} \,  
 \left [ h + \chi \left (1 - h \right ) \right ]} {1 + \frac{2\vert \Lambda \vert \Delta \Sigma}{\lambda} 
 \left ( 1 - h + h\chi \right )}
 \label{eqn:dxdX}
\end{equation}

Eq.~\eqref{eqn:dxdX} is the starting point for our analysis, and we confine ourselves to a regime where $\Sigma_K \ge 0$ so that, cf. \eqref{eqn:sigmaK}, $x_K \ge 0$, implying that $\chi_K \le 0$. From the denominator of \eqref{eqn:dxdX} we see that $X$ will be increasing, as long as $(X,x)$ are such that 
\begin{equation}
 -\chi < \frac{1}{h} - 1.
\end{equation}
Likewise, $x$ will increase as long as 
\begin{equation}
 -\chi < \frac{h}{1 -h}.
\end{equation}
Since $0 < h \le 1/2$, it follows that for all $(X,x)$ 
\begin{equation}
 \frac{h}{1-h} \le \frac{1}{h} - 1,
\end{equation}
with the equality holding only if $h = 1/2 = h_K$, i.e. only initially at $K$. 

Thus there is a regime where both $x$ and $X$ are increasing, and $x$ will start to decrease before $X$. Since $h_K = 1/2$, a necessary and sufficient condition for the stress to initially increase at $K$ is that the numerator of \eqref{eqn:dxdX} is positive, i.e. 
\begin{equation}
 \chi_K > - 1. 
 \label{eqn:chiK-def}
\end{equation}
Eq.~\ref{eqn:chiK-def} defines a boundary $\mathcal{K}$ in the gap-plane, 
\begin{equation}
 \mathcal{K} = \{ (x^-, x^+) : \chi_K = -1 \}  
\end{equation}
We will refer to this as the $\mathcal{K}$-boundary. 
From \eqref{eqn:chidef} we find that the $\mathcal{K}$-boundary is given by the curve
\begin{equation}
 \frac{x^+}{\lambda} = \ln \left [ 2 \, {\rm ch}\left (\frac{x^-}{\lambda} \right ) \right ]. 
 \label{eqn:k-boundary}
\end{equation}
Note that the $\mathcal{K}$-boundary does not depend on the external driving parameters, but only on 
intrinsic properties of the model, i.e. the renewal distribution of plastic strengths which determines $\chi_K$.  

\begin{figure}[t!]
\includegraphics[width=0.8\columnwidth]{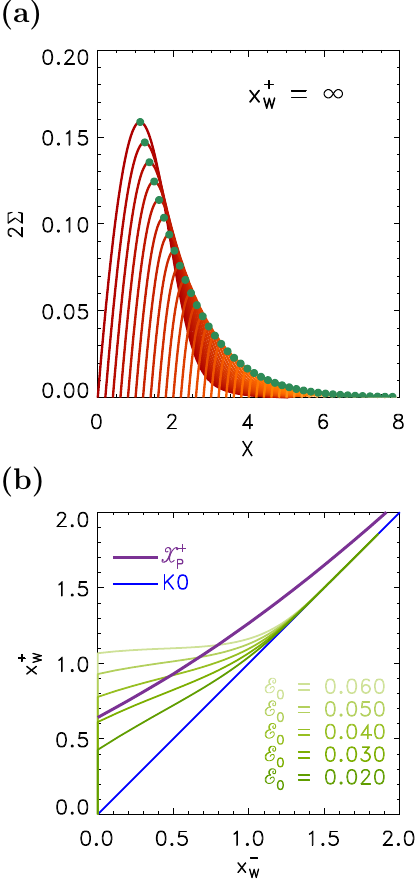}
\caption{{\bf Stress-peaks with and without clearance of a cavity.} {\bf (a)} A stress peak is either due to the clearance of the cavity or due to the interplay of stress changes due to triggering yield events and those arising from subsequent facilitated ones. By letting $x^+_K \to \infty$ a stress peak due to the clearance of a cavity is suppressed. Plot of the stress-relaxation under the $K0$ protocol for $\tau > \tau_W$ and for various initial conditions $X_0 = 2 x^-_W$ on the K0-boundary. The stress peaks have been indicated by green circles. The curves have been obtained by numerical integration of the gap equation. {\bf (b)} Plot of gaps $(x^-_P, x^+_P)$ at the peak under suppression of cavity clearance. These loci define a curve $\mathcal{X}_P^+$ on the gap plane shown in purple. If $x^+_W$ is above $\mathcal{X}_P^+$, the stress peak occurs before      
the cavity has been cleared. Otherwise, the stress peak coincides with the clearance of the cavity. The curves in shades of green, are gap flows under pure stress relaxation for initial strains $\varepsilon_0$, as indicated in the legend. The flows associated with the lowest two values of $\varepsilon_0$ remain below $\mathcal{X}_P^+$. This implies that under the K0 protocol choosing any point on these flows as $W$ will always result in a stress peak due to the clearance of the cavity.} 
\label{fig:peak-stresses}
\end{figure}

Gaps $\bm{x}_K$ at $K$ that are above (below) this boundary give rise to an initial decrease (increase) in stress. In particular, if $W$ is already below the $\mathcal{K}$-boundary, a subsequent reduction of stress will move it even further below it so that an initial increase of stress at $K$ always occurs. Conversely, if $W$ is located above this boundary, there will be a minimum amount of stress reduction needed so that $K$ lies below the $\mathcal{K}$-boundary. In this case, if the stress reduction at $W$ is not large enough, the stress at $K$ will continue to relax to zero. Fig.~\ref{fig:kovacs_k_boundary}(a) is a sketch of the $\mathcal{K}$-boundary, indicating the loci $K$ where $\dot{\Sigma}_K$ is positive or negative. 
Concretely, the reduction of stress at $W$ has raised the dressed forward barriers while at the same time it has lowered the reverse ones. This means that avalanches are predominantly triggered by the reverse barriers, and contribute to an increase in stress. At the same time, since the stress at $K$ is still large enough so that the subsequent relaxation by thermal avalanche produces more failed forward then reverse renewals so that their effect is  reduction of the stress. If the contribution from the failed renewals dominates over the increased triggering by reverse yield events, the net result is an overall reduction in stress.    

The K0 protocol is such that $\Sigma_K = 0$, and hence $\chi_K = 0$. Thus under the $K0$ protocol the stress must always initially increase at $K$. Under isophragmic aging conditions, $\Sigma_K = 0$ corresponds to the set of loci $K$ for which $x^-_K = x^+_K$ and we will refer to this line as the K0-boundary. Fig.~\ref{fig:kovacs_k_boundary}(a) shows also the location of this boundary. Together, the $\mathcal{K}$- and K0-boundaries partition the gap plane into loci according to whether the stress rates $\dot{\Sigma}_K$ or stresses $\Sigma_K$ are positive or not. 

Panel (b) of Fig.~\ref{fig:kovacs_k_boundary} shows the two boundaries and a gap flow that starts out at $\bm{x}_0 = (0,0)$ under a strain $\varepsilon_0 = 0.050$. The point $W$ is reached after a wait time of $\tau_W = 2.5$ where the strain is lowered to $\varepsilon_1$. The corresponding gap locations at $K$ are indicated by the colored diamonds, and were chosen such that they pass through all three regions defined by the two boundaries. Fig.~\ref{fig:kovacs_k_boundary}(c) shows the corresponding stress evolutions, with the colors of the stress relaxation curves matching the choices of gap locations for $K$ in panel (b). Stress peaks, if observed are indicated by diamonds of matching color. A stress peak is observed only during stress relaxations for gaps at $K$ that lie between the two boundaries.  

For simplicity, we will restrict ourselves to an analysis of stress relaxation under the 
K0 protocol, so that $K$ will be assumed to lie on the K0-boundary. As we have already argued before, the initial stress increase will ultimately cross-over into a stress decrease, because $X$ is increasing and hence the probability $P = \exp(-X/\lambda)$ of a successful renewal decreases and avalanches become longer, while the net result is an increased stress reduction.

Under such conditions, one of two things must happen: either the stress peak is reached before the gap is cleared, or by the time the gap is cleared, the stress peak has not been reached yet, so that the stress has been increasing until then. However, once the gap has been cleared, we have $f = 0$. Since the stress $\Sigma_C$ at the time of clearance of the gap is necessarily positive (we started with $\Sigma_K = 0$ and an initial stress increase, while the stress peak has not been reached yet), the subsequent evolution of the stress is driven only by the failed renewal attempts. As we have already discussed above, the reason for this is that  when $f = 0$, the reverse and forward avalanche triggering sites do not give a net contribution to the stress anymore. In this case, it is only the failed renewals that contribute to a change in stress, which for positive $\Sigma$ causes the stress to decrease. Thus for $\tau > \tau_C$ the stress must decrease, and the stress peak is achieved precisely when the gap is cleared, confirming thereby our observations made in the previous section. Alternatively, this can also be seen from the evolution of $(X,x)$ after the clearance of the gap, which is given \eqref{eqn:gapeqxX}, showing that $x = 2\Sigma > 0$ implies that the stress decreases \footnote{As an aside, this observation also allows us to infer the conditions for a stress peak when $\Sigma_K < 0$. In this case $\chi_K < 0$ and hence from \eqref{eqn:dxdX} we see that the stress is increasing monotonically. The forward gaps $x^+$ increases monotonically as well and hence must be cleared. Therefore, if at $\tau_C$, the stress $\Sigma_C$ is positive, then again for $\tau > \tau_C$, the stress must subsequently decrease and we thus have a peak at $\tau_C$. For $\Sigma_K$ sufficiently negative, $\Sigma_C$ will be negative as well, and hence there will be no stress peak and $\Sigma$ monotonically relaxes to zero from below.}. 
 
We can suppress the formation of a peak due to the clearance of a cavity by making $x^+_W$ arbitrarily large, so that the cavity gets never cleared. This effectively erases the memory of $x^+_W$. Fig.~\ref{fig:peak-stresses}(a) shows stress-relaxations under the $K0$ protocol for $\tau > \tau_W$ and for various initial conditions $X_0 = 2 x^-_W$ on the K0-boundary. The stress peaks have been indicated by green circles. The curves have been obtained by numerical integration of the gap equation \eqref{eqn:dxdX}. From the location of the stress peaks $\Sigma_P$ at $X_P$, we obtain the corresponding gaps $(x^-_P, x^+_P)$ which depend only on the initial point $x^-_K = x^+_K$ on the K0-boundary. In this way, the loci $(x^-_P, x^+_P)$  define a curve on the gap plane on which all stress peaks from the K0 protocol and under suppression of cavity clearance must lie. 
Let us denote this curve as $\mathcal{X}_P^+$. If $x^+_W$ is above $\mathcal{X}_P^+$, it follows that stress peak occurs before      
the cavity has been cleared. Otherwise, the stress peak must be the result of the clearance of the cavity. The curves in shades of green, are gap flows under pure stress relaxation for initial strains $\varepsilon_0$, as indicated in the legend. The flows associated with the lowest two values of $\varepsilon_0$ remain below $\mathcal{X}_P^+$. Therefore, under the K0 protocol choosing any point on these flows as $W$ (and reducing the strain or stress so that $\Sigma_K = 0$, i.e. $x^-_K = x^-_W = x^+_K$), will always result in a stress peak due to the clearance of the cavity. Note that this confirms our earlier numerical result for $\varepsilon_0 = 0.020$ under the K0-protocol where all stress peaks arose out of the clearance of the cavity, as shown in the center panel of Fig.~\ref{fig:kovacs_peak_combo}. 

We conclude this section with some remarks on the formation of a stress peak prior to the clearance of the cavity. First, note that the stress relaxations in Fig.~\ref{fig:peak-stresses}(a) depend only on the initial point $K$ on the K0 boundary and the specific form of the renewal distribution of plastic strengths. Next, since $x = 2\Sigma$, it is apparent from the figure that $x$ is small. This suggests solving \eqref{eqn:dxdX} under the approximation of small $x$, and we have 
\begin{equation}
 \chi(X,x) \approx -\frac{x}{\lambda} \, e^{X/\lambda}.
\end{equation}
Keeping terms to lowest order in $x$ and leading order in $\exp(X/\lambda)$, one obtains an approximation to \eqref{eqn:dxdX} that is of the following form
\begin{equation}
 \frac{{\rm d}x}{{\rm d} y} =   g(y) - x.
\end{equation}
Here the evolution parameter $y$ is some monotonically increasing function of $X$, while $g(y)$ is a positive function of $y$ decaying to zero as $y$ goes to infinity. If $g$ were constant, $y$ would exponentially approach $g$. The fact that $g(y)$ is decreasing gives rise to the formation of the stress peak. In this case, the time $\tau_P$ and $\Sigma_P$ depend on the magnitude of $g$, the initial value of $x$ (for the K0 protocol, $x_0 = 0$) as well as the decay rate of $g$ relative to that of $x$.  

\subsection{Material time vs. wall time}

So far we have measured ``time'' $\tau$ in terms of the number of local yield events $n$ scaled by the system size $\vert \Lambda \vert$. In this section we will sketch out how this material time relates to a wall-time. The natural setting is the Markov jump process whose state space is the collection of pairs of plastic strengths $(x^-_\alpha, x^+_\alpha)_{\alpha \in \Lambda}$, and whose empirical distribution is given by $f_\tau(\bm{y})$. In addition, we have the external stress $\Sigma_\tau$ which co-evolves with the plastic strengths. Under conditions of isophragmic aging the change in stress is slaved to the changes in the forward and reverse gaps, as given by \eqref{eqn:delta-isotropic}.

Under thermal conditions, each cell $\alpha$ with plastic strength $(x^-_\alpha, x^+_\alpha)$ encounters barriers whose height is a function of the dressed plastic strengths $\tilde{x}^\pm_\alpha = x^\pm_\alpha \mp \Sigma$. In the case of the cusp-like parabolic potentials, these barriers are given as, cf. \eqref{eqn:u-barriers},
\begin{equation}
 \Delta U_\alpha^\pm = \frac{1}{2\mu} \, \left (\tilde{x}_\alpha^\pm\right )^2. 
\end{equation}
Assuming that the barrier crossing rates $q_\alpha^\pm$ are Arrhenius, these become
\begin{equation}
 q_\alpha^\pm = \left \{ \begin{array}{cc} 
                             \omega_0 \, e^{-\beta \Delta U_\alpha^\pm}, & \tilde{x}^\pm_\alpha > 0, \\
                             \omega_0, & \tilde{x}^\pm_\alpha \le 0
                         \end{array}
                         \right.
\end{equation}
Thus $\omega_0$ is the rate at which mechanically unstable sites undergo local yield events \footnote{We could have made the rate of local yield events dependent on the actual value of the dressed plastic strengths $\tilde{x}_\alpha^\pm$. The purpose here is to keep things as simple as possible.}.

In the limit of low temperatures, for any site $\alpha$, the smaller one of its forward or reverse barriers has an exponentially larger probability to be crossed, so that the effective barrier of a site $\alpha$ becomes 
\begin{equation}
 \Delta U_\alpha = \min \{ \Delta U_\alpha^-, \Delta U_\alpha^+\},  
\end{equation}
and hence the corresponding rate is
\begin{equation}
 q_\alpha = \min \{ q_\alpha^-, q_\alpha^+ \}.
\end{equation}
We can think of $q_\alpha$ defining a rate associated with the pair of plastic strengths $(y^-_\alpha, y^+_\alpha)$ according to 
\begin{equation}
 q_\alpha = q(y^-_\alpha, y^+_\alpha). 
\end{equation}

Consider now a state of the EPM with gap $\bm{x}$ so that all pairs of plastic strengths are found in the quadrant $\mathcal{S}_{\bm{x}}$, as illustrated in Fig.~\ref{fig:gap-equation-general}. Thus the transition rate out of a configuration 
$(x^-_\alpha, x^+_\alpha)_{\alpha \in \Lambda}$ is given as 
\begin{equation}
 q = \omega_0 \, \vert \Lambda \vert \, \int_{\mathcal{S}_{\bm{x}}} q(y^-,y+) f_{\bm x}(y^-,y^+) {\rm d}y^- \, {\rm d}y^+. 
\end{equation}
At low temperatures, it is the sites $\alpha$ that are within the boundary strips $\delta \mathcal{S}^\pm_{\bm{x}}$, cf. Fig.~\ref{fig:gap-equation-general}, that are most likely to undergo a local yield event. Thus these sites will contribute predominantly to the transition rate. Performing a saddle-point integration, we find that 
\begin{equation}
 q(X,\Sigma) = \omega_0 \, \vert \Lambda \vert \, \frac{kT}{\frac{1}{4\mu} X} \, e^{-\frac{\beta}{8\mu} \, X^2} \, \Phi(X, \Sigma),
 \label{eqn:qdef}
\end{equation}
where $X = x^- + x^+$ is the sum of the two plastic strengths of the gap, while 
\begin{equation}
 \Phi(X,\Sigma) = f^-_{\bm{x}}\left ( \frac{X}{2} - \Sigma \right ) + f^+_{\bm{x}}\left ( \frac{X}{2} + \Sigma \right )
\end{equation}
is the total density of the sites within the strips $\delta \mathcal{S}_{\bm{x}}$, whose effective width is therefore
\begin{equation}
 \delta x_T = \frac{kT}{\frac{1}{4\mu} X}.
\end{equation}
The low temperature limit in which extremal dynamics is a good approximation is then given by the condition that 
\begin{equation}
 \delta x_T \ll \lambda, \quad \Leftrightarrow \quad kT \ll \frac{1}{4\mu} \lambda X. 
\end{equation}

Restricting to the case of exponentially distributed plastic strengths, we have $\Phi = 2/\lambda$. The mean exit time $\delta t$ out of 
this state is then given by 
\begin{equation}
 \delta t = \frac{1}{\omega_0} \, \frac{1}{8\mu} \, \frac{X\lambda}{kT} \, e^{\frac{\beta}{8\mu}X^2} \, \delta \tau, 
\end{equation}
where $\delta \tau = \delta n/\vert \Lambda \vert$, is the change in material time. Defining $t_0 = 1/\omega_0$ as the microscopic holding time, we thus find that 
\begin{equation}
\frac{{\rm d}t}{ {\rm d}\tau} = t_0\,\frac{\lambda}{2} \frac{{\rm d}}{{\rm d} X} \left ( e^{\frac{\beta}{8\mu}X^2} \right ). 
\end{equation}
From \eqref{eqn:gapsol_zerozero} we see that under cavitation-free isophragmic aging $X$ grows logarithmically with $\tau$, and to leading order the wall- and material time are related as 
\begin{equation}
 t \sim t_0 e^{\frac{1}{8\mu} \frac{\lambda^2}{kT} \ln^2 \tau}.
 \label{eqn:twall-material}
\end{equation}

Let us emphasize that the relation \eqref{eqn:twall-material} between these two times is most likely an artifact of the mean-field elastoplastic model. Incorporating stress-redistribution and finite temperatures may change the dynamic scales underlying the stress relaxation in a non-trivial manner. The reason is that the redistribution of stress will locally raise some barriers while lowering others. This is an additional mechanism of facilitation not present in the mean-field model, where barriers of local sites can only be altered as a result of changes of the external stress. Moreover, the facilitation via redistribution of local stresses will introduce correlations in space and time, due to the properties of the stress-redistribution kernel and its long-range nature. The dynamics underlying the facilitated yield events is therefore expected to be different in these two models. A detailed analysis of the full EPM at finite temperatures will be left for future work. 


\section{Discussion}
\label{sec:discussion}

We have investigated the mechanism of stress relaxation by thermal avalanches in an elastoplastic model of an amorphous solid. 
We have demonstrated that a mean-field version of this model reproduces the key features of this relaxation. 
A detailed analysis of the model has allowed us to identify the central role played by the directional nature of the deformation applied during the relaxation process. 

We find that even within the simplified settings of a scalar deformation parameter, such as an applied shear-strain confined to a fixed plane of deformation, this tensorial nature manifests itself by establishing a direction of loading. As a result, the stress due to the loading lowers the barriers of triggering thermal avalanches in the ``forward'' direction of loading, while at the same time raising those in the ``reverse'' direction, i.e. opposite to it.
In the setting of amorphous solids, these barriers correspond to the local yield stresses that have to be overcome in order to trigger localized plastic events \cite{patinet2016localyieldsurface}, while in elastoplastic models these are taken into account with the introduction of  plastic strengths. 

At the same time, plastic events in the direction of loading tend to reduce the external stress, while those opposite to it, increase it. In the absence of external loading, stress relaxation by thermal avalanches occurs in a dynamical regime where the forward and reverse barriers have on average equal heights. These barrier increase in time as a result of the aging by thermal avalanches, while the external stress fluctuates around its zero equilibrium value. 

This situation changes when an external deformation is applied. As a result, the ``bare'' barriers along the direction of loading are lowered by an amount that depends on the external stress, while those opposite to it are raised. We have called such stress-modulated barriers ``dressed''. The novel insight gained from our analysis is that the presence of external stress establishes a dynamical aging regime as well. We have called this the isophragmic aging regime. In the isophragmic aging regime,  the dressed barriers in the forward and reverse direction become equal and remain equal throughout the relaxation process. However, while the height of these barriers is modulated by the external stress, the stress itself changes as a result of the plastic events that are triggered by the crossing of barriers. This causes the stress relaxation to co-evolve with the dressed barriers, 
 and creates a negative feed-back mechanism, leading to an overall decay of the stress. 

One of the immediate consequence of isophragmic aging is that it effects the dynamics of the forward and reverse barriers in a different manner. Local yield events, regardless of whether they have been triggered by forward or reverse barriers, cause a change of {\em both} barriers. In the elastoplastic models, this corresponds to a simultaneous replacement of forward and reverse plastic strengths at the sites that yield. Due to the presence of an external stress, the condition for the site to be stable to subsequent yield events implies that the ``bare'' barriers in the direction of loading end up being  higher than those opposite to it. In the presence of external stresses, the forward barriers therefore age more strongly then the reverse barriers.
We have argued that this interplay between the orientation-dependent aging of barriers and the stress that is relaxed as a result of crossing these, is an example of the notion of directed aging introduced recently by Pashine et al. \cite{pashine2019directed}.

The net change in external stress, i.e. whether it increases or decreases as a result of thermal avalanches, depends on the relative population of sites with sufficiently low barriers along or opposite to the direction of loading. Plastic events triggered by the former reduce the stress, while those due to the latter increase it. Under conditions of isophragmic aging, 
this implies that the overall change of stress depends both on the populations of forward and reverse barriers low enough to  trigger avalanches, as well as the subsequent balance of forward and reverse plastic events that are triggered by these. 
If in a regime of isophragmic aging, the conditions of loading are suddenly altered, e.g. by an increase or reduction of the external stress, this dynamic balance is perturbed. This can lead to a reversal of the direction along which barriers predominantly age and thereby give rise to the non-monotonic stress relaxation observed in the Kovacs effect. 

The simple mean-field model introduced and analyzed in this paper should be regarded as a {\em metaphoric model} in the sense of  J.~P.~Bouchaud~\cite{Bouchaud-EPN19}. Metaphoric models do not attempt to describe reality in its fullest extent. Instead, their aim is to illustrate non-trivial mechanisms, whose validity and scope goes far beyond the specifics of the model itself. In a similar vein, the  mean-field model studied here, while lacking the mechanism of stress redistribution, 
nevertheless possesses the  basic ingredients of plasticity. It has allowed us to uncover a mechanism by which local yield events cause the renewal of barriers while at the same time driving the relaxation of external stress. Using these insights, we have formulated a hydrodynamic limit in which 
the dynamics of plasticity-mediated stress relaxation is governed by a set of ordinary differential equations, the gap equations.  The resulting description is a continuum model of plasticity, and demonstrates how discrete plasticity at a microscale may manifest itself at a continuum level. 

Due to the absence of redistribution of elastic stresses, the mean-field model and its hydrodynamical description involves pure plasticity. Nevertheless, such a description is non-trivial, since its aging-dynamics is a result of the co-evolution of a {\em distribution} of plastic strengths which drives the evolution of barriers and vice versa. As had already been pointed out by Bertin et al. \cite{bertin2003kovacs}, in such a description, the whole distribution itself is a dynamical variable, which guides the aging process and is shaped by it.  Perhaps not surprisingly, we find that the history dependence is thus encoded in the distribution of plastic strengths. Our analysis revealed that this happens through a cavitation-induced patterning mechanism, which exploits the tensorial nature of the relaxation by aging plastic strengths in the direction of loading, while at the same time rejuvenating those in the direction opposite to it. 

We conclude with a speculative note. Our analysis has demonstrated that external loading can steer an aging process into a dynamical steady-state. Altering the external conditions, leads to the adaptation of a new steady-state, which may  be accompanied by a non-monotonic transient response. As the simple mean-field model shows, the ingredients necessary for such behavior are rather generic. It is therefore natural to ask whether this type of non-monotonic response can be observed in the adaptation of simple organisms, such as bacteria, to changing environments. 
Environmental conditions cause selection pressure on the possible mutations of an organism. Often the adaptation to these comes with trade-offs. Thinking of the mutations as playing the role of plastic events, the response to changing environmental conditions can cause some traits to feel stronger selection pressures while other traits may be relieved from these \cite{arcmp2025review}. These kind of trade-offs play a role that is analogous to the tensorial aspects of mechanical deformation which lower some barriers while at the same time raising others. 

One clinically relevant example is the evolution of antimicrobial resistance in a bacterial population.  
Strains that are more resistant to high antibiotic concentrations often turn out to be less adaptable at lower concentrations and vice versa \cite{das2019}. A recently introduced and experimentally well-grounded  model of antibiotic resistance evolution in bacteria demonstrated that such trade-offs can lead to a bi-phasic adaptive response under a sudden increase in antibiotic concentration \cite{das2024biphasic}. At a formal level, the underlying mathematical descriptions are rather similar and therefore the possible  responses may not be that different from the stress relaxation in response to a sudden increase in strain. One may thus wonder whether such systems, too, may exhibit a Kovacs-type non-monotonic response. 

\paragraph*{Acknowledgments}
The authors would like to thank Stefano Aime, Noe Baup, Jules Chamoy, Caroline Crauste, Michel Cloitre, Paolo Edera, Antoine Faulconnier, Abhishek Gadai, Natan Janke, Sayantan Majumdar, Maitri Mandal, Rituparno Mandal, Alice Pelosse and Audrey Steinberger for  discussions. MM thanks Ken Sekimoto for his many insightful comments. Both MM and DV gratefully acknowledge the kind hospitality of the International Centre for Mechanical Sciences (CISM) as part of their 2026 Città di Udine International Research Fellowship. 
In addition, MM acknowledges the kind hospitality of the Gerasimos Foundation, where some of this work was carried out. MM was supported by the Deutsche Forschungsgemeinschaft (DFG, German Research Foundation) under Projektnummer 587701916, as well as a travel grants through the
Chaire Meta-Soft and two visiting professorships, Paris Sorbonne AOP and ENS Lyon.

\bibliographystyle{apsrev4-1}
\bibliography{AmorphNets_extnd_v2}%

\end{document}